\pdfoutput=1
\documentclass[aps,prab,reprint,onecolumn,superscriptaddress,nofootinbib,longbibliography,11pt]{revtex4-2}
\usepackage[letterpaper,margin=1in]{geometry}

\usepackage[utf8]{inputenc}
\usepackage[T1]{fontenc}
\usepackage{lmodern}
\usepackage{textcomp}
\usepackage{amsmath,amssymb}
\usepackage{graphicx}
\usepackage{microtype}
\usepackage{xurl}
\usepackage[colorlinks=true,allcolors=blue]{hyperref}

\newcommand{\tleft}[1]{{\raggedright #1\par}}   
\newcommand{\glosscell}[2]{\parbox[t]{#1}{\raggedright\strut #2\strut}}                
\newcommand{\glossrow}[4]{\par\noindent\glosscell{0.205\textwidth}{#1}\hfill\glosscell{0.55\textwidth}{#2}\hfill\glosscell{0.115\textwidth}{#3}\hfill\glosscell{0.09\textwidth}{#4}\par}
\newcommand{\glossrule}{\par\nointerlineskip\vskip1.5pt\hrule\vskip1.5pt}

\begin{document}

\title{On the Design of an Endless Ferroelectric Phase Shifter}
\author{I. Ben-Zvi}
\affiliation{Physics and Astronomy Department, Stony Brook University, New York, USA}
\date{December 19, 2026}

\begin{abstract}
A detailed design of a continuous-wave endless phase shifter of high power, high speed, and low loss is presented. The device is a reflection phase shifter tuned by a bulk ferroelectric, and a closed loop of its two bias voltages advances the phase by a full turn, without limit. A freely available program designs such a phase shifter for the reader's own frequency and specification. The program determines all the design variables in a sequence of optimization steps, with the electromagnetic and the thermal design solved together. It optimizes the power rating and the insertion loss, and it leaves the trade between the two to the designer. The optimization is based on an analytic theory, which the paper gives in full. Phase shifters designed at 400~MHz, 800~MHz, and 1.3~GHz are rated at 82, 42, and 21~kW under continuous rotation of the phase, with phase-averaged insertion losses of 0.15, 0.25, and 0.40~dB. Finite-difference simulation of the complete 800~MHz and 1.3~GHz phase shifters, at four phase settings of each, reproduces the insertion loss of the analytic theory within 1.3\%, with the copper loss computed in the same way in both. For the three phase shifters the settling time estimated for an outline of the bias network is below 1~$\mu$s, given a bias driver that can change its voltage on that time scale. The analytic theory also gives results of its own, for an ideal model with two equal resonators. The coupling of the resonators to the line that minimizes the insertion loss follows in closed form. The two-resonator phase shifter exceeds the single-resonator phase shifter at its best by a factor of 1.5 in phase range per decibel of insertion loss. The construction has two new features. The resonators are cavities inside the inner conductor of the coaxial line, each under a circumferential slot. Diamond rings beside each ferroelectric ring carry its heat through the laminate to the cooled copper.
\end{abstract}

\maketitle

\section{Introduction}\label{sec:intro}

Fast analog control of continuous radio-frequency (RF) power of tens of kilowatts has applications in accelerator physics. One application is the distribution of RF power from a single source to several accelerator cavities, each of which needs its own phase and amplitude. To control both phase and amplitude, two phase shifters are combined on a hybrid, allowing fast, high-power control of many cavities from one source. Such vector modulators were built at 325~MHz for the Fermilab High Intensity Neutrino Source, with two shorted ferrite-loaded coaxial phase shifters on a quadrature hybrid. Rated at 500~kW pulsed, their usable phase range is about 120\textdegree{} at a loss below 0.2~dB, with a small-signal bandwidth of about 15~kHz \cite{MadrakWildman08}. In this application, high power and low insertion loss matter more than an unbounded phase range. A second application is the stabilization of a magnetron by injection or phase locking \cite{Kazakevich13,BenZviShipman25}. Locking an unstable source needs a phase shifter whose phase can advance without limit. Such a phase shifter is called an endless phase shifter.

The existing solutions occupy distinct corners of a trade between speed, power, and range. Mechanical waveguide phase shifters handle full power but respond on mechanical time scales; the rotating half-wave section of Fox is endless, since its phase follows twice the rotation angle \cite{Fox47}. Ferrite phase shifters are faster than mechanical ones, but their speed is limited by the magnetic bias circuit, and they exhibit hysteresis. The rotary-field ferrite phase shifter provides continuous rotation \cite{Boyd95}. In-phase and quadrature modulation is fast and unbounded but has a large insertion loss. A fast, continuous, high-power analog phase shifter fills the gap between these.

Reflection-type phase shifters with voltage-tuned capacitive terminations go back to the varactor designs of Hardin, Downey, and Munushian \cite{Hardin60}. Ferroelectric tuning elements are an established route to fast high-power phase control in accelerator RF. Kazakov and co-workers demonstrated fast ferroelectric reflection phase shifters of bounded range for energy-recovery linacs \cite{Kazakov10}, and ferroelectric phase shifters for accelerator systems were studied in Ref.~\cite{Wilson06}. The insertion-loss theory of the ferroelectric reflection phase shifter is given in Ref.~\cite{Vendik07}. The bounded-range, high-average-power design of Ref.~\cite{BenZviMacpherson25} is the immediate predecessor of this work, and a fast, high-power reactive tuner is described in Ref.~\cite{BenZvietal24}. The tunable permittivity of barium strontium titanate (BST) at microwave frequencies is reviewed in Ref.~\cite{Tagantsev03}. The ferroelectric (FE) of the present device is barium strontium titanate with magnesium-based additives (BST-Mg), developed for high-power tunable devices \cite{Nenasheva10}. Its permittivity and loss tangent were measured for tuner applications in accelerator RF \cite{Euclid20,Euclid23}; the loss tangent is in the low $10^{-3}$ range.

The endless phase shifter of this paper is a reflection phase shifter. Endless phase control is familiar in optical polarization control, where it is realized with cascaded waveplates \cite{Noe88}. An endless phase shifter tuned by a bulk ferroelectric is fast, has no hysteresis, and has no moving part. The RF endless phase shifter with BST-Mg was proposed in Ref.~\cite{BenZvi26} based on an equivalent circuit.

This paper presents the detailed design of a continuous-wave endless phase shifter of high power, high speed, and low loss. The design of such a phase shifter, at a frequency and specification of the reader's choice, is carried out by a freely available program (Sec.~\ref{sec:code}). All six design variables (Sec.~\ref{sec:variables}) are determined by the program in a sequence of optimization steps, in which the electromagnetic and the thermal design are solved together (Sec.~\ref{sec:determination}). The power rating and the insertion loss are optimized, and the trade between the two is left to the designer.

The optimization rests on an analytic theory, which is given here in full (Secs.~\ref{sec:laminate} to \ref{sec:thermal}). A detailed equivalent circuit represents the phase shifter. Analytic expressions, some exact and some approximate, give the elements of this circuit. The circuit evaluated with these expressions is called the analytic solution. It gives the phase and the losses of the phase shifter. With it the design variables are determined in a sequence of steps, each optimizing the performance.

A direct optimization of the coupled variables in a finite-difference solver would need several thousand simulations of the complete device. The direct search of Sec.~\ref{sec:discussion}, carried out with the analytic solution, evaluated 250 designs, and each design must be evaluated at ten or more settings of the phase. Each simulation is long, because it has millions of mesh cells and must run until the fields settle (Sec.~\ref{sec:fdtd}). The finite-difference simulation therefore verifies the design, and does not search for it.

The analytic solution was verified by finite-difference simulation of the complete 800~MHz and 1.3~GHz phase shifters, each at four settings of the phase. The insertion loss agrees within 1.3\%, with the copper loss computed in the same way in both, and the phase of the reflection coefficient agrees within 1.2\textdegree{} (Sec.~\ref{sec:fdtd}).

Worked examples at 400~MHz, 800~MHz, and 1.3~GHz are rated at 82, 42, and 21~kW, with phase-averaged insertion losses of 0.15, 0.25, and 0.40~dB (Sec.~\ref{sec:examples}). These values rest on the loss tangent of the ferroelectric, which was measured at 400~MHz without bias. At the two higher frequencies it is extrapolated by an assumed rule (Appendix A). With these designs held, the insertion loss rises linearly with the loss tangent, and the power rating falls somewhat more slowly than the inverse of it (Sec.~\ref{sec:discussion}).

The analytic theory has results of its own as well. They hold for an ideal model, in which the two resonators have the same quality factor and the same tuning range. A closed form is obtained for the coupling of the resonators to the line that minimizes the insertion loss (Sec.~\ref{sec:branch}). The two-resonator phase shifter is also compared with the single-resonator phase shifter. It exceeds the single-resonator phase shifter at its best by a factor of 1.5 in phase range per decibel of insertion loss (Sec.~\ref{sec:halfwave}). The model of the resonator follows from the field solution and the dimensions alone (Sec.~\ref{sec:station}).

Two features of the construction are new. Each resonator is a cavity inside the inner conductor of the coaxial line, under a circumferential slot (Sec.~\ref{sec:structure}). The heat of the ferroelectric rings is carried along the laminate, to the cooled copper of the inner conductor, by diamond rings beside them (Sec.~\ref{sec:laminate}).

Sections~\ref{sec:circuit} and \ref{sec:structure} describe the phase shifter, its operating principle, and its structure. Sections~\ref{sec:laminate} to \ref{sec:thermal} give the analytic model, and Sec.~\ref{sec:determination} the design procedure. Sections~\ref{sec:examples} and \ref{sec:fdtd} give the worked examples and their verification. Sections~\ref{sec:bias} to \ref{sec:summary} cover the bias network, the discussion, the availability of the program, and the summary. Appendix A gives the material and engineering data, and Appendix B is a glossary of the symbols.

\section{The phase shifter and its equivalent circuit}\label{sec:circuit}

\subsection{The phase shifter}\label{sec:branchdef}

The device of this paper is a reflection phase shifter with two tunable resonators. It is realized within a coaxial line fed at an input port and short-circuited at the far end, with inner radius $a$, outer radius $b$, and characteristic impedance $Z_{0}$. Two resonators, G and P, are inserted in series with the line, G nearer the port. The capacitance of each resonator is a laminate of FE wafers. A DC bias field sets the permittivity $\varepsilon_{i}$ of the FE in resonator $i$ ($i$ = G or P) and so tunes the resonator. A line section separates the two resonators, and a second section runs from resonator P to the short.

Each resonator is short relative to the wavelength. It is therefore treated as lumped at one plane. This plane is called its reference plane. It is the center of the slot that joins the resonator to the line (Sec.~\ref{sec:geometry}). The length $d$ is the separation of the reference planes of G and P, and $l_{\mathrm{short}}$ runs from the reference plane of P to the short. The reference plane of G is called the input plane. The reflection coefficient of the phase shifter is referred to it.

This section uses a minimal model of the resonators. In the minimal model, each resonator is a parallel resistor, inductor, and capacitor. A more detailed model is used in the design. It is developed in Secs.~\ref{sec:laminate} and \ref{sec:station}.

\subsection{The command plane}\label{sec:command}

The pair of resonator permittivities $\left( \varepsilon_{\mathrm{G}},\varepsilon_{\mathrm{P}} \right)$ is the command. The two permittivities $\varepsilon_{\mathrm{G}}$ and $\varepsilon_{\mathrm{P}}$ define a plane, which is called the command plane.

\emph{Rails.} Let $\varepsilon(T,E)$ be the permittivity of the FE at the temperature $T$ and the bias field $E$. At a given temperature $T$ each permittivity lies between two tuning limits. These limits are called the rails. The high-permittivity rail is the value $\varepsilon(T,0)$ at zero bias. It is called the high rail for short. The low-permittivity rail is the lowest permittivity to which the resonators are tuned. It is called the low rail for short. In the minimal model of this section it is the value $\varepsilon\left( T,E_{\mathrm{max}} \right)$ at the maximum bias field $E_{\mathrm{max}}$. The design places it slightly above that value, so that the bias can reach it (Sec.~\ref{sec:authority}). The interval between the rails is the tuning window. Both resonators are tuned between the same two rails. Resonator G is designed to be resonant at $f_{0}$ on the high rail, and resonator P on the low rail.

\emph{Lap.} The commands follow a closed path in the command plane. This path is the boundary of the rectangle whose edges are the rails of the two resonators. It is called the lap. Along each edge one resonator stays at a rail, while the other is tuned from one rail to the other. Unless stated otherwise, the commands in this paper are taken on the lap. Commands away from the lap can also deliver a phase. They are considered only where the text says so. The rails move with the temperature of the FE, so the lap is defined at a stated FE temperature.

\subsection{Principle of operation}\label{sec:principle}

This subsection explains, with the minimal model of the resonators, why two resonators enable an endless phase shift. As its permittivity is tuned, each resonator moves its impedance along a circle in the complex plane. At the end of a lap both permittivities are back at their starting values. The sum of the two impedances has then traced a closed curve. When that curve encloses the match point $z = 1$, the reflection phase advances by a full turn on each lap.

\emph{Minimal model.} Impedances are normalized to $Z_{0}$. In the minimal model resonator $i$ has the normalized impedance
\begin{equation}
\begin{aligned}
z_{i} &= \frac{R_{\mathrm{sh},i}/Z_{0}}{1 + j\zeta_{i}}, \\
\zeta_{i} &= Q_{0,i}\left( \frac{f_{0}}{f_{i}} - \frac{f_{i}}{f_{0}} \right).
\end{aligned}
\label{eq:zi}
\end{equation}

Here $R_{\mathrm{sh},i}$ is the shunt resistance of resonator $i$, $f_{0}$ the operating frequency, $Q_{0,i}$ the unloaded quality factor, $f_{i}$ the resonance frequency of resonator $i$ (set by $\varepsilon_{i}$), and $\zeta_{i}$ the detuning, zero at resonance. Both $R_{\mathrm{sh},i}$ and $Q_{0,i}$ are taken as fixed along the lap. The line is taken as lossless. The lengths $d$ and $l_{\mathrm{short}}$ of its two sections are taken as integer multiples of $\lambda/2$, with $\lambda$ the free-space wavelength. The line sections then drop out, because a half-wave line repeats its load impedance and the short adds no reactance:
\begin{equation}
\begin{aligned}
z &= z_{\mathrm{G}} + z_{\mathrm{P}}, \\
\Gamma &= \frac{z - 1}{z + 1}.
\end{aligned}
\label{eq:gamma}
\end{equation}

Here $z$ is the total normalized impedance and $\Gamma$ the reflection coefficient at the input plane (Sec.~\ref{sec:branchdef}). Section~\ref{sec:branch} gives the general form.

\emph{Resonator circles.} As $\varepsilon_{i}$ sweeps the tuning window, $\zeta_{i}$ runs along the real axis and the complex $z_{i}$ moves on the circle of radius $R_{\mathrm{sh},i}/2Z_{0}$ centered at $R_{\mathrm{sh},i}/2Z_{0}$, since $| z_{i} - R_{\mathrm{sh},i}/2Z_{0} | = ( R_{\mathrm{sh},i}/2Z_{0} )| 1 - j\zeta_{i} |/| 1 + j\zeta_{i} | = R_{\mathrm{sh},i}/2Z_{0}$. Its imaginary part, $\text{Im}\, z_{i} = - \left( R_{\mathrm{sh},i}/Z_{0} \right)\zeta_{i}/\left( 1 + \zeta_{i}^{2} \right)$, has the sign of $- \zeta_{i}$.

\emph{Lap image and winding number.} A command fixes one point on each resonator circle, and $z$ is their sum, so the lap maps to a closed curve in the $z$ plane. This curve is called the lap image. The winding number $W$ is the number of turns of the phase $\varphi = \arg\Gamma$ per lap,
\begin{equation}
W = \frac{1}{2\pi}\oint_{\mathrm{lap}} d\varphi.
\label{eq:winding}
\end{equation}

The map $\Gamma = (z - 1)/(z + 1)$ has its zero at $z = 1$ and its pole at $z = -1$. A passive device has $\text{Re}\, z \geq 0$, so the lap image cannot encircle the pole, and $W$ is the number of turns of the lap image about $z = 1$. $W$ is signed by the direction of travel: a counterclockwise encirclement of $z = 1$ has $W > 0$, and $\Gamma$ then circles the origin counterclockwise. Each lap advances $\varphi$ by $2\pi W$, so repetition without end gives an endless phase shift. Either sign of $W$ serves. This paper uses $|W| = 1$. The lap image must not pass through $z = 1$, where $\Gamma = 0$ and $\arg\Gamma$ is undefined.

\emph{Opposite placement.} If both resonators are resonant at or beyond the same end of the tuning window, $\text{Im}\, z$ keeps one sign on the whole lap, and the lap image cannot encircle $z = 1$. The two resonators are therefore made resonant at opposite ends of the tuning window. This is called opposite placement. Resonator G is resonant on its high-permittivity rail, so that $\zeta_{\mathrm{G}} \leq 0$ and $\text{Im}\, z_{\mathrm{G}} \geq 0$. Resonator P is resonant on its low-permittivity rail, so that $\zeta_{\mathrm{P}} \geq 0$ and $\text{Im}\, z_{\mathrm{P}} \leq 0$. The opposite orientation is equivalent in the minimal model, because the sum $z$ does not change when the two resonators are exchanged.

\section{Structure, design variables, and specifications}\label{sec:structure}

\subsection{The structure}\label{sec:geometry}

This subsection describes the structure of the phase shifter and names its parts.

\begin{figure}[htbp]
\includegraphics[width=0.98\textwidth]{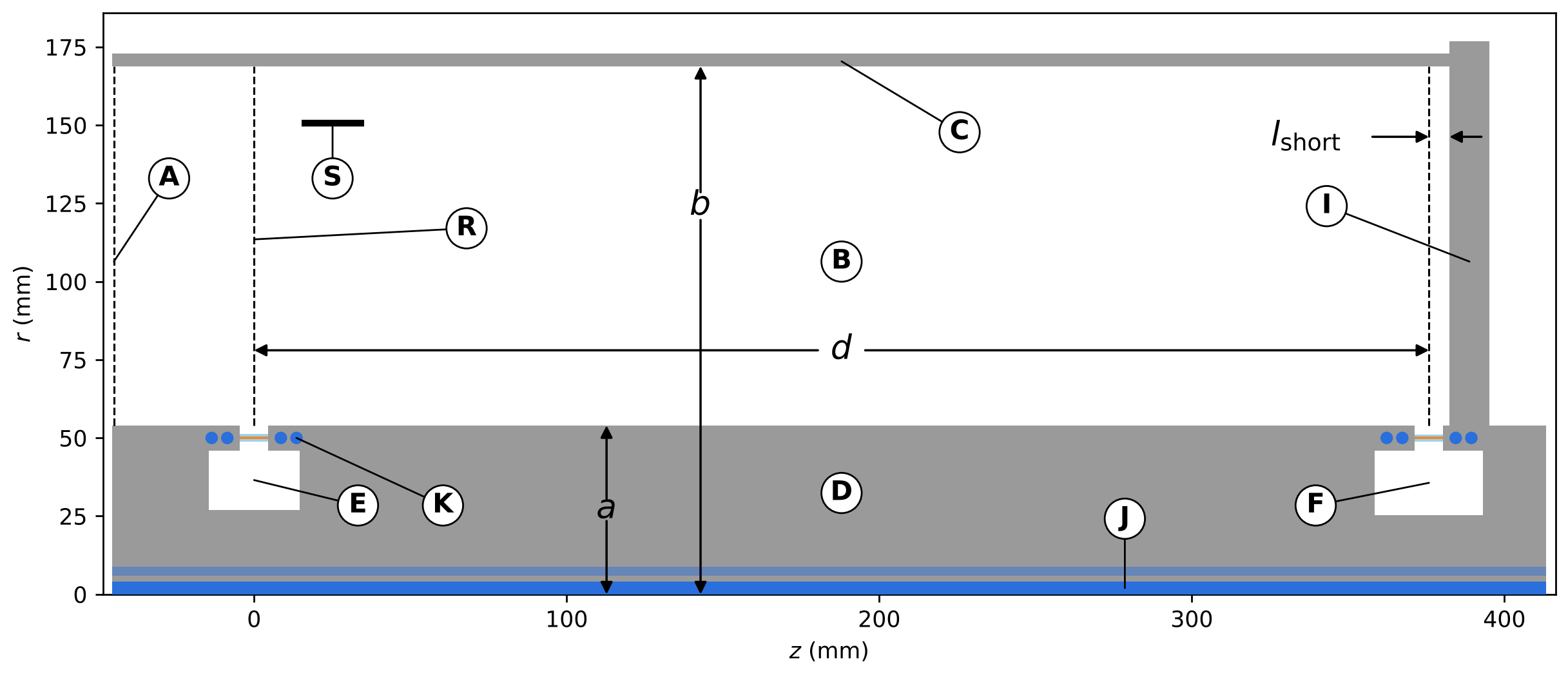}
\caption{\label{fig:structure}Structure of the 400~MHz phase shifter, $r$--$z$ half-section. A, port plane; R, input plane; B, coaxial line; C, outer conductor of the line; D, inner conductor of the line; E, cavity of resonator G; F, cavity of resonator P; I, short plate; J, axial return bore, with the supply bores above it in projection; K, bore tori; S, 20~mm scale bar. The dashed line at resonator P is its reference plane. Dimension lines mark the separation $d$ of the slot centers, the length $l_{\mathrm{short}}$ from the slot center of P to the short, and the radii $a$ and $b$ of the line. Gray is copper, white is vacuum, dark blue is water, gray-blue is the supply bores in projection, orange and light blue are the FE and diamond rings, respectively.}
\end{figure}

Figure~\ref{fig:structure} shows the structure that the circuit of Sec.~\ref{sec:principle} represents, including the cooling channels. The coaxial line (B) lies between its outer conductor (C) and its inner conductor (D) and runs from the port plane (A) to the short (I). The port plane is the plane of the input port. The short is the short-circuited end of the line. The copper plate that closes the line there is called the short plate. The characteristic impedance of the line is
\begin{equation}
\begin{aligned}
Z_{0} &= \frac{\eta_{0}}{2\pi}\ln\frac{b}{a}, \\
\eta_{0} &= \sqrt{\mu_{0}/\varepsilon_{0}} = 376.73\ \Omega,
\end{aligned}
\label{eq:z0}
\end{equation}
with $\eta_{0}$ the impedance of free space and $\mu_{0}$ and $\varepsilon_{0}$ the permeability and permittivity of vacuum. The radius $a$ is an input, and the radius $b$ follows from it (Sec.~\ref{sec:variables}). Equation~(\ref{eq:z0}) then gives the characteristic impedance $Z_{0}$.

Each resonator is built around a cavity inside the inner conductor of the line. The cavity of G is (E) and that of P is (F). The cavity is a vacuum coaxial volume between the inner conductor of the cavity, of radius $r_{\mathrm{in},i}$, and the outer conductor of the cavity, its outer cylindrical wall, at the radius $r_{\mathrm{oc},i}$. The cavity has the length $l_{\mathrm{cav},i}$, it is centered on the slot that joins it to the coaxial line, and copper closes both ends.

The slot is a circumferential gap of width $w_{\mathrm{slot},i}$ in the inner conductor of the line that extends in radius from $r_{\mathrm{oc},i}$ to $a$. Two flat annular copper surfaces bound the slot, one on each side along the axis. They are called the slot faces. The reference plane of a resonator (Sec.~\ref{sec:branchdef}) is the center of its slot, so $d$ is the separation of the slot centers and $l_{\mathrm{short}}$ is measured from the center of the slot of P. The free-space wavenumber at the operating frequency is $\beta = 2\pi f_{0}/c$, where $c$ is the speed of light.

A laminate bridges each slot. Figure~\ref{fig:bridgefull} shows the laminate of G (A). It is a stack of FE wafers and copper spacers, and its capacitance $C_{\mathrm{lam},i}$ is the resonator capacitance. Each wafer is an FE ring of radial width $w_{\mathrm{FE},i}$ between two diamond rings of the same width. The three rings of a wafer are called its ring set. Its radial width is $3w_{\mathrm{FE},i}$. Section~\ref{sec:laminate} gives the laminate in detail. The cavity and the laminate together form the resonator. The copper between the two cavities is called the septum. Its length is $t_{\mathrm{septum}} = d - \left( l_{\mathrm{cav},\mathrm{G}} + l_{\mathrm{cav},\mathrm{P}} \right)/2$.

The coolant flows in circumferential channels of diameter $D_{B}$. These channels are called the bore tori (K). Each resonator has a slot torus beside each face of its laminate and an end torus beyond each slot torus. Straight supply bores parallel to the axis feed the tori, and the coolant returns through the axial return bore (J). Section~\ref{sec:coolant} gives the channels in detail.

For convenience, the model and the finite-difference calculations represent the phase shifter with right-angled corners. In a device built for high power these corners would be rounded, which removes the field singularity at the re-entrant corners of the slot.

\subsection{Inputs, choices, and design variables}\label{sec:variables}

The numbers that define a device fall into five classes.

\textbf{Inputs} are given by the application. They are of three kinds.

\begin{itemize}\setlength{\itemsep}{0pt}
\item
  Specification inputs: the operating frequency $f_{0}$, the FE material, the maximum bias field $E_{\mathrm{max}}$, and the TE$_{11}$ margin $m_{11}$. The TE$_{11}$ mode is the higher-order mode of the line with the lowest cutoff, and $f_{c}$ is its cutoff frequency. The TE$_{11}$ margin is the ratio $m_{11} = f_{c}/f_{0}$. The line impedance $Z_{0}$ may be given in place of the TE$_{11}$ margin.
\item
  The cooling inputs: the coolant inlet temperature $T_{\mathrm{in}}$ and the diameter $D_{B}$ of the bore tori. The bore diameter is a decision on cooling power, since the flow at the maximum velocity scales as $D_{B}^{2}$.
\item
  The line radius $a$, the radius of the inner conductor of the line.
\end{itemize}

The line radius $a$ sets the size of the phase shifter and its power rating. The laminates lie just inside the surface of the inner conductor, so their circumference grows with $a$. For a given highest temperature allowed in the FE, the power rating grows with this circumference, at 400~MHz about in proportion to it. The coolant channels inside the inner conductor and the minimum gap $g_{\mathrm{cav}}$ of a cavity set the smallest line radius (Sec.~\ref{sec:coolant}), and the TE$_{11}$ margin sets the largest. The largest radius is the one at which a line of 10 $\Omega$ has its TE$_{11}$ cutoff at $m_{11} f_{0}$. The program considers no line of lower impedance. Without this floor on the impedance, the largest radius could be up to about 9\% larger. The greatest power rating need not lie at the largest radius (Sec.~\ref{sec:ratings3}). The outer radius $b$ is not an input. It follows from $a$ in one of two ways. Either the TE$_{11}$ margin gives it, or the designer chooses a line impedance $Z_{0}$. A chosen $Z_{0}$ must not exceed the impedance at which the TE$_{11}$ margin is just met. The TE$_{11}$ margin keeps the TE$_{11}$ mode below cutoff, so that all higher modes are evanescent at $f_{0}$. The worked examples use the TE$_{11}$ margin 1.10. Their line impedance is therefore an output, and it differs from device to device. The transition to the impedance of the line of the RF system lies outside the device.

\textbf{Engineering data and material properties} are given by fabrication practice and by measurement. The engineering data are:

\begin{itemize}\setlength{\itemsep}{0pt}
\item
  the minimum copper wall $g_{\mathrm{Cu}}$ between a coolant bore and any other surface;
\item
  the minimum radial gap $g_{\mathrm{cav}}$ between the inner and the outer conductor of a cavity;
\item
  the minimum $w_{\mathrm{min}}$ of the radial width $w_{\mathrm{FE},i}$ of the FE ring;
\item
  the minimum $t_{\mathrm{spc},\mathrm{min}}$ of the spacer thickness;
\item
  the minimum separation $g_{\mathrm{ww}}$ of two water channels;
\item
  the wafer thickness $t_{\mathrm{layer}}$;
\item
  the contact thermal resistance $R_{\mathrm{int}}$ (in m$^{2}$ K/W) at each face between a wafer and copper;
\item
  the maximum coolant velocity $v_{\mathrm{cap}}$ in the tori and the velocity $v_{\mathrm{run}}$ in the straight supply and return bores.
\end{itemize}

The number $n_{\mathrm{bores}}$ of supply bores is not among them. It follows from the channel rule of Sec.~\ref{sec:coolant}. Each resonator has four bore tori, and each torus has one supply bore. Hence $n_{\mathrm{bores}} = 8$.

The material properties are the thermal conductivity $\lambda_{\mathrm{FE}}$, the loss tangent $\tan\delta(T,f)$ and the permittivity $\varepsilon(T,E)$ of the FE at temperature $T$, frequency $f$, and field $E$, and the properties of diamond, copper, and water. Appendix A gives all of them. Of these the loss tangent is the least certain (Sec.~\ref{sec:discussion}).

\textbf{Designer's choices} are three: the limit temperature $T_{\mathrm{lim}}$ of the FE, the number $N_{w}$ of FE wafers per laminate, and the geometric capacitance $C_{0,\mathrm{G}}$ of resonator G. The limit temperature is the highest temperature allowed anywhere in the FE. The geometric capacitance $C_{0,i}$ is the capacitance of the FE rings of a laminate per unit permittivity. It is set by the laminate dimensions. The capacitance $C_{0,\mathrm{P}}$ of resonator P then follows from $C_{0,\mathrm{G}}$ by the balance of the two resonators. The balance is the condition that the two resonators have equal power ratings (Sec.~\ref{sec:balance}). The three choices set the trade between power rating and insertion loss. The procedure presents the information on which they are made.

\textbf{Design variables} are the six parameters that the procedure determines:

\begin{itemize}\setlength{\itemsep}{0pt}
\item
  $C_{0,\mathrm{P}}$, the geometric capacitance of resonator P;
\item
  $l_{\mathrm{cav},\mathrm{G}}$ and $l_{\mathrm{cav},\mathrm{P}}$, the cavity lengths;
\item
  $r_{\mathrm{in},\mathrm{G}}$ and $r_{\mathrm{in},\mathrm{P}}$, the radii of the inner conductors of the cavities;
\item
  $d$, the slot separation.
\end{itemize}

The geometric capacitance $C_{0,\mathrm{P}}$ is a capacitance per unit permittivity, as is $C_{0,\mathrm{G}}$. The other five variables are lengths. At a given permittivity, the capacitance $C_{0,i}$ and the cavity length $l_{\mathrm{cav},i}$ together set the resonance frequency $f_{i}$ and the shunt resistance $R_{\mathrm{sh},i}$ of resonator $i$ (Sec.~\ref{sec:station}).

\textbf{Dimensions set by rule} are all the other dimensions needed to draw the device. Each follows from the inputs, the engineering data, the choices and the design variables by a rule given where it is derived:

\begin{itemize}\setlength{\itemsep}{0pt}
\item
  the outer radius $b$ of the line, from $a$ by the TE$_{11}$ margin (above);
\item
  the center radius $r_{c}$ of the ring set and the radius $r_{\mathrm{oc},i}$ of the outer conductor of the cavity, Eq.~(\ref{eq:radialrules}) (Sec.~\ref{sec:bridge});
\item
  the radial width $w_{\mathrm{FE},i}$ of the FE ring, from $C_{0,i}$ and $N_{w}$ by Eq.~(\ref{eq:clam}), and the width $w_{\mathrm{dia},i} = w_{\mathrm{FE},i}$ of each diamond ring (Sec.~\ref{sec:geometry4});
\item
  the spacer thickness $t_{\mathrm{spc},i}$ (Sec.~\ref{sec:geometry4});
\item
  the slot width $w_{\mathrm{slot},i}$, Eq.~(\ref{eq:slotwidth}) (Sec.~\ref{sec:geometry4});
\item
  the length $l_{\mathrm{short}} = w_{\mathrm{slot},\mathrm{P}}/2 + g_{\mathrm{Cu}}$ from the slot of P to the short, kept at the smallest value that the construction allows, because a greater length lowers the performance (Secs.~\ref{sec:steps} and \ref{sec:discussion});
\item
  the positions of the bore tori (Sec.~\ref{sec:bridge}), and the supply bores, the return bore, and the orifices of the coolant network (Sec.~\ref{sec:coolant}).
\end{itemize}

\subsection{Radii of the laminate and the cavity}\label{sec:bridge}

The radii of the laminate and of the cavity are not design variables. They follow by rule from the line radius $a$, the bore diameter $D_{B}$ and the wall $g_{\mathrm{Cu}}$. The rule is the same for both resonators and for every cavity length:
\begin{equation}
\begin{aligned}
r_{c} &= a - \frac{D_{B}}{2} - g_{\mathrm{Cu}}, \\
r_{\mathrm{oc}} &= a - D_{B} - 2g_{\mathrm{Cu}}.
\end{aligned}
\label{eq:radialrules}
\end{equation}

Here $r_{c}$ is the center radius of the ring set of both resonators. The radius $r_{\mathrm{oc}}$ is that of the outer conductor of a cavity that is longer than its slot, so $r_{\mathrm{oc},i} = r_{\mathrm{oc}}$ for such a cavity.

\begin{figure}[htbp]
\includegraphics[width=0.50\textwidth]{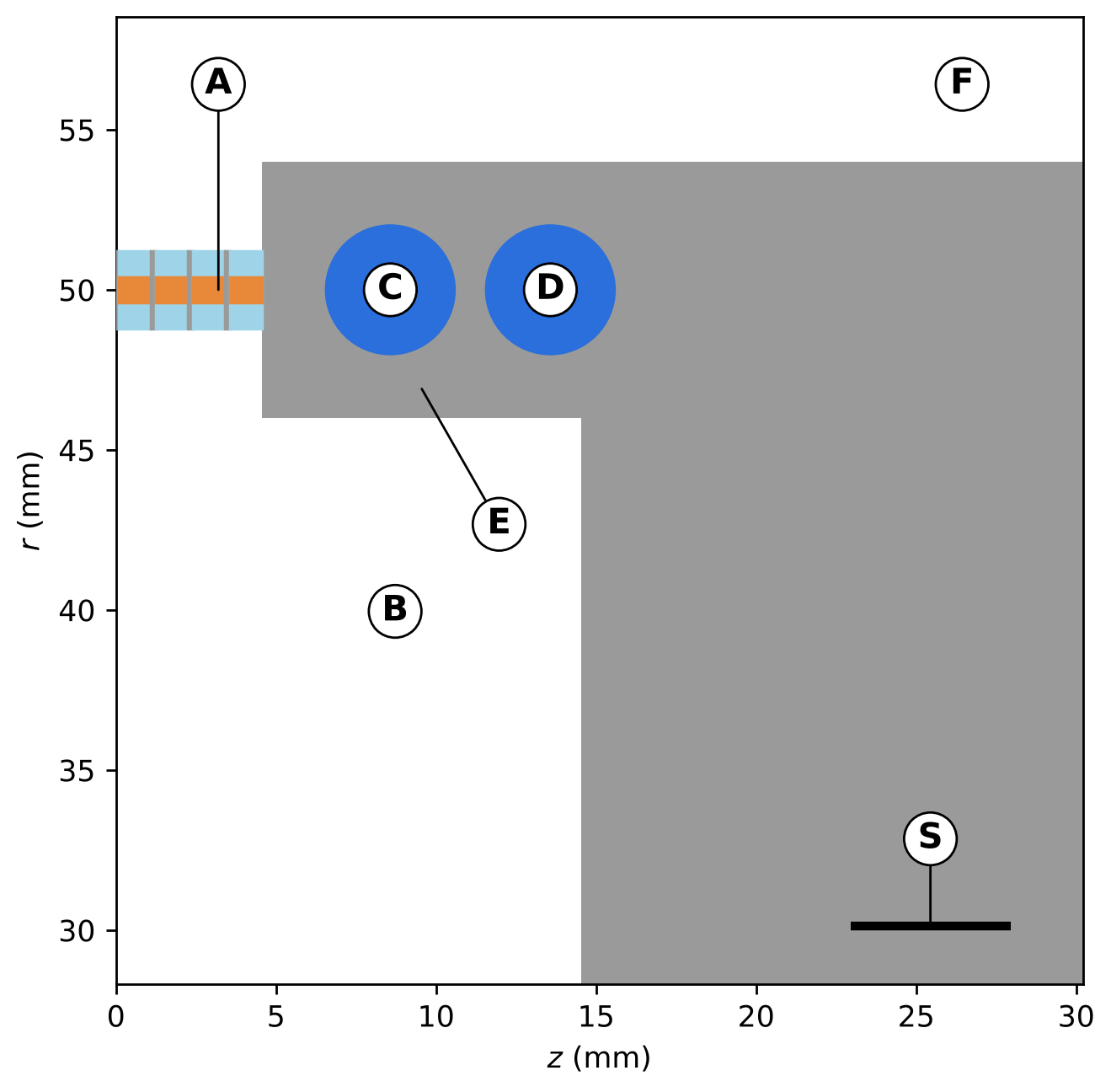}
\caption{\label{fig:bridgefull}Resonator G of the 400~MHz phase shifter, $r$--$z$ half-section, $z$ from the slot center. A, laminate; B, cavity; C, slot torus; D, end torus; E, outer conductor of the cavity; F, coaxial line; S, 5~mm scale bar.}
\end{figure}

Figure~\ref{fig:bridgefull} shows resonator G of the 400~MHz phase shifter. Each slot torus (C) lies beside the slot. It is centered at the radius $r_{c}$ and at $|z| = w_{\mathrm{slot},i}/2 + g_{\mathrm{Cu}} + D_{B}/2$ from the slot center. The laminate (A) is centered on the same radius, so that the conduction path from the laminate to the coolant is direct. The outer conductor of the cavity lies inside the inner conductor of the line, separated from it by the slot torus and its two walls. The copper quality factor of the cavity rises with its radius $r_{\mathrm{oc}}$. The radius is therefore made as large as the wall $g_{\mathrm{Cu}}$ to the torus allows.

\begin{figure}[htbp]
\includegraphics[width=0.50\textwidth]{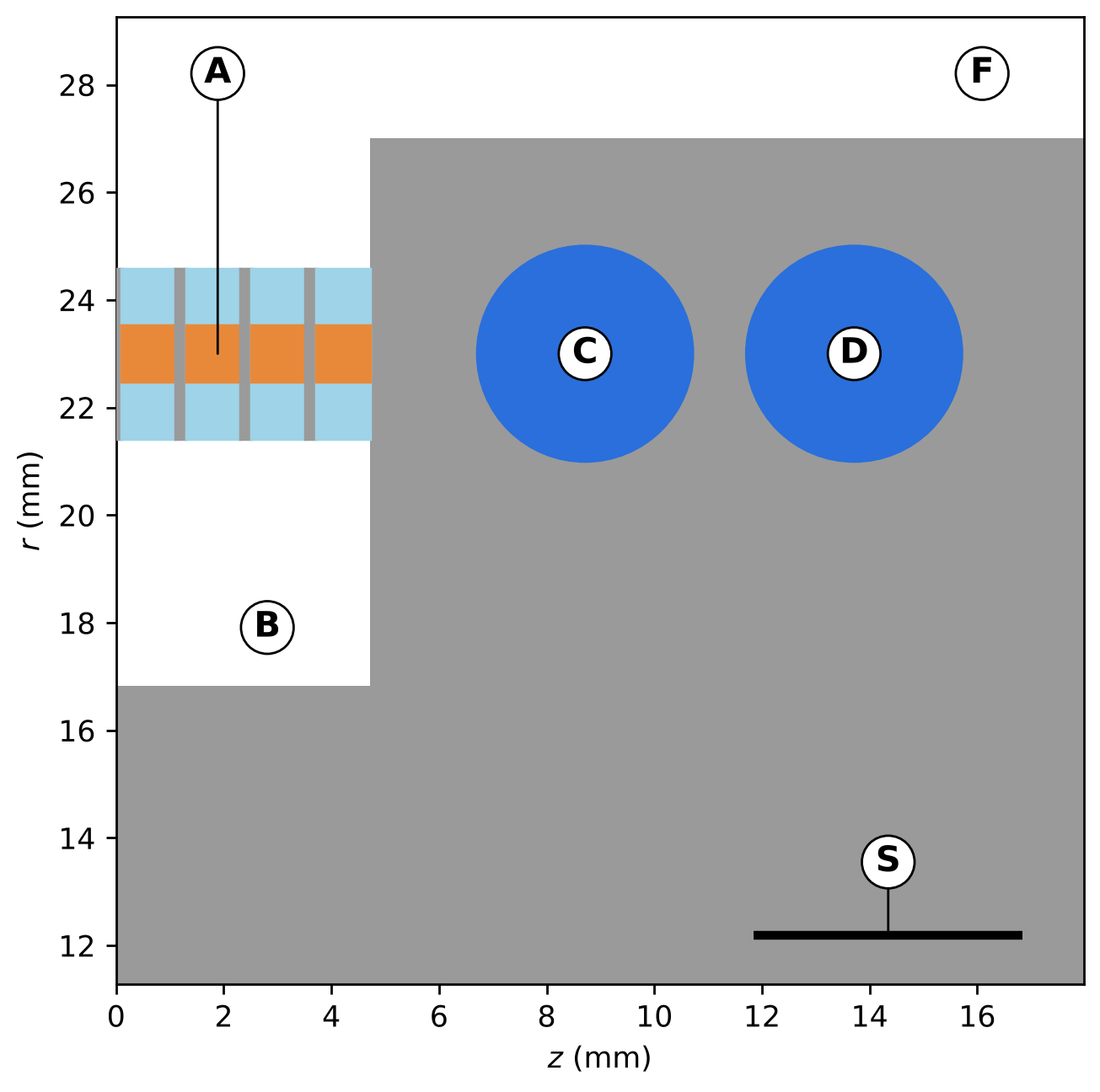}
\caption{\label{fig:bridgeshort}Resonator G of the 1.3~GHz phase shifter, whose cavity is as long as its slot, $r$--$z$ half-section, $z$ from the slot center. A, laminate; B, cavity; C, slot torus; D, end torus; F, coaxial line; S, 5~mm scale bar.}
\end{figure}

The cavity is at least as long as its slot. For the resonator to be resonant at $f_{0}$, a smaller radius $r_{\mathrm{in},i}$ of the inner conductor of the cavity requires a shorter cavity (Sec.~\ref{sec:qcu}). The radius $r_{\mathrm{in},i}$ therefore cannot be smaller than the one at which the cavity is as long as the slot, $l_{\mathrm{cav},i} = w_{\mathrm{slot},i}$. The cavity is then the slot itself, from the laminate down to $r_{\mathrm{in},i}$ (Fig.~\ref{fig:bridgeshort}). Its end walls are the slot faces, and the laminate serves as its outer conductor. The radius of its outer conductor is then that of the inner rim of the laminate, $r_{\mathrm{oc},i} = r_{c} - 3w_{\mathrm{FE},i}/2$. The radii of the laminate and of the tori are those of Eq.~(\ref{eq:radialrules}) in this case as well.

\subsection{Specifications and the limit temperature}\label{sec:specs}

The design starts from the inputs of Sec.~\ref{sec:variables} and from two requirements set by the device itself. The first is an endless phase range, that is, continuous phase rotation through $2\pi$. The second is a coaxial port and line, whose impedance follows from the design. There is no separate performance objective. Insertion loss is traded against power rating (Sec.~\ref{sec:determination}). The problem is therefore an optimization with a trade, not a problem with a single optimum. The designer makes this trade through the choices of $T_{\mathrm{lim}}$, $N_{w}$, and $C_{0,\mathrm{G}}$ (Sec.~\ref{sec:determination}). With these three chosen, the power ratings and the insertion loss follow together. The coolant flow is not a free specification either. The maximum velocity and the layout of the cooling channels set it.

The power ratings are results. The power rating under rotation, $P_{\mathrm{rot}}$, applies to a phase that rotates continuously. The power rating in dwell, $P_{\mathrm{dwell}}$, applies to a phase that is held until the temperatures settle. Section~\ref{sec:chain} defines both. The two power ratings and the insertion loss quoted with them are together called the ratings. The rails, the loss tangent of the FE and the resistivity of the copper of the resonators are evaluated at one temperature $T$. The ratings are evaluated at $T = T_{\mathrm{lim}}$.

The limit temperature $T_{\mathrm{lim}}$ is one of the designer's choices (Sec.~\ref{sec:tlim}). The loss data of the FE end at 50~\textdegree{}C (Appendix A). The procedure therefore accepts no $T_{\mathrm{lim}}$ above 50~\textdegree{}C.

\section{The laminate}\label{sec:laminate}

The laminate is the capacitance of a resonator. It also contributes part of the resonator inductance and part of its loss, and Sec.~\ref{sec:station} needs all three. Section~\ref{sec:geometry4} gives the geometry of the laminate, Sec.~\ref{sec:capacitance} its capacitance, Sec.~\ref{sec:gap} its exact radial-line model, and Sec.~\ref{sec:tnet} the lowest-order form of that model, which is a T-network. Section~\ref{sec:spacer} gives the computation of the spacer thickness.

\subsection{Geometry}\label{sec:geometry4}

This subsection describes the stack of wafers and spacers that forms the laminate.

\begin{figure}[htbp]
\includegraphics[width=0.66\textwidth]{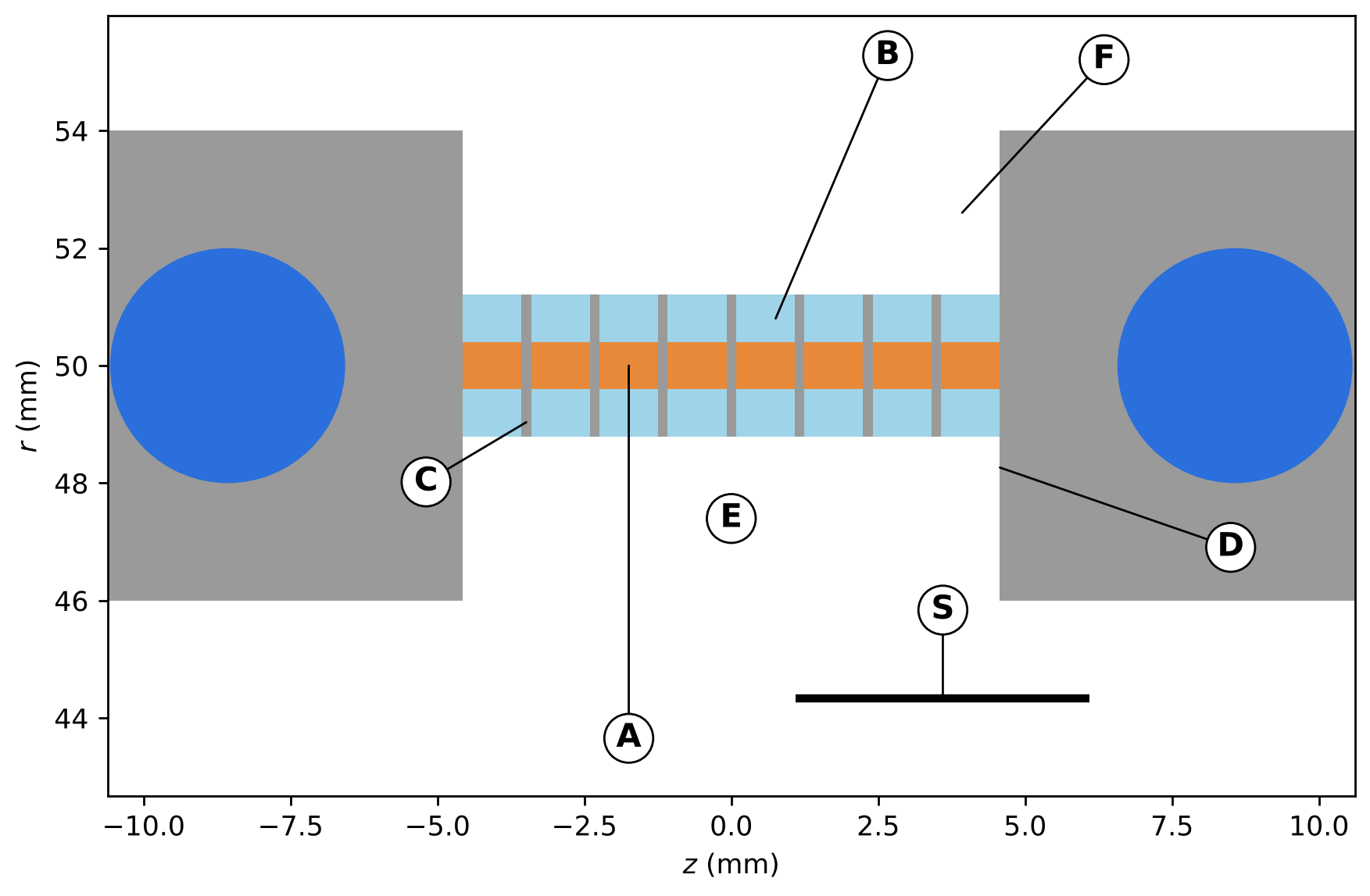}
\caption{\label{fig:laminate}Laminate of resonator G of the 400~MHz phase shifter, $r$--$z$ half-section. A, FE ring; B, diamond rings; C, copper spacers; D, slot face; E, pocket; F, recess well; S, 5~mm scale bar. The bore tori beside the laminate are in dark blue.}
\end{figure}

Figure~\ref{fig:laminate} shows the cross section of the laminate in the $r$--$z$ plane. It is a stack of $N_{w}$ wafers alternating with copper spacers (C) between the two slot faces (D). Each wafer, of thickness $t_{\mathrm{layer}}$, is an FE ring (A) of radial width $w_{\mathrm{FE},i}$ between two diamond rings (B) of radial width $w_{\mathrm{dia},i}$. Each copper spacer, of thickness $t_{\mathrm{spc},i}$, is an intermediate electrode, and the slot faces are the end electrodes; together they form the electrode copper. The spacers span the radial extent of the laminate, from its inner rim at the radius $r_{I}$ to its outer rim at $r_{O}$, and no farther. The inner rim faces the cavity across the pocket (E). The pocket extends from $r_{\mathrm{oc},i}$, the radius of the outer conductor of the cavity, to $r_{I}$. The outer rim faces the coaxial line across the recess well (F). The recess well extends from $r_{O}$ to $a$, the radius of the inner conductor of the line. The pocket (below the laminate) and the recess well (above the laminate) are the vacuum gaps of the full slot width. The $N_{w}$ wafers and $N_{w} - 1$ spacers fill the slot, so that
\begin{equation}
w_{\mathrm{slot},i} = N_{w}\, t_{\mathrm{layer}} + \left( N_{w} - 1 \right)\, t_{\mathrm{spc},i}.
\label{eq:slotwidth}
\end{equation}

Each resonator has its laminate, with a common wafer count $N_{w}$. The FE widths $w_{\mathrm{FE},i}$ are set by the capacitances $C_{0,i}$ through Eq.~(\ref{eq:clam}). The diamond rings have the width of the FE ring, $w_{\mathrm{dia},i} = w_{\mathrm{FE},i}$. The face area of the two diamond rings together is then twice that of the FE ring. The FE part and the diamond part of the laminate capacitance both scale with $w_{\mathrm{FE},i}$. At a given $C_{0,i}$ the laminate capacitance is therefore the same for every wafer count. The wafer count and the capacitance can then be chosen independently (Sec.~\ref{sec:determination}).

The FE ring and the diamond rings are separate parts, with no thermal contact across their radial faces. The heat of the FE therefore leaves the FE ring through its two flat faces, into the copper on either side (Sec.~\ref{sec:chain}). In a spacer the heat spreads radially to the diamond rings. The diamond rings conduct it along the axis, from spacer to spacer, to the slot faces. In the three phase shifters of Sec.~\ref{sec:examples}, 86 to 87\% of the FE heat enters the slot faces from the diamond rings. The rest enters them directly from the FE rings of the two end wafers.

The tuning ratio of the laminate is the ratio of its capacitance at the high rail to its capacitance at the low rail. A wider diamond ring cools the FE better, but it lowers this tuning ratio (Sec.~\ref{sec:capacitance}) and so raises the insertion loss. The width of the diamond rings is set by rule and is not optimized.

The center radius of the ring set is $r_{c}$ (Sec.~\ref{sec:bridge}), so that $r_{I} = r_{c} - 3w_{\mathrm{FE},i}/2$ and $r_{O} = r_{c} + 3w_{\mathrm{FE},i}/2$.

The spacer thickness is $t_{\mathrm{spc},i} = \max\left( t_{\mathrm{spc},\mathrm{min}},\,t_{\mathrm{opt},i} \right)$. Here $t_{\mathrm{spc},\mathrm{min}}$ is the minimum spacer thickness, and $t_{\mathrm{opt},i}$ is the thickness at which the peak FE temperature of the laminate is lowest. A thicker spacer lowers the radial thermal resistance of the copper but lengthens the axial path of the heat to the slot faces. Section~\ref{sec:spacer} gives the computation of $t_{\mathrm{opt},i}$.

\subsection{Capacitance}\label{sec:capacitance}

Each wafer is a parallel-plate capacitor between two copper faces, with the FE ring and the two diamond rings in parallel. The wafers are in series: they carry the same current, and their voltages add. Hence
\begin{equation}
C_{\mathrm{lam},i} = \frac{\varepsilon_{0}\left( \varepsilon_{i}A_{\mathrm{FE},i} + \varepsilon_{\mathrm{dia}}A_{\mathrm{dia},i} \right)}{N_{w}\,t_{\mathrm{layer}}} = C_{0,i}\,\varepsilon_{i} + C_{\mathrm{dia},i}.
\label{eq:clam}
\end{equation}

Here $A_{\mathrm{FE},i} = 2\pi r_{c}w_{\mathrm{FE},i}$ is the area of one flat face of the FE ring, and $A_{\mathrm{dia},i} = 2A_{\mathrm{FE},i}$ is the area of one flat face of the two diamond rings together. The permittivity of diamond is $\varepsilon_{\mathrm{dia}} = 5.7$ (Appendix A). The FE part is $C_{0,i}\varepsilon_{i}$, with $\varepsilon_{i}$ the permittivity of the FE and $C_{0,i} = 2\pi\varepsilon_{0}r_{c}w_{\mathrm{FE},i}/(N_{w}t_{\mathrm{layer}})$. The diamond part $C_{\mathrm{dia},i}$ is the capacitance of the diamond rings. It does not tune. It is the fixed part of the capacitance, and it lowers the tuning ratio of $C_{\mathrm{lam},i}$ below that of the FE. With loss, each permittivity is multiplied by the factor $\left( 1 - j\tan\delta \right)$, with $\tan\delta$ the loss tangent of the material.

\subsection{Radial-line model of the laminate}\label{sec:gap}

The capacitance of Sec.~\ref{sec:capacitance} treats each wafer as a lumped capacitor. The RF current, however, reaches the wafers by flowing radially along the copper faces, so the laminate also has an inductance and a copper loss. The space between two neighboring copper faces, which one wafer fills, is called a gap of the laminate. This subsection models each gap as a radial transmission line, which gives all three.

\emph{Current path.} The copper skin depth at 400~MHz is 3.3~$\mu$m. A thin spacer, $t_{\mathrm{spc}} = 0.125$~mm, is 38 skin depths thick. The two faces of a spacer therefore carry separate currents, which join only around the spacer rims. The current crosses each wafer axially as displacement current, runs radially along the copper faces, and turns around a spacer rim into the next gap; its path is a meander. The meander is the path of the current only. The power flows radially in every gap. The gaps are $N_{w}$ radial lines side by side, and the wave passes through all of them at the same time. The laminate is therefore a two-port. A two-port is a network with two pairs of terminals. Here each pair is the two faces of the slot, taken at one radius. Port 1 is at the inner rim $r_{I}$, on the cavity side. Port 2 is at the outer rim $r_{O}$, on the line side. The voltage of a port is the voltage between the two slot faces at that radius. The current of a port is the radial current that enters on one face and returns on the other.

\emph{Gap.} Each gap between two copper faces is a radial transmission line, as in the impedance treatment of the ferroelectric fast reactive tuner \cite{BenZvietal24}. Its series impedance and shunt admittance per unit radius are
\begin{equation}
\begin{aligned}
Z'(r) &= \frac{z_{g}}{r}, \\
Y'(r) &= j\omega C_{g}(\varepsilon)\, r, \\
z_{g} &= \frac{R_{s}}{\pi} + j\omega\frac{\mu_{0}t_{g}}{2\pi}, \\
C_{g} &= \frac{2\pi\varepsilon_{0}\varepsilon\,\left( 1 - j\tan\delta \right)}{t_{g}}.
\end{aligned}
\label{eq:gap}
\end{equation}

Here $r$ is the radius, $\omega = 2\pi f_{0}$ the angular frequency at the operating frequency $f_{0}$, $t_{g}$ the gap thickness, $R_{s} = \sqrt{\pi f_{0}\mu_{0}\rho_{\mathrm{Cu}}(T)}$ the surface resistance of copper at the temperature $T$, with $\rho_{\mathrm{Cu}}$ the resistivity of copper (Appendix A 4), and $z_{g}$ and $C_{g}$ the coefficients of the gap. The inductive term follows from the azimuthal magnetic field $I/2\pi r$ of a radial current $I$ across the gap $t_{g}$, and the resistive term from the two faces that each carry $I$ over the width $2\pi r$. Within one ring of a wafer the permittivity is uniform. The square of the radial propagation constant, $\gamma_{r}^{2} = Z' Y'$, then does not depend on $r$. Each ring therefore has the exact solution
\begin{equation}
\begin{aligned}
I(r) &= r\left[ A\, J_{1}\left( k_{r}r \right) + B\, Y_{1}\left( k_{r}r \right) \right], \\
k_{r} &= - j\gamma_{r}, \\
V(r) &= - \frac{1}{Y'(r)}\frac{dI}{dr},
\end{aligned}
\label{eq:radial}
\end{equation}
with $J_{1}$ and $Y_{1}$ the Bessel functions of first order, $A$ and $B$ constants, $I$ the radial current, and $V$ the gap voltage.

\emph{Gap two-port.} Each gap is a two-port with terminals at the two rims, $r_{I}$ and $r_{O}$. Its $2 \times 2$ open-circuit impedance matrix $Z_{m}$ relates the gap voltages at the two rims to the radial currents entering there.

\emph{Laminate and resonator.} A laminate gap has $t_{g} = t_{\mathrm{layer}}$. The pocket and the recess well are vacuum radial lines with the gap thickness equal to the slot width, $t_{g} = w_{\mathrm{slot},i}$, and with $\varepsilon = 1$. The $N_{w}$ gaps are electrically in series, so their impedance matrices add, $Z_{\mathrm{stack}} = \sum_{n}Z_{m}\left( \varepsilon_{n},\tan\delta_{n} \right)$, with $\varepsilon_{n}$ and $\tan\delta_{n}$ the permittivity and loss tangent of gap $n$. In series means that at each rim every gap carries the same current, and the gap voltages add. The gaps are not traversed one after the other. The complete resonator is the cascade of recess well, laminate, pocket, and cavity, as seen from the coaxial line at the radius $a$. Within the radial-line description this cascade is exact. The fields at the rims, beyond the radial line, are treated in Sec.~\ref{sec:station}.

\subsection{The T-network}\label{sec:tnet}

The radial-line solution is exact but not transparent. Because the laminate is small compared with the radial wavelength, it reduces to a T-network of two series arms, inductive and with copper loss, and one capacitive shunt arm. This network is the form used in the resonator circuit of Sec.~\ref{sec:stationckt}.

To lowest order in the electrical width $k_{r}\left( r_{O} - r_{I} \right)$ of the laminate, each two-port of Sec.~\ref{sec:gap} is a T-network. The small parameter is not $k_{r}r$, which exceeds 3 in the examples of Sec.~\ref{sec:examples}. The T-network is an approximation at every frequency, and its relative error is of the order of the square of the electrical width. The width is largest over the FE ring, where the permittivity is high.

The T-network is the laminate model of the lowest-order circuit (Sec.~\ref{sec:stationckt}). The detailed resonator model uses the radial line itself (Sec.~\ref{sec:oddmm}).

The copper fixes the axial field across each gap, so the crossing current density is proportional to $\varepsilon$. The series impedance per unit radius is $z_{g}/r$ {[}Eq.~(\ref{eq:gap}){]}. A constant radial current between the radii $r_{1}$ and $r_{2}$ therefore sees the impedance $z_{g}\ln\left( r_{2}/r_{1} \right)$. In the laminate the radial current is not constant, because it crosses the wafers gradually. The series impedance of a gap then enters the three arms of the T-network through the three dimensionless coefficients $\ln\left( r_{x}/r_{I} \right)$, $\ln\left( r_{O}/r_{x} \right)$ and $\kappa$. They follow from the fraction $u(r)$ of the current that enters at the inner rim and still flows radially at $r$, with the outer rim open:
\begin{equation}
\begin{aligned}
u(r) &= \frac{\int_{r}^{r_{O}}\varepsilon(r')\, r' dr'}{\int_{r_{I}}^{r_{O}}\varepsilon(r')\, r' dr'}, \\
\ln\frac{r_{x}}{r_{I}} &= \int_{r_{I}}^{r_{O}}\frac{u}{r}\, dr, \\
\ln\frac{r_{O}}{r_{x}} &= \int_{r_{I}}^{r_{O}}\frac{1 - u}{r}\, dr, \\
\kappa &= \int_{r_{I}}^{r_{O}}\frac{u\,(1 - u)}{r}\, dr,
\end{aligned}
\label{eq:u}
\end{equation}
with $\varepsilon(r)$ the permittivity of the ring at the radius $r$. In the FE ring it is the permittivity of the command. The radius $r_{x}$ is the mean radius at which the current crosses; integration by parts gives $\ln\left( r_{x}/r_{I} \right) = \int\varepsilon r\ln\left( r/r_{I} \right)\, dr/\int\varepsilon r\, dr$. The dimensionless coefficient $\kappa$ measures the radial spread over which the current crosses. It is called the meander coefficient.

The three arms follow from one iteration of the telegrapher's equations, $dV/dr = - Z' I$ and $dI/dr = - Y' V$. Port 1 is the inner rim and port 2 the outer rim. The currents $I_{I}$ and $I_{O}$ enter the gap at the two rims. To lowest order the gap voltage $V$ is uniform in $r$. The current that crosses the gap is then $j\omega CV = I_{I} + I_{O}$, with $C$ the capacitance of one gap, and the radial current is $I(r) = I_{I}u - I_{O}(1 - u)$.

This current drops the voltage along the copper faces, $dV/dr = - z_{g}I/r$. The crossing current is then $j\omega C$ times the mean of $V$ over the gap, weighted by $\varepsilon r$. An integration by parts gives this mean as $V\left( r_{I} \right) - z_{g}\int uI\,dr/r$. The two rim voltages follow, and the open-circuit impedances per gap are
\begin{equation}
\begin{aligned}
Z_{11} &= \frac{1}{j\omega C} + z_{g}\int\frac{u^{2}}{r}\,dr, \\
Z_{22} &= \frac{1}{j\omega C} + z_{g}\int\frac{(1 - u)^{2}}{r}\,dr, \\
Z_{12} &= \frac{1}{j\omega C} - z_{g}\int\frac{u(1 - u)}{r}\,dr.
\end{aligned}
\label{eq:z11}
\end{equation}

\begin{figure}[htbp]
\includegraphics[width=0.80\textwidth]{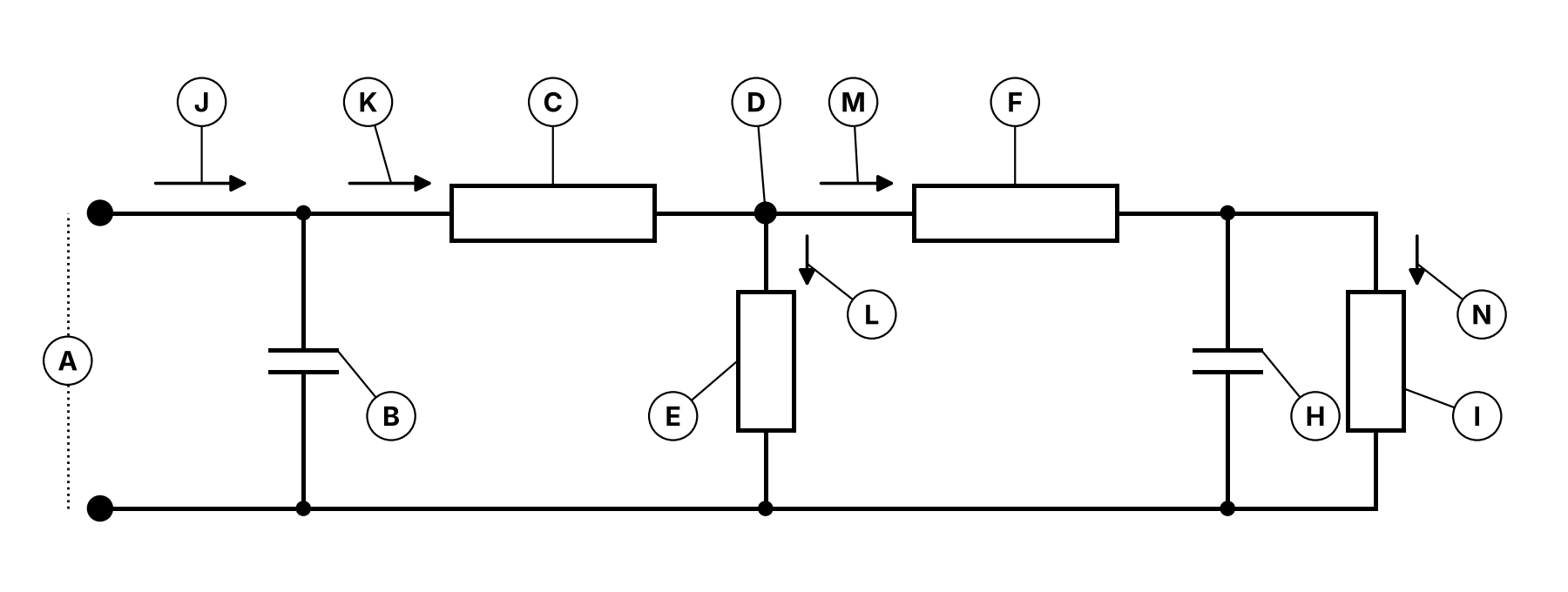}
\caption{\label{fig:rescircuit}Lowest-order circuit of resonator $i$, seen from the coaxial line. The upper line is one slot face, from its outer edge at $r = a$ (left) to the cavity port at $r = r_{\mathrm{oc},i}$ (right). The lower line is the other slot face. A, the resonator terminals, which are the two edges of the slot opening at $r = a$. B, $C_{\mathrm{well},i}$, the capacitance between the slot faces across the recess well. C, $Z_{\mathrm{ls},i}$, the line-side series arm. It is the impedance of the current path along the slot faces between $r = a$ and the mean crossing radius $r_{x}$. D, the T-network node, which is the slot face at $r_{x}$. E, $Z_{\mathrm{sh},i}$, the shunt arm. It is the laminate capacitance between the slot faces, with its dielectric loss. F, $Z_{\mathrm{cs},i}$, the cavity-side series arm. It is the impedance of the current path along the slot faces between $r_{x}$ and the cavity port. H, $C_{\mathrm{pk},i}$, the capacitance between the slot faces across the pocket. I, $Z_{\mathrm{cav},i}$, the impedance of the cavity at the cavity port. J, $I_{s,i}$, the current entering the resonator terminals. K, $I_{r}$, the current in the line-side arm. L, $I_{\mathrm{sh}}$, the current in the shunt arm. M, $I_{c}$, the current in the cavity-side arm. N, $I_{\mathrm{cav}}$, the current in the cavity.}
\end{figure}

The two series arms are $Z_{11} - Z_{12}$ and $Z_{22} - Z_{12}$, with $u^{2} + u(1 - u) = u$. The shunt arm is $Z_{12}$. The pocket and the recess well enter as short series sections. The T-network of resonator $i$ has two series arms and one shunt arm:
\begin{equation}
\begin{aligned}
Z_{\mathrm{cs},i} &= z_{\mathrm{slot},i}\ln\frac{r_{I}}{r_{\mathrm{oc},i}} + N_{w}\, z_{g}\ln\frac{r_{x}}{r_{I}}, \\
Z_{\mathrm{ls},i} &= z_{\mathrm{slot},i}\ln\frac{a}{r_{O}} + N_{w}\, z_{g}\ln\frac{r_{O}}{r_{x}}, \\
Z_{\mathrm{sh},i} &= \frac{1}{j\omega C_{\mathrm{lam},i}} - N_{w}\, z_{g}\,\kappa, \\
M_{i} &= \frac{N_{w}\,\mu_{0}t_{\mathrm{layer}}\,\kappa}{2\pi}, \\
L_{\mathrm{cs},i} &= \frac{\mathrm{Im}\,Z_{\mathrm{cs},i}}{\omega} = \frac{\mu_{0}}{2\pi}\left[ w_{\mathrm{slot},i}\ln\frac{r_{I}}{r_{\mathrm{oc},i}} + N_{w}\,t_{\mathrm{layer}}\ln\frac{r_{x}}{r_{I}} \right],
\end{aligned}
\label{eq:tarms}
\end{equation}
with $z_{g}$ of Eq.~(\ref{eq:gap}) at $t_{g} = t_{\mathrm{layer}}$ and $z_{\mathrm{slot},i}$ the same coefficient at $t_{g} = w_{\mathrm{slot},i}$. The two conductors of the T-network are the two faces of the slot. The three arms meet at its central node. To lowest order the voltage at the node is the voltage between the two slot faces across the laminate, which is the voltage on the laminate capacitance. The radius $r_{x}$ divides the radial current path between the two series arms. The shunt arm $Z_{\mathrm{sh},i}$ is the capacitance between the two slot faces through the laminate, $C_{\mathrm{lam},i}$. The dielectric loss of the laminate belongs to this arm. The cavity-side arm $Z_{\mathrm{cs},i}$ is the impedance of the radial current path between the cavity port and $r_{x}$, through the pocket and the laminate. The cavity port is the cylinder $r = r_{\mathrm{oc},i}$ under the slot, where the cavity opens into the slot. The inductance $L_{\mathrm{cs},i}$ of the cavity-side arm is that of the magnetic flux between the slot faces over this span. The line-side arm $Z_{\mathrm{ls},i}$ is the impedance of the radial current path between $r_{x}$ and the line at $r = a$, through the laminate and the recess well. The resistance of each series arm is that of the copper faces that carry the radial current. Figure~\ref{fig:rescircuit} shows the three arms within the lowest-order circuit of the resonator (Sec.~\ref{sec:stationckt}).

A series arm treats the current as constant up to $r_{x}$ and zero beyond. The current in fact falls gradually across the rings. The magnetic energy is therefore smaller than a series arm assumes. The inductance $M_{i}$ of Eq.~(\ref{eq:tarms}) corrects for the difference. It is the lossless part of the term $N_{w}z_{g}\kappa$, and it enters the shunt arm with a negative sign. If all the current crossed at $r_{x}$, $\kappa$ and $M_{i}$ would vanish.

The pocket and the recess well also hold electric field across the whole slot. To lowest order they add the parallel-plate vacuum capacitances
\begin{equation}
\begin{aligned}
C_{\mathrm{pk},i} &= \frac{\varepsilon_{0}\pi\,\left( r_{I}^{2} - r_{\mathrm{oc},i}^{2} \right)}{w_{\mathrm{slot},i}}, \\
C_{\mathrm{well},i} &= \frac{\varepsilon_{0}\pi\,\left( a^{2} - r_{O}^{2} \right)}{w_{\mathrm{slot},i}}.
\end{aligned}
\label{eq:cpk}
\end{equation}

Each is the capacitance between the two slot faces over a vacuum annulus. The capacitance $C_{\mathrm{pk},i}$ is that of the pocket, from $r_{\mathrm{oc},i}$ to $r_{I}$. It lies across the cavity-side port of the T-network. The capacitance $C_{\mathrm{well},i}$ is that of the recess well, from $r_{O}$ to $a$. It lies across the line-side port.

\subsection{Spacer thickness}\label{sec:spacer}

The thickness $t_{\mathrm{opt},i}$ of Sec.~\ref{sec:geometry4} is the spacer thickness at which the peak FE temperature of the laminate is lowest. It is found from a conduction solution of the laminate alone.

The solution is axisymmetric and covers the wafers and the spacers. Both slot faces are held at one temperature through the contact resistance $R_{\mathrm{int}}$. The contact resistance also acts at every face between a wafer and a spacer. The rims are adiabatic, and so are the radial faces between the FE and diamond rings.

The solution has two heat sources. The heat of the dielectric is placed in the FE rings, uniform over their volume. The heat of the electrode faces lies on the faces of the spacers, with the radial distribution $(u/r)^{2}$ of the loss of the radial current {[}Eq.~(\ref{eq:u}){]}.

The heat of the spacer faces is $\rho_{i}$ times the heat of the dielectric, with $\rho_{i} = [ (N_{w} - 1)/N_{w} ] (R_{s}/\pi)\int u^{2}/r\,dr\,/\,\mathrm{Re}[ 1/(j\omega C) ]$. The integral runs from $r_{I}$ to $r_{O}$. It is the electrode term of $Z_{11}$ in Eq.~(\ref{eq:z11}), so the current enters at the inner rim. $C$ is the capacitance of one gap, with the loss tangents of the FE and the diamond. The factor $(N_{w} - 1)/N_{w}$ keeps only the interior faces, because the two slot faces bound this solution.

The fraction $u$ and the capacitance $C$ are taken at the permittivity $\varepsilon_{\mathrm{rail},i}$ of the rail at which the resonator is resonant. This is the high rail for G and the low rail for P. The loss tangents and the surface resistance $R_{s}$ are taken at $T_{\mathrm{lim}}$.

The peak FE temperature of this solution has a minimum in the spacer thickness. The thickness at the minimum is $t_{\mathrm{opt},i}$.

\section{Resonator}\label{sec:station}

A resonator comprises a laminate (Sec.~\ref{sec:laminate}) and a cavity. This section gives its impedance seen from the coaxial line, in two forms. The lowest-order circuit (Secs.~\ref{sec:cavity} to \ref{sec:qcu}) is a closed form. The second form is called the detailed resonator model (Secs.~\ref{sec:pi} to \ref{sec:resonance}). It solves the slot and the cavity as radial lines, with every copper and dielectric loss of the resonator inside them. The design procedure of Sec.~\ref{sec:determination} has four steps. Step 1 uses the lowest-order circuit. Steps 2 to 4 and the ratings use the detailed resonator model.

\subsection{The cavity}\label{sec:cavity}

The cavity supplies the inductance of the resonator. It is a coaxial line of length $l_{\mathrm{cav},i}$, shorted at both end walls (Sec.~\ref{sec:geometry}). It is inductive as long as it is shorter than half a wavelength.

In the lowest-order circuit the cavity is driven at its middle plane, where the slot lies. Seen from that plane, each half of the cavity is a line of length $l_{\mathrm{cav},i}/2$ shorted at its end wall. The two halves are in series. A shorted line of length $l$ has the input reactance $Z_{c}\tan\beta l$, and a reactance $X$ of quality factor $Q$ has the series resistance $X/Q$. The impedance of the cavity at the operating frequency is therefore
\begin{equation}
\begin{aligned}
Z_{\mathrm{cav},i} &= R_{\mathrm{cav},i} + jX_{\mathrm{cav},i}, \\
X_{\mathrm{cav},i} &= 2Z_{c,i}\tan\frac{\beta l_{\mathrm{cav},i}}{2}, \\
R_{\mathrm{cav},i} &= \frac{X_{\mathrm{cav},i}}{Q_{\mathrm{cu},i}}, \\
Z_{c,i} &= \frac{\eta_{0}}{2\pi}\ \ln\frac{r_{\mathrm{oc},i}}{r_{\mathrm{in},i}}.
\end{aligned}
\label{eq:zcav}
\end{equation}

Here $R_{\mathrm{cav},i}$ and $X_{\mathrm{cav},i}$ are the resistance and reactance of the cavity, $Z_{c,i}$ is the characteristic impedance of the cavity as a coaxial line, and $Q_{\mathrm{cu},i}$ is the copper quality factor of the cavity {[}Eq.~(\ref{eq:qcu}){]}. Equation~(\ref{eq:zcav}) takes the drive at a single plane, as if the slot had no width. In the structure the slot has the width $w_{\mathrm{slot},i}$, and the voltage that drives the cavity is applied across this width. The field under the slot is also not the field of a coaxial line. The detailed resonator model (Secs.~\ref{sec:pi} to \ref{sec:resonance}) takes the slot width and the field under the slot into account.

\subsection{Resonator circuit}\label{sec:stationckt}

This subsection joins the laminate and the cavity into one resonator. It gives the permittivity at which the resonator is resonant and the shunt resistance that represents its losses.

Seen from the T-network node (Sec.~\ref{sec:tnet}), the resonator is two arms in parallel. The node stands for one slot face at the radius $r_{x}$, and both arms run from it to the other slot face (Fig.~\ref{fig:rescircuit}). One is the shunt arm $Z_{\mathrm{sh},i}$, which is the capacitance of the laminate. It crosses the laminate directly, and it is capacitive. The other is called the loop arm. It runs from the node along the slot face through the cavity-side arm $Z_{\mathrm{cs},i}$ to the cavity port, then around the cavity, and it ends on the other slot face. It is inductive. Its impedance is $Z_{\mathrm{cs},i}$ in series with $Z'_{\mathrm{cav},i}$. Here $Z'_{\mathrm{cav},i}$ is the cavity impedance $Z_{\mathrm{cav},i}$ in parallel with the pocket capacitance $C_{\mathrm{pk},i}$. By Eq.~(\ref{eq:tarms}) the lossless shunt arm is $1/j\omega C_{\mathrm{lam},i} - j\omega M_{i}$, with $C_{\mathrm{lam},i}$ the capacitance of the laminate and $M_{i}$ the meander inductance. The loop arm is $j\left( \omega L_{\mathrm{cs},i} + X'_{\mathrm{cav},i} \right)$, with $L_{\mathrm{cs},i}$ the inductance of the cavity-side arm. Their susceptances are
\begin{equation}
\begin{aligned}
B_{\mathrm{sh},i} &= \frac{\omega C_{\mathrm{lam},i}}{1 + \omega^{2}M_{i}C_{\mathrm{lam},i}}, \\
B_{\mathrm{loop},i} &= - \frac{1}{X'_{\mathrm{cav},i} + \omega L_{\mathrm{cs},i}}, \\
X'_{\mathrm{cav},i} &= \frac{X_{\mathrm{cav},i}}{1 - \omega C_{\mathrm{pk},i}X_{\mathrm{cav},i}}.
\end{aligned}
\label{eq:blam}
\end{equation}

The resonator is tuned by the permittivity $\varepsilon_{i}$ of the FE at the fixed operating frequency $f_{0}$. Seen from the coaxial line, it is resonant when the susceptances at the T-network node and that of the capacitance $C_{\mathrm{well},i}$ of the recess well cancel. This defines the resonant permittivity $\varepsilon_{\mathrm{res},i}$:
\begin{equation}
B_{\mathrm{sh},i}\left( \varepsilon_{\mathrm{res},i} \right) + \omega C_{\mathrm{well},i} = \frac{1}{X'_{\mathrm{cav},i} + \omega L_{\mathrm{cs},i}}.
\label{eq:res}
\end{equation}

Every laminate term enters Eq.~(\ref{eq:res}): the FE and the fixed capacitance through $C_{\mathrm{lam},i}$, and $M_{i}$, $L_{\mathrm{cs},i}$, $C_{\mathrm{pk},i}$ and $C_{\mathrm{well},i}$.

An arm $R + jX$ with $R \ll |X|$ has the conductance $R/X^{2} = RB^{2}$, so the losses add as series resistances in the shunt arm and in the loop arm:
\begin{equation}
\frac{1}{R_{\mathrm{sh},i}} = B_{\mathrm{sh},i}^{2}\left( R_{d,i} - R_{M,i} \right) + B_{\mathrm{loop},i}^{2}\left( R_{\mathrm{lam},i} + R'_{\mathrm{cav},i} \right),
\label{eq:rsh}
\end{equation}
\begin{equation}
\begin{aligned}
R_{d,i} &\approx \frac{\tan\delta_{\mathrm{lam},i}}{\omega C_{\mathrm{lam},i}}, \\
\tan\delta_{\mathrm{lam},i} &= \frac{C_{\mathrm{FE},i}\tan\delta_{\mathrm{eff},i} + C_{\mathrm{dia},i}\tan\delta_{\mathrm{dia}}}{C_{\mathrm{lam},i}}, \\
R_{M,i} &= N_{w}\frac{R_{s}}{\pi}\kappa.
\end{aligned}
\label{eq:rd}
\end{equation}

Here $R_{\mathrm{sh},i}$ is the shunt resistance of the resonator. It is a resistance between the two slot faces at the T-network node, in parallel with the shunt arm and the loop arm. It dissipates the same power as the series resistances of these two arms together. At resonance the susceptances of the shunt arm, the loop arm and $C_{\mathrm{well},i}$ cancel {[}Eq.~(\ref{eq:res}){]}, and $R_{\mathrm{sh},i}$ is what remains. The resistance $R_{d,i}$ is in series with the laminate capacitance in the shunt arm. It represents the dielectric loss of the FE and of the diamond, and $\tan\delta_{\mathrm{lam},i}$ is the loss tangent of the laminate. The capacitances $C_{\mathrm{FE},i} = C_{0,i}\varepsilon_{i}$ and $C_{\mathrm{dia},i}$ of Eq.~(\ref{eq:clam}) are the FE and diamond parts of $C_{\mathrm{lam},i}$, and $\tan\delta_{\mathrm{dia}}$ is the loss tangent of diamond. $\tan\delta_{\mathrm{eff},i}$ is the loss tangent of the FE at the temperature $T$ (Sec.~\ref{sec:specs}). The surface resistance $R_{s}$ of all copper of the resonator is taken at the temperature $T$, $R_{s} = \sqrt{\pi f_{0}\mu_{0}\rho_{\mathrm{Cu}}(T)}$ (Appendix A 4), with the copper resistivity $\rho_{\mathrm{Cu}}(T)$ given there. The resistance $R_{M,i}$ is the copper part of the term $N_{w}z_{g}\kappa$ of $Z_{\mathrm{sh},i}$. Like $M_{i}$, it corrects for the gradual fall of the current across the rings, and it enters with a negative sign. The loop arm has two resistances. The resistance $R_{\mathrm{lam},i} = \text{Re}\,Z_{\mathrm{cs},i}$ is that of the copper faces of the pocket and of the laminate, between the cavity port and $r_{x}$. The resistance $R'_{\mathrm{cav},i} = \text{Re}\,Z'_{\mathrm{cav},i}$ is that of the cavity walls, seen at the cavity port.

Near resonance $B_{\mathrm{sh},i}$ and $\left| B_{\mathrm{loop},i} \right|$ differ by the $C_{\mathrm{well},i}$ term only, and Eq.~(\ref{eq:rsh}) becomes one loop resistance:
\begin{equation}
\begin{aligned}
\frac{1}{R_{\mathrm{sh},i}} &\approx \frac{R_{d,i} + R'_{\mathrm{cav},i} + R_{\mathrm{el},i}}{X_{C,i}^{2}}, \\
R_{\mathrm{el},i} &= \frac{R_{s}}{\pi}\left[ \ln\frac{r_{I}}{r_{\mathrm{oc},i}} + N_{w}\left( \ln\frac{r_{x}}{r_{I}} - \kappa \right) \right], \\
X_{C,i} &= \frac{1}{B_{\mathrm{sh},i}\left( \varepsilon_{\mathrm{res},i} \right)}.
\end{aligned}
\label{eq:rsh2}
\end{equation}

Here $R_{\mathrm{el},i}$ is the electrode-copper resistance. It is the resistance of the parts of the slot faces that bound the pocket plus that of the laminate faces, weighted as in Eq.~(\ref{eq:u}). The reactance of the shunt arm at resonance is $X_{C,i}$.

The resonator joins the line at the two edges of the slot opening, on the surface $r = a$ of the inner conductor of the line. These two edges are called the resonator terminals. In Fig.~\ref{fig:rescircuit} the capacitance $C_{\mathrm{well},i}$ lies across the resonator terminals, on the line side of the series arm $Z_{\mathrm{ls},i}$. The impedance of the resonator seen from the coaxial line is
\begin{equation}
\begin{aligned}
Z_{i} &= \left( \frac{1}{Y_{\mathrm{node},i}} + Z_{\mathrm{ls},i} \right) \parallel \frac{1}{j\omega C_{\mathrm{well},i}} \approx \frac{R_{\mathrm{sh},i}}{1 + j\zeta_{i}} + Z_{\mathrm{ls},i}, \\
\zeta_{i} &= R_{\mathrm{sh},i}\left( B_{\mathrm{sh},i} + B_{\mathrm{loop},i} + \omega C_{\mathrm{well},i} \right).
\end{aligned}
\label{eq:zi2}
\end{equation}

Here $Y_{\mathrm{node},i} = 1/Z_{\mathrm{sh},i} + 1/\left( Z_{\mathrm{cs},i} + Z'_{\mathrm{cav},i} \right)$ is the admittance at the T-network node. The first form is exact. The second form is an approximation. It treats $C_{\mathrm{well},i}$ as if it were connected at the T-network node, on the other side of $Z_{\mathrm{ls},i}$. Its susceptance then adds to those of the shunt arm and the loop arm, and the three form $\zeta_{i}$. A conductance $1/R_{\mathrm{sh},i}$ in parallel with a susceptance $B$ has the admittance $\left( 1 + jR_{\mathrm{sh},i}B \right)/R_{\mathrm{sh},i}$. This gives the second form. The approximation requires $\omega C_{\mathrm{well},i}\left| Z_{\mathrm{ls},i} \right| \ll 1$. In the phase shifters of Sec.~\ref{sec:examples} this product is at most 0.007. The designs use the exact form. The detuning $\zeta_{i}$, evaluated at the current $\varepsilon_{i}$, generalizes that of Eq.~(\ref{eq:zi}). The line-side arm $Z_{\mathrm{ls},i}$ is not part of $R_{\mathrm{sh},i}$. In Fig.~\ref{fig:rescircuit} the series elements $Z_{\mathrm{ls},i}$ and $Z_{\mathrm{cs},i}$ are drawn in one line of the circuit. Each holds the inductance of the flux between the two slot faces and the copper resistance of both faces.

A current $I_{s,i}$ entering the resonator terminals divides among the elements of Fig.~\ref{fig:rescircuit} as
\begin{equation}
\begin{aligned}
V_{i} &= I_{s,i}Z_{i}, \\
I_{r} &= I_{s,i} - j\omega C_{\mathrm{well},i}V_{i}, \\
V_{n} &= V_{i} - I_{r}Z_{\mathrm{ls},i}, \\
I_{\mathrm{sh}} &= \frac{V_{n}}{Z_{\mathrm{sh},i}}, \\
I_{c} &= \frac{V_{n}}{Z_{\mathrm{cs},i} + Z'_{\mathrm{cav},i}}, \\
I_{\mathrm{cav}} &= I_{c}\frac{Z'_{\mathrm{cav},i}}{Z_{\mathrm{cav},i}}.
\end{aligned}
\label{eq:armcur}
\end{equation}

Here $V_{i}$ is the voltage at the resonator terminals, with the first, exact form of $Z_{i}$ in Eq.~(\ref{eq:zi2}). $I_{r}$ is the current in the line-side arm $Z_{\mathrm{ls},i}$, what remains of $I_{s,i}$ after the current through $C_{\mathrm{well},i}$ of Eq.~(\ref{eq:cpk}). $V_{n}$ is the voltage at the T-network node. $I_{\mathrm{sh}}$ is the current in the shunt arm $Z_{\mathrm{sh},i}$. $I_{c}$ is the current in the loop arm, the cavity-side arm $Z_{\mathrm{cs},i}$ in series with the cavity $Z'_{\mathrm{cav},i}$ {[}Eqs.~(\ref{eq:tarms}) and (\ref{eq:blam}){]}. $I_{\mathrm{cav}}$ is the part of $I_{c}$ that flows in the cavity $Z_{\mathrm{cav},i}$ rather than through $C_{\mathrm{pk},i}$.

At resonance, with $\omega C_{\mathrm{pk},i}X_{\mathrm{cav},i} \ll 1$, the quality factors follow from Eq.~(\ref{eq:rsh2}):
\begin{equation}
\begin{aligned}
Q_{0,i} &= \frac{R_{\mathrm{sh},i}}{X_{C,i}}, \\
\frac{1}{Q_{0,i}} &\approx \frac{X_{\mathrm{cav},i}}{X_{C,i}}\,\frac{1}{Q_{\mathrm{cu},i}} + \frac{1}{Q_{\mathrm{diel},i}} + \frac{1}{Q_{\mathrm{el},i}}, \\
Q_{\mathrm{diel},i} &= \frac{1 + \omega^{2}M_{i}C_{\mathrm{lam},i}}{\tan\delta_{\mathrm{lam},i}}, \\
Q_{\mathrm{el},i} &= \frac{X_{C,i}}{R_{\mathrm{el},i}}.
\end{aligned}
\label{eq:q0}
\end{equation}

Here $Q_{0,i}$ is the unloaded quality factor of the resonator, and $Q_{\mathrm{diel},i}$ and $Q_{\mathrm{el},i}$ are the dielectric and electrode quality factors. The copper loss of the cavity enters with the weight $X_{\mathrm{cav},i}/X_{C,i}$, because part of the loop reactance is $\omega L_{\mathrm{cs},i}$.

\subsection{Copper quality factor and cavity length}\label{sec:qcu}

Two quantities of the cavity are fixed here for the lowest-order circuit: its copper quality factor $Q_{\mathrm{cu},i}$, which expresses the copper loss of the cavity, and its length $l_{\mathrm{cav},i}$, which is set by the resonance condition. The radius $r_{\mathrm{in},i}$ of the inner conductor of the cavity is then chosen to maximize $Q_{\mathrm{cu},i}$, unless the cavity is the slot itself (Sec.~\ref{sec:bridge}).

\emph{Copper quality factor.} The copper quality factor of the cavity is $Q_{\mathrm{cu},i} = 2\omega U_{m}/P_{\mathrm{cav}}$, with $U_{m}$ the time-averaged magnetic energy and $P_{\mathrm{cav}}$ the copper loss of the cavity. It is the ratio of the reactance of the cavity to its copper resistance, as for an inductor. The copper loss is on three conductors: the inner conductor of the cavity, its copper outer conductor, and its two end walls. Under the slot the laminate is the outer conductor of the cavity. Beyond each edge of the slot the copper outer conductor extends to the end wall over the length $l_{\mathrm{oc},i} = \left( l_{\mathrm{cav},i} - w_{\mathrm{slot},i} \right)/2$. When the cavity is the slot itself, $l_{\mathrm{oc},i} = 0$ and the outer conductor is the laminate alone. Beyond the slot the current is that of a shorted line, $I_{\mathrm{short}}\cos\beta\ell$. Here $I_{\mathrm{short}}$ is the current at the end wall and $\ell$ is the distance from it. Under the slot the current on the inner conductor is uniform, $I_{\mathrm{short}}\cos\beta l_{\mathrm{oc},i}$. Its return runs on the slot faces and through the laminate, and the loss of this path is part of $R_{\mathrm{el},i}$. This gives
\begin{equation}
\begin{aligned}
\frac{1}{Q_{\mathrm{cu},i}} &= \frac{1}{Q_{\mathrm{in},i}} + \frac{1}{Q_{\mathrm{oc},i}} + \frac{1}{Q_{\mathrm{end},i}}, \\
\frac{1}{Q_{\mathrm{in},i}} &= \frac{\delta_{s}}{2}\,\frac{1}{r_{\mathrm{in},i}\ln\left( r_{\mathrm{oc},i}/r_{\mathrm{in},i} \right)}, \\
\frac{1}{Q_{\mathrm{oc},i}} &= \frac{\delta_{s}}{2}\,\frac{2S_{i}}{r_{\mathrm{oc},i}\ln\left( r_{\mathrm{oc},i}/r_{\mathrm{in},i} \right)\left( 2S_{i} + w_{\mathrm{slot},i}\cos^{2}\beta l_{\mathrm{oc},i} \right)}, \\
\frac{1}{Q_{\mathrm{end},i}} &= \frac{\delta_{s}}{2S_{i} + w_{\mathrm{slot},i}\cos^{2}\beta l_{\mathrm{oc},i}}.
\end{aligned}
\label{eq:qcu}
\end{equation}
\begin{equation*}
\begin{aligned}
S_{i} &= \frac{l_{\mathrm{oc},i}}{2} + \frac{\sin 2\beta l_{\mathrm{oc},i}}{4\beta}, \\
\delta_{s} &= \sqrt{\frac{\rho_{\mathrm{Cu}}(T)}{\pi f_{0}\mu_{0}}}, \\
\rho_{\mathrm{Cu}}(T) &= \rho_{20}\left[ 1 + \alpha_{\mathrm{Cu}}\left( T - 20\,^{\circ}\text{C} \right) \right].
\end{aligned}
\end{equation*}

Each term of Eq.~(\ref{eq:qcu}) is the loss on one conductor. The term $1/Q_{\mathrm{in},i}$ is the loss on the inner conductor of the cavity over its whole length. It is the term of a coaxial line, and it does not depend on the lengths. The term $1/Q_{\mathrm{oc},i}$ is the loss on the copper outer conductor beyond the two slot edges. It vanishes when the cavity is the slot itself. The term $1/Q_{\mathrm{end},i}$ is the loss on the two end walls. The factor $2S_{i} + w_{\mathrm{slot},i}\cos^{2}\beta l_{\mathrm{oc},i}$ in $1/Q_{\mathrm{oc},i}$ and $1/Q_{\mathrm{end},i}$ comes from the magnetic energy of the cavity. Its first part is the energy beyond the slot edges, and its second part is the energy under the slot. The length $S_{i}$ is the integral of $\cos^{2}\beta\ell$ over the copper outer conductor beyond one slot edge, with $\beta$ the free-space wavenumber. It is the length of copper that would have the same loss at the uniform current $I_{\mathrm{short}}$.

Here $\delta_{s}$ is the skin depth, $\rho_{\mathrm{Cu}}$ the resistivity of copper, $\rho_{20}$ its value at 20~\textdegree{}C, and $\alpha_{\mathrm{Cu}}$ its temperature coefficient (Appendix A). The electromagnetic solution of the ratings is taken at the limit temperature of the FE, $T = T_{\mathrm{lim}}$. The resistivity of the copper of the resonator is therefore taken at $T_{\mathrm{lim}}$ in it. The walls sit nearer the coolant temperature, so this overstates the copper loss (Sec.~\ref{sec:tin}). In the thermal model the heat of each cell is scaled to its own temperature (Sec.~\ref{sec:chain}).

The cavity is at least as long as its slot, $l_{\mathrm{cav},i} \geq w_{\mathrm{slot},i}$. At $w_{\mathrm{slot},i} = 0$ Eq.~(\ref{eq:qcu}) reduces to the coaxial form $1/Q = ( \delta_{s}/2 )[ ( 1/r_{\mathrm{in}} + 1/r_{\mathrm{oc},i} )/\ln( r_{\mathrm{oc},i}/r_{\mathrm{in}} ) + 1/S ]$. In the coaxial form the outer conductor of the cavity covers the whole cavity length. Under the slot the laminate takes its place, and the loss of the laminate is not part of $Q_{\mathrm{cu},i}$. This raises $Q_{\mathrm{cu},i}$ above the coaxial form. The gain grows with the fraction $w_{\mathrm{slot},i}/l_{\mathrm{cav},i}$ of the cavity length that the slot takes.

Equation~(\ref{eq:qcu}) does not include the fringe fields at the slot edges.

\emph{Cavity length.} The cavity length is found from the resonance condition, Eq.~(\ref{eq:res}). The cavity must have the reactance $X'_{\mathrm{cav},i} = 1/[ B_{\mathrm{sh},i}( \varepsilon_{\mathrm{res},i} ) + \omega C_{\mathrm{well},i} ] - \omega L_{\mathrm{cs},i}$, not $X_{C,i}$. The inversion of Eq.~(\ref{eq:blam}) gives the reactance of the cavity itself, $X_{\mathrm{cav},i} = X'_{\mathrm{cav},i}/\left( 1 + \omega C_{\mathrm{pk},i}X'_{\mathrm{cav},i} \right)$. The length then follows from Eq.~(\ref{eq:zcav}),
\begin{equation}
\frac{\beta l_{\mathrm{cav},i}}{2} = \arctan\frac{X_{\mathrm{cav},i}}{2Z_{c,i}},
\label{eq:lcav}
\end{equation}
and $Q_{\mathrm{cu},i}$ follows from Eq.~(\ref{eq:qcu}) with that $l_{\mathrm{cav},i}$. The reactance of Eq.~(\ref{eq:zcav}) assumes the current of a shorted line over each half of the cavity, of length $l_{\mathrm{cav},i}/2$. The copper quality factor of Eq.~(\ref{eq:qcu}) assumes this current only beyond the slot edges, over the length $l_{\mathrm{oc},i}$, and a uniform current under the slot. The two current distributions thus differ slightly. At the same terminal current the two distributions have different reactances. The resistance $R_{\mathrm{cav},i} = X_{\mathrm{cav},i}/Q_{\mathrm{cu},i}$ therefore differs from the copper resistance of the distribution of Eq.~(\ref{eq:qcu}) by the ratio of these reactances. For the resonators of the worked examples the two reactances differ by at most 0.7\%. The detailed resonator model (Sec.~\ref{sec:resonance}) replaces Eqs.~(\ref{eq:zcav}) to (\ref{eq:lcav}).

\emph{Choice of $r_{\mathrm{in},i}$.} The reactance $X'_{\mathrm{cav},i}$ does not depend on $r_{\mathrm{in},i}$ {[}Eq.~(\ref{eq:res}){]}, so in the lowest-order circuit the radius of the inner conductor of the cavity enters the resonator only through $Q_{\mathrm{cu},i}$. Its optimum is then where $Q_{\mathrm{cu},i}$ of Eq.~(\ref{eq:qcu}) is largest, with $l_{\mathrm{cav},i}$ from Eq.~(\ref{eq:lcav}), at fixed $r_{\mathrm{oc},i}$ and $w_{\mathrm{slot},i}$. The maximum is flat. In the 400~MHz and 800~MHz phase shifters of Sec.~\ref{sec:examples}, a change of $r_{\mathrm{in},i}$ by 1~mm from the maximum lowers $Q_{\mathrm{cu},i}$ by about 1\% or less. The search for this maximum ends at $r_{\mathrm{in},i} = r_{\mathrm{oc},i} - g_{\mathrm{cav}}$. A narrow radial gap $r_{\mathrm{oc},i} - r_{\mathrm{in},i}$ makes the copper loss large. When the gap is much smaller than $r_{\mathrm{in},i}$, $\ln( r_{\mathrm{oc},i}/r_{\mathrm{in},i} ) \approx ( r_{\mathrm{oc},i} - r_{\mathrm{in},i} )/r_{\mathrm{in},i}$, and Eq.~(\ref{eq:qcu}) gives $1/Q_{\mathrm{in},i} \approx \delta_{s}/\left[ 2\left( r_{\mathrm{oc},i} - r_{\mathrm{in},i} \right) \right]$. In a cavity much longer than its slot and its gap, the outer conductor adds an equal loss and the end walls little, so that $Q_{\mathrm{cu},i} \approx \left( r_{\mathrm{oc},i} - r_{\mathrm{in},i} \right)/\delta_{s}$. With the copper at 40~\textdegree{}C, the minimum gap $g_{\mathrm{cav}} = 2$~mm keeps $Q_{\mathrm{cu},i}$ above about 580 at 400~MHz and about 1050 at 1.3~GHz. In the detailed resonator model the radius also enters through the fringe fields at the slot edges, and step 2 of the design procedure determines it together with the slot separation.

\subsection{The slot as a two-port}\label{sec:pi}

This subsection replaces the lumped slot of the lowest-order circuit by a two-port whose elements follow from the fields of the slot.

The static capacitance of a gap in the inner conductor of a coaxial line is a classical problem, solved by Whinnery, Jamieson, and Robbins \cite{Whinnery44} and tabulated by Marcuvitz \cite{Marcuvitz51}. The present slot differs from that problem in three ways. It is filled by a high-permittivity laminate in series with vacuum gaps, it is backed by a resonant cavity, and the reactance of interest is that near the resonance of the resonator. The slot is therefore treated as a two-port. The structure is reciprocal, and it is mirror-symmetric about the center of the slot. With both reference planes at the slot center, its two-port is therefore a symmetric pi-network. The network has a series admittance $Y_{s}$ and a shunt admittance $Y_{p}$ on each side. Throughout the paper the subscripts s and p mark its series and shunt elements. The two-port obeys
\begin{equation}
\begin{pmatrix} I_{1} \\ I_{2} \end{pmatrix} = \begin{pmatrix} Y_{s} + Y_{p} & - Y_{s} \\ - Y_{s} & Y_{s} + Y_{p} \end{pmatrix}\begin{pmatrix} V_{1} \\ V_{2} \end{pmatrix}.
\label{eq:pimat}
\end{equation}

Here $V_{1}$ and $V_{2}$ are the voltages of the inner conductor of the line against its outer conductor on the two sides of the slot, and $I_{1}$ and $I_{2}$ are the currents entering. The two conductors of the pi-network are the inner and the outer conductor of the line. The voltage between the resonator terminals (Sec.~\ref{sec:stationckt}) is $V_{1} - V_{2}$.

The series element $Y_{s}$ is the admittance between the resonator terminals. The line current passes through it from the inner conductor on one side to the inner conductor on the other. It is the resonator itself, the laminate and the cavity with all their losses. Each shunt element $Y_{p}$ is an admittance between the inner and the outer conductor, on one side of the slot. It is a small negative capacitance, the capacitance that the slot opening removes from the line on that side. The lowest-order circuit of Sec.~\ref{sec:stationckt} is the lowest-order form of this network. Its impedance $Z_{i}$ of Eq.~(\ref{eq:zi2}) takes the place of $1/Y_{s}$, and it has no shunt elements. The T-network of the laminate (Sec.~\ref{sec:tnet}) lies inside the series element. The detailed resonator model represents the resonator by this network.

The two elements follow from two independent drives. The odd drive gives the admittance $Y_{T}$ at the resonator terminals (Sec.~\ref{sec:oddmm}). The even drive gives the capacitance $\Delta C_{e}$ of the two shunts together (Sec.~\ref{sec:evenmm}).

\emph{Odd drive}, $V_{1} = - V_{2} = V/2$. The admittance at the resonator terminals is
\begin{equation}
Y_{T} \equiv \frac{I_{1}}{V_{1} - V_{2}} = Y_{s} + \frac{Y_{p}}{2}.
\label{eq:yt}
\end{equation}

In this drive the potential of the outer conductor of the line lies midway between the potentials of the inner conductor on the two sides of the slot. The two shunts are therefore in series between the resonator terminals.

\emph{Even drive}, $V_{1} = V_{2} = V$. No current flows through $Y_{s}$, and the slot responds as the two shunts in parallel. This response is written as the capacitance $\Delta C_{e}$ that the slot opening adds to the uniform line:
\begin{equation}
2Y_{p} = j\omega\,\Delta C_{e}.
\label{eq:dce}
\end{equation}

The slot removes capacitance from the uniform line, so $\Delta C_{e} \leq 0$.

\emph{Pi synthesis.} Equations~(\ref{eq:yt}) and (\ref{eq:dce}) give
\begin{equation}
Y_{s} = Y_{T} - \frac{j\omega\,\Delta C_{e}}{4}.
\label{eq:ys}
\end{equation}

With Eq.~(\ref{eq:ys}) the pi-network of the resonator is complete. Its series element is $Y_{s}$, and the shunt on each side is $Y_{p} = j\omega\,\Delta C_{e}/2$. The next two subsections compute $Y_{T}$ and $\Delta C_{e}$. Section~\ref{sec:resonance} then uses $Y_{s}$ twice. Its resonance sets the cavity length, and the pi-network represents the resonator in the phase shifter of Sec.~\ref{sec:branch}.

\subsection{Odd drive: series element from the radial lines}\label{sec:oddmm}

In the odd drive the two sides of the slot are at opposite voltages, as when the line current passes through the resonator. This drive gives the series element of the pi-network, which contains the resonance and every loss of the resonator. The interior of the slot and the cavity is solved as a stack of radial transmission lines, and the fringe fields at the edges of the slot follow from mode matching.

\emph{Radial lines.} In the lowest-order circuit the interior of the slot is a lumped network. It is replaced here by radial transmission lines in their dominant (TEM) mode. In this mode $E_{z}$ is uniform across the axial spacing of the radial line, as in Sec.~\ref{sec:gap} and Ref.~\cite{BenZvietal24}. In a homogeneous layer $\ell$ the axial electric field and the azimuthal magnetic field are
\begin{equation}
\begin{aligned}
E_{z} &= e_{1,\ell}\,J_{0}(k_{\ell}r) + e_{2,\ell}\,Y_{0}(k_{\ell}r), \\
H_{\varphi} &= \frac{1}{j\omega\mu_{0}\mu_{\ell}}\frac{dE_{z}}{dr}, \\
k_{\ell} &= \beta\sqrt{\varepsilon_{\ell}\mu_{\ell}}.
\end{aligned}
\label{eq:radialE}
\end{equation}

Here $J_{0}$ and $Y_{0}$ are the Bessel functions of order zero, $e_{1,\ell}$ and $e_{2,\ell}$ constants, and $\varepsilon_{\ell}$ and $\mu_{\ell}$ the relative permittivity and permeability of layer $\ell$, complex where the layer has loss. Equation~(\ref{eq:radialE}) is the radial line of Eq.~(\ref{eq:radial}), written for $E_{z}$. The slot, $r_{\mathrm{oc},i} < r < a$, has five layers: the pocket (vacuum), diamond, FE, diamond, and the recess well (vacuum). The five layers follow one another along the radius. In the three laminate layers the wave travels in $N_{w}$ equal gaps side by side, one gap per wafer, with their voltages in series. Such gaps are equivalent to one radial line of the full slot width. The relative permittivities of the five layers are then $( 1,\ \varepsilon_{\mathrm{dia}}F_{h}( 1 - j\tan\delta_{\mathrm{dia}} ),\ \varepsilon_{i}F_{h}( 1 - j\tan\delta_{\mathrm{eff},i} ),\ \varepsilon_{\mathrm{dia}}F_{h}( 1 - j\tan\delta_{\mathrm{dia}} ),\ 1 )$, with $F_{h} = w_{\mathrm{slot},i}/(N_{w}t_{\mathrm{layer}}) \geq 1$ the field-concentration factor of the laminate. Here $t_{\mathrm{layer}}$ is the wafer thickness. The factor arises because the capacitance per unit radius of the equivalent line is that of $N_{w}$ wafers in series, which is $F_{h}$ times that of a slot filled with the same dielectric. Its inductance per unit radius is that of the $N_{w}$ gaps together, which is $1/F_{h}$ of that of an empty slot. The copper spacers exclude flux from the laminate, so its relative permeability without copper loss is $1/F_{h}$.

\emph{Copper loss.} Every copper wall is thick compared with the skin depth and is taken as the surface impedance $(1 + j)R_{s}$. A copper face carries the current $2\pi rH_{\varphi}$, and adds $(1 + j)R_{s}/(2\pi r)$ per unit radial length to the series impedance $j\omega\mu_{0}\mu_{\ell}h/(2\pi r)$ of a radial line of axial spacing $h$. A layer bounded by $n$ pairs of faces is therefore a radial line with the relative permeability
\begin{equation}
\mu_{\ell} = \mu'_{\ell} + (1 - j)\,\frac{2nR_{s}}{\omega\mu_{0}h},
\label{eq:mucu}
\end{equation}
with $\mu'_{\ell}$ the value without copper loss. The pocket and the recess well have $h = w_{\mathrm{slot},i}$ and $n = 1$. The laminate has $h = w_{\mathrm{slot},i}$ and $n = N_{w}$: its $N_{w}$ gaps are in series, and each carries the full current on its two copper faces. The cavity, $r_{\mathrm{in},i} < r < r_{\mathrm{oc},i}$, has $h = l_{\mathrm{cav},i}$ and $n = 1$, its two end walls. Its inner conductor is the boundary $E_{z} = (1 + j)R_{s}H_{\varphi}$ at $r_{\mathrm{in},i}$. The outer conductor of the cavity carries the current $2\pi r_{\mathrm{oc},i}H_{\varphi}\left( r_{\mathrm{oc},i} \right)$ over its length $l_{\mathrm{cav},i} - w_{\mathrm{slot},i}$, and is the series impedance $Z_{\mathrm{oc},i} = (1 + j)R_{s}( l_{\mathrm{cav},i} - w_{\mathrm{slot},i} )/( 2\pi r_{\mathrm{oc},i} )$. The $N_{w} - 1$ copper spacers end on the cylinders of the inner and outer rims of the laminate, $r = r_{I}$ and $r = r_{O}$, where the laminate meets vacuum. Each spacer has a narrow cylindrical end face at each of the two rims. The radial-line current crosses these end faces axially, so at each of the two radii the slot voltage steps by $Z_{\mathrm{end},i}\,2\pi rH_{\varphi}(r)$, with $Z_{\mathrm{end},i} = (1 + j)R_{s}\left( N_{w} - 1 \right)t_{\mathrm{spc},i}/(2\pi r)$. Here $t_{\mathrm{spc},i}$ is the spacer thickness. The admittance of the cavity at $r_{\mathrm{oc},i}$, with the outer conductor in series, is
\begin{equation}
Y_{\mathrm{cav},i} = \left[ \frac{l_{\mathrm{cav},i}E_{z}\left( r_{\mathrm{oc},i} \right)}{2\pi r_{\mathrm{oc},i}H_{\varphi}\left( r_{\mathrm{oc},i} \right)} + Z_{\mathrm{oc},i} \right]^{-1} + j\omega C_{\mathrm{fc}},
\label{eq:ycav}
\end{equation}
where $E_{z}\left( r_{\mathrm{oc},i} \right)$ and $H_{\varphi}\left( r_{\mathrm{oc},i} \right)$ are the cavity-side values and $C_{\mathrm{fc}}$ is the fringe capacitance of the cavity side of the slot and the pocket. In Eq.~(\ref{eq:ycav}) the cavity is a radial line of axial spacing $l_{\mathrm{cav},i}$ with uniform $E_{z}$, whereas Sec.~\ref{sec:cavity} models it as a coaxial line of length $l_{\mathrm{cav},i}$ driven at its middle plane. To lowest order in $\beta l_{\mathrm{cav},i}$ and in $\beta r_{\mathrm{oc},i}$ the two give the same inductance, $\mu_{0}l_{\mathrm{cav},i}\ln\left( r_{\mathrm{oc},i}/r_{\mathrm{in},i} \right)/2\pi$. They differ at higher order. The detailed resonator model takes both the reactance and the losses from the radial-line form.

\emph{Terminal admittance.} The field is propagated through the five layers with Eq.~(\ref{eq:radialE}), starting on the slot side of $r_{\mathrm{oc},i}$ from $E_{z} = 1/w_{\mathrm{slot},i}$ and $H_{\varphi} = Y_{\mathrm{cav},i}/(2\pi r_{\mathrm{oc},i})$. These starting values correspond to a slot voltage of 1 V. At $r_{\mathrm{oc},i}$ the axial spacing of the line changes from $l_{\mathrm{cav},i}$ to $w_{\mathrm{slot},i}$, so $E_{z}$ jumps while the voltage is continuous. The admittance at the resonator terminals, Eq.~(\ref{eq:yt}), is
\begin{equation}
Y_{T} = \frac{2\pi aH_{\varphi}(a)}{w_{\mathrm{slot},i}E_{z}(a)} + j\omega C_{\mathrm{ft}}.
\label{eq:ytphys}
\end{equation}

Here $C_{\mathrm{ft}}$ is the fringe capacitance at the resonator terminals.

\emph{Fringe capacitances.} The fringe capacitance $C_{\mathrm{ft}}$ is the capacitance between the two edges of the slot opening, through the electric field that spreads from the opening into the coaxial line and the recess well. The field of the uniform line is not part of it.

The fringe capacitance $C_{\mathrm{fc}}$ is the capacitance between the two edges of the outer conductor of the cavity that bound the slot. It arises from the field that spreads from the slot into the cavity and the pocket. The uniform field of the radial lines is not part of it. It sits at the cavity port (Sec.~\ref{sec:tnet}). In the lowest-order circuit $C_{\mathrm{pk},i}$ sat there. The fringe field has a third part, at the rims of the laminate. Its capacitance $C_{E}$ is a few femtofarads at most in the resonators of Sec.~\ref{sec:examples} and is omitted. The fringe capacitances are lossless.

The fringe capacitances $C_{\mathrm{ft}}$ and $C_{\mathrm{fc}}$ are computed by mode matching. The field is written in each region as a sum of the modes of that region. In the slot the field of each mode varies sinusoidally between the slot faces. In the line and in the cavity the modes are the axial Fourier components described below. The amplitudes follow from the continuity of the potential and of the radial displacement on the cylinders $r = a$ and $r = r_{\mathrm{oc},i}$, where the regions meet. The computation is quasi-static. The fringe fields extend over a distance of the order of the slot width, which is much smaller than the wavelength, so every mode other than the uniform one decays away from the slot and acts as a capacitance. The energy of each mode is evaluated with its decay constant at $f_{0}$ rather than at zero frequency. A mode of axial wavenumber $k$ has the decay constant $\sqrt{k^{2} - k_{\ell}^{2}}$, where $k_{\ell}$ is the wavenumber of the region: that of Eq.~(\ref{eq:radialE}) for a lossless layer of the slot, and $\beta$ in the line and in the cavity. At zero frequency the decay constant is $k$. In the line the mode amplitudes are found at zero frequency. The error of this is of second order, because the energy is stationary in the amplitudes. The slot field is expanded in the uniform mode and 24 further modes. At 400~MHz, four times as many modes move the fringe capacitances by less than 0.06\%. This calculation, with all 25 modes and with the decay constants at $f_{0}$, is called the complete computation. It is contained in the released design program (Sec.~\ref{sec:code}).

A simpler calculation keeps only the uniform slot mode and takes every decay constant at zero frequency. It gives two approximate formulas for the fringe capacitances, Eqs.~(\ref{eq:cft}) and (\ref{eq:cfc}), which are derived next. In the uniform slot mode $E_{z}$ is uniform across the slot opening. Under the odd drive the potential on the cylinder $r = a$ is then $U(a,z) = Vz/w_{\mathrm{slot},i}$ in the opening and $\pm V/2$ on the inner conductor of the line on either side of the opening, with $z$ measured from the slot center. Its axial Fourier transform is $\tilde{U}(k) = V\sin\nu/(jk\nu)$, with $k$ the axial wavenumber and $\nu = k\,w_{\mathrm{slot},i}/2$.

The exterior of the slot is the annulus $a < r < b$ between the conductors of the line. The fringe field is treated as static there, so the potential satisfies Laplace's equation. The potential in the annulus is resolved into Fourier components along the axis, in the same way as its value $\tilde{U}(k)$ on the cylinder $r = a$. A component of axial wavenumber $k$ varies sinusoidally along the axis. Laplace's equation then gives its dependence on the radius through the modified Bessel functions of order zero, $I_{0}$ and $K_{0}$. The combination that vanishes on the outer conductor of the line, at $r = b$, is $\Phi(r) = K_{0}(kr)\,I_{0}(kb) - I_{0}(kr)\,K_{0}(kb)$. At $r = a$ the radial field of a component is proportional to its potential. The ratio of the two is $\mathcal{K}(k) = -\Phi'(a)/\Phi(a)$, where the prime is the radial derivative. This ratio is called the kernel of the exterior. The radial field at $r = a$ is then $\mathcal{K}(k)\,\tilde{U}(k)$.

The electrostatic energy of the exterior is the integral of $\varepsilon_{0}UE_{r}/2$ over the cylinder $r = a$, with $E_{r}$ the radial field. It equals $\varepsilon_{0}aV^{2}\int_{0}^{\infty}\left( \sin\nu/\nu \right)^{2}\mathcal{K}(k)\,dk/k^{2}$. The integral diverges at $k \rightarrow 0$, where $\mathcal{K} \rightarrow \mathcal{K}_{0} = 1/\left( a\ln(b/a) \right)$. The divergent part is the TEM energy of the line on the two sides of the slot, at the potentials $\pm V/2$. It belongs to the uniform line. The remainder is $C_{\mathrm{ft}}V^{2}/2$, so that
\begin{equation}
\begin{aligned}
C_{\mathrm{ft}} &\approx 2a\varepsilon_{0}\int_{0}^{\infty}\left[ \left( \frac{\sin\nu}{\nu} \right)^{2}\mathcal{K}(k) - \mathcal{K}_{0} \right]\frac{dk}{k^{2}}, \\
\nu &= \frac{k\, w_{\mathrm{slot},i}}{2}.
\end{aligned}
\label{eq:cft}
\end{equation}

In the cavity the potential on the cylinder $r = r_{\mathrm{oc},i}$ is the same ramp across the slot, and $\pm V/2$ on the outer conductor of the cavity up to the end walls. The part $Vz/l_{\mathrm{cav},i}$ has uniform $E_{z}$ over the cavity length. It is the radial line of Eq.~(\ref{eq:ycav}). The remainder vanishes at the end walls. It is a sine series in $k_{p} = 2\pi p/l_{\mathrm{cav},i}$ with the coefficients $2V\sin\nu_{p}/\left( l_{\mathrm{cav},i}\,k_{p}\nu_{p} \right)$. Each term has the radial dependence $\tilde{\Phi}(r) = K_{0}(k_{p}r)\,I_{0}(k_{p}r_{\mathrm{in},i}) - I_{0}(k_{p}r)\,K_{0}(k_{p}r_{\mathrm{in},i})$, which vanishes on the inner conductor of the cavity. Its kernel is $\mathcal{K}_{\mathrm{in}}(k_{p}) = \tilde{\Phi}'(r_{\mathrm{oc},i})/\tilde{\Phi}(r_{\mathrm{oc},i})$. The axial modes are orthogonal, so their energies add. The sum is $C_{\mathrm{fc}}V^{2}/2$:
\begin{equation}
\begin{aligned}
C_{\mathrm{fc}} &\approx \frac{4\pi\varepsilon_{0}r_{\mathrm{oc},i}}{l_{\mathrm{cav},i}}\sum_{p = 1}^{\infty}\left( \frac{\sin\nu_{p}}{\nu_{p}} \right)^{2}\frac{\mathcal{K}_{\mathrm{in}}(k_{p})}{k_{p}^{2}}, \\
\nu_{p} &= \frac{k_{p}w_{\mathrm{slot},i}}{2}.
\end{aligned}
\label{eq:cfc}
\end{equation}

The capacitance $C_{\mathrm{fc}}$ of Eq.~(\ref{eq:cfc}) vanishes at $l_{\mathrm{cav},i} = w_{\mathrm{slot},i}$, where the end walls of the cavity continue the slot faces and the field at the cavity port stays uniform. The approximate formulas show how the fringe capacitances depend on the dimensions. For the resonators of Sec.~\ref{sec:examples} their values are within about 30~fF of the complete computation. The three phase shifters were also designed with the approximate formulas and then evaluated with the complete computation. Both the phase-averaged and the largest insertion loss over the lap change by less than 0.002~dB. Other designs can be much more sensitive to such an error, as the example of two 400~MHz designs in Sec.~\ref{sec:ex400} shows. The design therefore uses the complete computation. For the same resonators the complete computation agrees with finite-difference Laplace solutions within 5~fF at 400~MHz and within 1~fF at 800~MHz and 1.3~GHz.

\subsection{Even drive: the shunt}\label{sec:evenmm}

In the even drive the two sides of the slot are at the same voltage, so no current crosses the resonator. This drive gives the shunt element of the pi-network, the capacitance that the opening of the slot removes from the uniform line. It is found from the minimum of the electrostatic energy.

The computation is the mode matching of Sec.~\ref{sec:oddmm} with the even symmetry. The slot modes vanish on the slot faces. In the line the decay constants are taken at zero frequency. The potential is the deviation from that of the uniform line. The released design program (Sec.~\ref{sec:code}) contains the complete computation. The field of the uniform line, with the slot opening filled at the common potential $V$ of the two sides, is an admissible trial field. Its energy equals that of the uniform line, so it gives $\Delta C_{e} = 0$, and the minimum cannot exceed it; hence $\Delta C_{e} \leq 0$.

The computation assumes a cavity at least as long as its slot, $l_{\mathrm{cav},i} \geq w_{\mathrm{slot},i}$. Finite-difference Laplace solutions of four geometries differ from the model by $+0.09$ to $+0.14$~fF at the mesh pitch of 0.125~mm. The difference halves with each refinement of the mesh. It is the discretization error of the finite-difference solutions. For an 800~MHz test resonator with $l_{\mathrm{cav}} = w_{\mathrm{slot}}$ the model gives a shunt capacitance per side $\Delta C_{e}/2 = -14.6$~fF at the permittivity $\varepsilon = 100.2$ and $-14.4$~fF at 126.7. A finite-difference time-domain computation of the slot in the line, terminated by a short at three distances behind the slot, determines the two-port and gives $-14.5$ and $-15.1$~fF.

The shunt is small. For the resonators of Sec.~\ref{sec:examples}, $\Delta C_{e}$ is $-9$~fF at 400~MHz, $-46$~fF at 800~MHz, and $-118$ to $-148$~fF at 1.3~GHz. Its magnitude grows as the radial gap $b - a$ of the line becomes comparable to the width of the slot. Each shunt is lossless. In these resonators it acts as the removal of at most 0.5~mm of line on each side of the slot. The shunts are kept in the pi-network so that it is the complete two-port of the slot.

\subsection{Resonance and the series element}\label{sec:resonance}

This subsection fixes the cavity length by the resonance condition, gives the pi-network that is used in the assembly of the phase shifter, adds the near-field capacitance of resonator P, and describes the capacitance offset.

\emph{Resonance condition.} The fringe capacitances $C_{\mathrm{ft}}$ and $C_{\mathrm{fc}}$ and the shunt capacitance $\Delta C_{e}$ are evaluated at the two rails and at the permittivity midway between them, and interpolated quadratically. The rail permittivity $\varepsilon_{\mathrm{rail},i}$ is the high rail for G and the low rail for P. The cavity length $l_{\mathrm{cav},i}$ is fixed by the resonance of the resonator at $\varepsilon_{\mathrm{rail},i}$, where the susceptance of the series element vanishes with all losses on:
\begin{equation}
\text{Im}\left[ Y_{T} - \frac{j\omega\,\Delta C_{e}}{4} \right]\left( \varepsilon_{\mathrm{rail},i},\ l_{\mathrm{cav},i} \right) = 0.
\label{eq:resphys}
\end{equation}

This generalizes Eq.~(\ref{eq:res}), which is its lowest-order form.

\emph{Pi-network of the resonator.} The series element of the pi-network is $Y_{s}$ of Eq.~(\ref{eq:ys}), with $Y_{T}$ of Eq.~(\ref{eq:ytphys}) and all losses on. It contains the whole dissipation of the resonator. The shunts $j\omega\,\Delta C_{e}/2$ on both sides of $Y_{s}$ {[}Eq.~(\ref{eq:dce}){]} are lossless. The phase shifter of Sec.~\ref{sec:branch} takes the pi-network at each resonator.

\emph{Near-field capacitance.} The fringe field of the slot opening extends some distance along the line. A conducting wall within its reach changes this field and adds a capacitance $C_{\mathrm{nf}}$ between the two edges of the slot opening. It is in parallel with the series element. Only resonator P, which lies close to the short, has a nearby wall. This wall is the short plate. The distance from the slot edge to the short plate is called the clearance $g$. In the device it equals the minimum copper wall, $g = g_{\mathrm{Cu}}$. The exterior kernel $\mathcal{K}$ of Eq.~(\ref{eq:cft}) is that of an annulus without a wall, so $C_{\mathrm{nf}}$ is not contained in the series element of Eq.~(\ref{eq:ys}); it is added in parallel with the series element of P.

With the plate present, the line no longer extends without limit on the side of the short. It ends on a conducting plane at the distance $z_{w} = g + w_{\mathrm{slot},\mathrm{P}}/2$ from the slot center. The effect of a conducting plane is that of an image. The image is a second slot, the mirror image of the first in the plane, at the distance $2z_{w}$ from it and driven with the opposite sign. The potential of the slot and its image together vanishes on the plane, which is the condition that the plate imposes. The field of the image adds to the fringe field at the slot.

In the axial Fourier variable $k$, the image at the distance $2z_{w}$ multiplies the exterior kernel $\mathcal{K}(k)$ by the factor $1 + \cos 2kz_{w}$. The mode matching of Sec.~\ref{sec:oddmm} is solved once with this factor and once without it. The difference of the two results is $C_{\mathrm{nf}}$. The transmission line between the slot and the plate remains in the network of Sec.~\ref{sec:branch}, so nothing is counted twice. The computation has no fitted parameter. The capacitance $C_{\mathrm{nf}}$ depends only on the exterior of the slot. At 400~MHz the cavity dimensions and the permittivity of the laminate change it by less than 0.01~fF, so one value serves the whole lap.

The contribution of the image decays exponentially with the clearance. The rate of decay is that of the TM$_{01}$ mode of the coaxial line. This mode is the lowest axisymmetric mode with an axial electric field, and it is evanescent at $f_{0}$.

The computed $C_{\mathrm{nf}}$ was compared with finite-difference calculations of slots at clearances of 2 to 34~mm in two coaxial lines, over which $C_{\mathrm{nf}}$ spans a factor of 60. It is accurate to 10\%. For resonator P of the 400~MHz example, with the short plate at its place in the device, it is 2\% higher than the finite-difference value.

For the examples of Sec.~\ref{sec:examples}, $C_{\mathrm{nf}} = 1.31$, 0.25, and 0.030~pF at 400~MHz, 800~MHz, and 1.3~GHz: 4, 0.7, and 0.08\% of the laminate capacitance of P at the low rail. If $C_{\mathrm{nf}}$ is omitted from the design, resonator P of the device as built resonates at a permittivity that is lower by about $C_{\mathrm{nf}}/C_{0,\mathrm{P}}$. This shift is 5.0, 0.8, and 0.1 permittivity units in the three phase shifters. At 400~MHz the resonance then lies well below the low rail. The winding number is $W = 0$, so the phase no longer covers 360\textdegree{}. At 800~MHz and 1.3~GHz the omission has little effect on the insertion loss. The near-field capacitance therefore matters most at low frequency, where the line is wide.

\emph{Capacitance offset.} The dimensions of the resonators are found with a capacitance offset $\delta C$. A capacitance $+\delta C$ is added between the resonator terminals of P, the two edges of its slot opening at $r = a$. A capacitance $-\delta C$ is added between the resonator terminals of G. The admittance $Y_{s}$ of Eq.~(\ref{eq:ys}) then becomes $Y_{s} + j\omega\,\delta C$ in P and $Y_{s} - j\omega\,\delta C$ in G. The dimensions of the resonators and the slot separation are found with these added capacitances (Sec.~\ref{sec:steps}). The added capacitances exist only in this calculation. The device is built to the dimensions found, without them. Its resonator P therefore resonates at a permittivity slightly above the low rail, and its resonator G at a permittivity slightly below the high rail. Each resonance thus lies inside the tuning window. The losses, the lap and the ratings are evaluated for the device without the added capacitances. The offset is a fixed constant, $\delta C = 35$~fF. The value was chosen before the comparison of Sec.~\ref{sec:discussion}. It is about the largest difference between the model capacitance and the finite-difference value that was found for earlier designs of such resonators.

The model capacitance of the resonators of this paper was then compared with finite-difference values at 400~MHz, 800~MHz, and 1.3~GHz (Sec.~\ref{sec:discussion}). An error uses up the offset when it adds capacitance in P or removes capacitance in G. At the rails where the resonators are resonant, no error of this kind was larger than the offset itself. The bias network and the RF field also shift the capacitance, at 400~MHz by more than the offset. Their effect on the insertion loss is given in Sec.~\ref{sec:discussion}.

\section{Reflection coefficient, phase, and loss}\label{sec:branch}

This section assembles the phase shifter from the resonators of Sec.~\ref{sec:station} and the line sections. It defines the phase, the insertion loss, and the absorbed fractions. It then gives closed-form results for the half-wave special case.

\subsection{Assembly}\label{sec:assembly}

The phase shifter is assembled by connecting its elements in order, from the short toward the port: the short, resonator P, the line section between the resonators, and resonator G. Each element transforms the impedance seen at its far end, and the result is the reflection coefficient at the input plane.

All impedances are normalized to the characteristic impedance $Z_{0}$ of the line. Every line section transforms impedance, so impedances are not added across a line section. The line has the propagation constant
\begin{equation}
\begin{aligned}
\gamma &= \alpha + j\beta, \\
\alpha &= \frac{R_{s,\mathrm{line}}\,(1/a + 1/b)}{2\eta_{0}\ln(b/a)}, \\
R_{s,\mathrm{line}} &= \sqrt{\pi f_{0}\mu_{0}/\sigma_{\mathrm{Cu}}}.
\end{aligned}
\label{eq:gammaline}
\end{equation}

Here $\alpha$ is the attenuation constant and $R_{s,\mathrm{line}}$ the surface resistance of the copper of the line, at the fixed conductivity $\sigma_{\mathrm{Cu}} = 5.8 \times 10^{7}$ S/m, which is the reciprocal of the copper resistivity $\rho_{\mathrm{Cu}}$ at 20.6~\textdegree{}C (Appendix A 4). The inner conductor of the line is water-cooled, and its surface stays near the coolant temperature. At 40~\textdegree{}C $R_{s,\mathrm{line}}$ would be about 3.7\% higher.

Equation~(\ref{eq:gammaline}) is the low-loss form of the line. The program uses the line with the copper loss as a series resistance alone. Its characteristic impedance, normalized to $Z_{0}$, is $z_{\mathrm{line}} = \sqrt{1 - 2j\alpha/\beta}$, and its propagation constant is $\gamma = j\beta z_{\mathrm{line}}$. The low-loss form takes $z_{\mathrm{line}} = 1$. Between 400~MHz and 1.3~GHz the two forms give losses of the phase shifter that differ by less than 0.03\% averaged over the lap, and 0.2\% at any point of the lap.

Resonator $i$ is the pi-network of Sec.~\ref{sec:pi}. Its normalized elements are
\begin{equation}
\begin{aligned}
z_{s,i} &= \frac{1}{Z_{0}Y_{s,i}}, \\
y_{p,i} &= Z_{0}Y_{p,i} = \frac{j\omega Z_{0}\,\Delta C_{e,i}}{2}.
\end{aligned}
\label{eq:norm}
\end{equation}

Here $z_{s,i}$ is the normalized impedance of the series element, with $Y_{s,i}$ from Eq.~(\ref{eq:ys}), all losses included (Sec.~\ref{sec:resonance}), and $y_{p,i}$ is the normalized shunt admittance on each side, with $\Delta C_{e,i}$ of Eq.~(\ref{eq:dce}). Terminate the pi-network with a normalized load $z$. Its input impedance is
\begin{equation}
\Pi_{i}(z) = \left[ y_{p,i} + \frac{1}{z_{s,i} + \left( y_{p,i} + 1/z \right)^{-1}} \right]^{-1},
\label{eq:pi}
\end{equation}

(shunt, series element, and shunt in cascade). The short at the distance $l_{\mathrm{short}}$ from the center of the slot of P has the normalized input impedance $z_{\mathrm{st}} = ( z_{\mathrm{pl}} + \tanh\gamma l_{\mathrm{short}} )/( 1 + z_{\mathrm{pl}}\tanh\gamma l_{\mathrm{short}} )$. Here $z_{\mathrm{pl}} = (1 + j)R_{s,\mathrm{line}}/\eta_{0}$ is the normalized surface impedance of the face of the short plate. The assembly proceeds from the short to the port:
\begin{equation}
\begin{aligned}
z_{\mathrm{P}} &= \Pi_{\mathrm{P}}\left( z_{\mathrm{st}} \right), \\
z_{\mathrm{P}}' &= \frac{z_{\mathrm{P}} + \tanh\gamma d}{1 + z_{\mathrm{P}}\tanh\gamma d}, \\
z &= \Pi_{\mathrm{G}}\left( z_{\mathrm{P}}' \right), \\
\Gamma &= \frac{z - 1}{z + 1}.
\end{aligned}
\label{eq:assembly}
\end{equation}

Here $z_{\mathrm{P}}$ is the impedance at the reference plane of P (Sec.~\ref{sec:branchdef}), on the line side of P, $z_{\mathrm{P}}'$ is that impedance transformed to the input plane, $z$ is the total normalized impedance at the input plane, and $\Gamma$ is the reflection coefficient there. The elements of the resonators depend on the permittivities $\left( \varepsilon_{\mathrm{G}},\varepsilon_{\mathrm{P}} \right)$ of the command.

$Z_{0}$ is taken as real. The line between the port and G adds only loss and is omitted. The near-field capacitance $C_{\mathrm{nf}}$ (Sec.~\ref{sec:resonance}) is omitted in this section and included in steps 2 to 4 of the design procedure. With $\Delta C_{e,i} = 0$, so that $\Pi_{i}(z) = z_{s,i} + z$, and with a lossless line and with the slot separation $d$ and the length $l_{\mathrm{short}}$ to the short integer multiples of half the wavelength, $\lambda/2$, Eq.~(\ref{eq:assembly}) reduces to $z = z_{\mathrm{G}} + z_{\mathrm{P}}$. This is the form of Eq.~(\ref{eq:gamma}). This is the half-wave special case of Sec.~\ref{sec:halfwave}.

\subsection{Phase, insertion loss, and winding number}\label{sec:phase}

The reflection coefficient provides the phase and the loss at a given command. This subsection defines the measures of a whole lap: the phase-averaged insertion loss, which weights each point by the phase it advances, and the largest insertion loss on the lap.

The phase and the insertion loss of the phase shifter are
\begin{equation}
\begin{aligned}
\varphi &= \arg\Gamma, \\
\mathrm{IL} &= - 20\log_{10}|\Gamma|.
\end{aligned}
\label{eq:phiIL}
\end{equation}

The winding number $W$ is Eq.~(\ref{eq:winding}). The absorbed fraction of the forward power is $\eta_{\mathrm{tot}} = 1 - |\Gamma|^{2}$ at the given command. Under phase rotation, the lap is traversed at constant $|d\varphi/dt|$, and the time average of a quantity $\eta$ over the lap is the phase-weighted mean
\begin{equation}
\langle\eta\rangle = \frac{\oint\eta\,|d\varphi|}{\oint|d\varphi|}.
\label{eq:mean}
\end{equation}

The phase-averaged insertion loss $\mathrm{IL}_{\mathrm{a}}$ and the maximum insertion loss $\mathrm{IL}_{\mathrm{max}}$ over the lap are
\begin{equation}
\begin{aligned}
\mathrm{IL}_{\mathrm{a}} &= - 10\log_{10}\frac{\oint|\Gamma|^{2}\,|d\varphi|}{\oint|d\varphi|} = - 10\log_{10}\left( 1 - \langle\eta_{\mathrm{tot}}\rangle \right), \\
\mathrm{IL}_{\mathrm{max}} &= - 20\log_{10}\min_{\mathrm{lap}}|\Gamma|.
\end{aligned}
\label{eq:ILa}
\end{equation}

The loss $\mathrm{IL}_{\mathrm{a}}$ weights each point of the lap by the phase it advances, and it corresponds to the time average of the power loss when the lap is traversed at constant $|d\varphi/dt|$. The insertion-loss side of the trade of Sec.~\ref{sec:determination} is evaluated with this rotation, and $\langle\eta_{\mathrm{tot}}\rangle$ is the quantity that the design procedure minimizes.

The phase shifter is endless when the lap image encircles $z = 1$. This requires opposite placement (Sec.~\ref{sec:principle}). It also requires that the lap image cross the real axis on both sides of $z = 1$. Section~\ref{sec:halfwave} gives this condition for a special case.

For two given resonators and a given length $l_{\mathrm{short}}$, the condition $|W| = 1$ holds only over a limited range of the slot separation $d$. As $d$ changes, the winding number can change only where the lap image passes through $z = 1$. There $\Gamma = 0$, and the absorbed fraction $\eta_{\mathrm{tot}} = 1 - |\Gamma|^{2}$ reaches 1. The mean absorbed fraction $\langle\eta_{\mathrm{tot}}\rangle$ therefore rises steeply toward both ends of the range, and its minimum lies inside the range. Such a range recurs near every multiple of half the wavelength. The phase shifters of this paper use the one near $\lambda/2$, because a longer line has more loss.

\subsection{Absorbed fractions}\label{sec:absorbed}

The power that is not reflected is absorbed in the two resonators and in the line. This subsection finds how the absorbed power divides among them, and within each resonator among its parts, which is what the thermal model of Sec.~\ref{sec:thermal} needs.

\emph{Dissipation in each resonator.} For the forward power $P_{f}$ and the reflection coefficient $\Gamma$, the voltage and current at the input plane are $V_{\mathrm{in}} = \sqrt{2P_{f}Z_{0}}\,(1 + \Gamma)$ and $I_{\mathrm{in}} = \sqrt{2P_{f}/Z_{0}}\,(1 - \Gamma)$. The current in the series element of G is $I_{s,\mathrm{G}} = I_{\mathrm{in}} - Y_{p,\mathrm{G}}V_{\mathrm{in}}$. The voltage and current are then propagated through the series element, the second shunt, and the line $d$. At P the current through its first shunt is subtracted in the same way, which gives the current $I_{s,\mathrm{P}}$ in the series element of P. Each series element absorbs the power
\begin{equation}
\begin{aligned}
P_{i} &= \frac{1}{2}\left| I_{s,i} \right|^{2}\,\text{Re}\,Z_{s,i}, \\
Z_{s,i} &= \frac{1}{Y_{s,i}}, \\
\eta_{i} &= \frac{P_{i}}{P_{f}}.
\end{aligned}
\label{eq:eta}
\end{equation}

The shunts $Y_{p,i}$ are lossless. Power balance at the port gives
\begin{equation}
\eta_{\mathrm{tot}} = 1 - |\Gamma|^{2} = \eta_{\mathrm{G}} + \eta_{\mathrm{P}} + \eta_{\mathrm{line}},
\label{eq:balance}
\end{equation}
where $\eta_{\mathrm{line}} \geq 0$ is the fraction lost in the line sections, including the shorted section of length $l_{\mathrm{short}}$ beyond resonator P. It vanishes for $\alpha = 0$.

At a fixed command and fixed temperatures the equations are linear in the RF fields, so each $\eta$ is independent of $P_{f}$ and the power enters only through the temperatures. This is why $P_{f}$ factors out of the thermal model (Sec.~\ref{sec:thermal}).

\emph{Source groups.} The thermal model (Sec.~\ref{sec:thermal}) needs the dissipation of a resonator by location. Every loss is entered in the thermal model as a heat source at the place where it is dissipated, on a copper surface or in a dielectric. From there the heat reaches the coolant by conduction through the copper to the walls of the coolant channels. The conduction solution of Sec.~\ref{sec:chain} computes the temperatures along this path. The dissipation is divided among source groups, indexed by $q$. They are the cavity ($P_{\mathrm{cav}}$), the pocket walls ($P_{\mathrm{pocket}}$), the recess-well walls ($P_{\mathrm{well}}$), the electrode faces ($P_{\mathrm{el}}$), and the dielectric ($P_{\mathrm{diel}}$). The parts of the two slot faces that bound the pocket are called the pocket walls. The parts that bound the recess well are called the recess-well walls. The electrode faces are the parts of the two slot faces that the laminate covers, and the faces of the $N_{w} - 1$ spacers that separate the $N_{w}$ wafers. The groups are computed in two ways, one for each model of the resonator.

\emph{Source groups of the lowest-order circuit.} The procedure first compares candidate values of the limit temperature $T_{\mathrm{lim}}$ and of the number of wafers $N_{w}$ with the lowest-order circuit (Sec.~\ref{sec:steps}). For this comparison the groups follow from the currents of Eq.~(\ref{eq:armcur}):
\begin{equation}
\begin{aligned}
P_{\mathrm{cav}} &= \tfrac{1}{2}\left| I_{\mathrm{cav}} \right|^{2}R_{\mathrm{cav},i}, \\
P_{\mathrm{pocket}} &= \tfrac{1}{2}\left| I_{c} \right|^{2}\frac{R_{s}}{\pi}\ln\frac{r_{I}}{r_{\mathrm{oc},i}}, \\
P_{\mathrm{well}} &= \tfrac{1}{2}\left| I_{r} \right|^{2}\frac{R_{s}}{\pi}\ln\frac{a}{r_{O}}, \\
P_{\mathrm{el}} &= \tfrac{1}{2}N_{w}\frac{R_{s}}{\pi}\left[ \left| I_{c} \right|^{2}\ln\frac{r_{x}}{r_{I}} + \left| I_{r} \right|^{2}\ln\frac{r_{O}}{r_{x}} - \left| I_{\mathrm{sh}} \right|^{2}\kappa \right], \\
P_{\mathrm{diel}} &= \tfrac{1}{2}\left| I_{\mathrm{sh}} \right|^{2}R_{d,i}.
\end{aligned}
\label{eq:groups}
\end{equation}

Here $r_{I}$, $r_{O}$, $r_{x}$, and $\kappa$ are the radii and the meander coefficient of Eq.~(\ref{eq:u}). The cavity loss $P_{\mathrm{cav}}$ is divided among the inner conductor of the cavity, its copper outer conductor, and the end walls in proportion to $\left( 2S_{i} + w_{\mathrm{slot},i}\cos^{2}\beta l_{\mathrm{oc},i} \right)/r_{\mathrm{in},i}$, $2S_{i}/r_{\mathrm{oc},i}$ and $2\ln\left( r_{\mathrm{oc},i}/r_{\mathrm{in},i} \right)$. Here $w_{\mathrm{slot},i}$ is the slot width, $S_{i}$ is the effective length of the copper outer conductor beyond one slot edge, $l_{\mathrm{oc},i}$ is the length of the copper outer conductor beyond each slot edge, and $r_{\mathrm{in},i}$ and $r_{\mathrm{oc},i}$ are the radii of the inner and outer conductors of the cavity. The three expressions are proportional to the three terms $1/Q_{\mathrm{in},i}$, $1/Q_{\mathrm{oc},i}$ and $1/Q_{\mathrm{end},i}$ of Eq.~(\ref{eq:qcu}). The dielectric loss is divided between the FE and the diamond in proportion to the capacitance of each times its loss tangent, $C_{\mathrm{FE},i}\tan\delta_{\mathrm{eff},i}$ and $C_{\mathrm{dia},i}\tan\delta_{\mathrm{dia}}$. Each group is the loss of series resistances of the circuit of Fig.~\ref{fig:rescircuit}, so the groups add up to the dissipation $\tfrac{1}{2}\left| I_{s,i} \right|^{2}\,\text{Re}\,Z_{i}$ of the resonator.

\emph{Source groups of the detailed resonator model.} In the detailed resonator model the source groups follow from the field of the radial lines of Sec.~\ref{sec:oddmm}. The voltage across the series element of resonator $i$ is $V_{s,i} = I_{s,i}Z_{s,i}$. The field of Eq.~(\ref{eq:radialE}) is propagated as in Sec.~\ref{sec:oddmm} and scaled so that the axial field at the slot opening is $E_{z}(a) = V_{s,i}/w_{\mathrm{slot},i}$. It gives the loss of each surface and each layer:
\begin{equation}
\begin{aligned}
P_{\mathrm{cav},\mathrm{in}} &= \tfrac{1}{2}R_{s}\left| H_{\varphi}\left( r_{\mathrm{in},i} \right) \right|^{2}2\pi r_{\mathrm{in},i}l_{\mathrm{cav},i}, \\
P_{\mathrm{cav},\mathrm{oc}} &= \tfrac{1}{2}R_{s}\left| H_{\varphi}\left( r_{\mathrm{oc},i} \right) \right|^{2}2\pi r_{\mathrm{oc},i}\left( l_{\mathrm{cav},i} - w_{\mathrm{slot},i} \right), \\
P_{\mathrm{cav},\mathrm{end}} &= R_{s}\int_{r_{\mathrm{in},i}}^{r_{\mathrm{oc},i}}\left| H_{\varphi} \right|^{2}2\pi r\,dr, \\
P_{\mathrm{pocket}} &= R_{s}\int_{r_{\mathrm{oc},i}}^{r_{I}}\left| H_{\varphi} \right|^{2}2\pi r\,dr, \\
P_{\mathrm{well}} &= R_{s}\int_{r_{O}}^{a}\left| H_{\varphi} \right|^{2}2\pi r\,dr, \\
P_{\mathrm{el}} &= N_{w}R_{s}\int_{r_{I}}^{r_{O}}\left| H_{\varphi} \right|^{2}2\pi r\,dr, \\
P_{\mathrm{FE},i} &= \tfrac{1}{2}\omega\varepsilon_{0}\varepsilon_{i}F_{h}\tan\delta_{\mathrm{eff},i}\int_{\mathrm{FE}}\left| E_{z} \right|^{2}w_{\mathrm{slot},i}\,2\pi r\,dr, \\
P_{\mathrm{dia},i} &= \tfrac{1}{2}\omega\varepsilon_{0}\varepsilon_{\mathrm{dia}}F_{h}\tan\delta_{\mathrm{dia}}\int_{\mathrm{dia}}\left| E_{z} \right|^{2}w_{\mathrm{slot},i}\,2\pi r\,dr.
\end{aligned}
\label{eq:groupsrl}
\end{equation}

Here $P_{\mathrm{cav},\mathrm{in}}$, $P_{\mathrm{cav},\mathrm{oc}}$, and $P_{\mathrm{cav},\mathrm{end}}$ are the losses on the inner conductor of the cavity, on its outer conductor, and on the two end walls. Together they make up $P_{\mathrm{cav}}$. The field $H_{\varphi}\left( r_{\mathrm{oc},i} \right)$ is that on the cavity side of the outer conductor. The losses $P_{\mathrm{FE},i}$ and $P_{\mathrm{dia},i}$ make up $P_{\mathrm{diel}}$. Their integrals run over the FE ring and over the two diamond rings.

The factors of Eq.~(\ref{eq:groupsrl}) count the faces. The end walls, the pocket and the recess well each have two faces. The laminate has $2N_{w}$ electrode faces, which are those of the $N_{w} - 1$ spacers and the two slot faces. The loss of the spacer end faces of Sec.~\ref{sec:oddmm} is charged to the electrode faces.

The losses of Eq.~(\ref{eq:groupsrl}) are all of the power that enters the radial lines. The fringe capacitances and the shunts are lossless. The groups therefore add up to $P_{i}$ of Eq.~(\ref{eq:eta}).

The eight groups of Eq.~(\ref{eq:groupsrl}) refine the five of Eq.~(\ref{eq:groups}). $P_{\mathrm{cav}}$ splits into $P_{\mathrm{cav},\mathrm{in}}$, $P_{\mathrm{cav},\mathrm{oc}}$, and $P_{\mathrm{cav},\mathrm{end}}$, and $P_{\mathrm{diel}}$ splits into $P_{\mathrm{FE},i}$ and $P_{\mathrm{dia},i}$. The loss of group $q$ of resonator $i$ is written $P_{q,i}$, and its absorbed fraction is $\eta_{q,i} = P_{q,i}/P_{f}$. The heat of the laminate of resonator $i$ is $P_{\mathrm{lam},i}$. It is the sum of the FE, diamond, and electrode-face groups, and $\eta_{\mathrm{lam},i} = P_{\mathrm{lam},i}/P_{f}$.

\emph{Heat of the line surface.} The inner-conductor surface of the line carries the line current everywhere except across the slot opening. There the current runs on the slot faces and through the laminate, and its loss is already in the groups of Eq.~(\ref{eq:groupsrl}). This heat is part of $\eta_{\mathrm{line}}$ of Eq.~(\ref{eq:balance}), not of $P_{i}$. It is the ninth source group of the thermal model (Sec.~\ref{sec:chain}). The fractions $\eta_{q,i}$ and the mean $\langle\eta_{\mathrm{tot}}\rangle$ of Eq.~(\ref{eq:mean}) feed the thermal model.

\subsection{The half-wave special case}\label{sec:halfwave}

The special case is a limit of the circuit in which the impedances of the two resonators add at the port. Its results are analytic. They give the optimum for two resonators of equal quality factor and equal tuning range. They also show how the loss depends on the loss tangent, the copper quality factor, and the tuning range. The device values come from the full assembly of Eq.~(\ref{eq:assembly}).

\emph{Conditions.} The line is lossless. The lengths $d$ and $l_{\mathrm{short}}$ are integer multiples of $\lambda/2$, so $z = z_{\mathrm{G}} + z_{\mathrm{P}}$. The resonators have the form of Eq.~(\ref{eq:zi}) with the shunt resistance $R_{\mathrm{sh},i}$ held fixed along the lap (the fixed-$R_{\mathrm{sh},i}$ model). Placement is opposite (Sec.~\ref{sec:principle}). The capacitance is proportional to the permittivity, $C \propto \varepsilon$, and the resonance frequency is $f_{i} \propto C^{-1/2}$. Define
\begin{equation}
\begin{aligned}
x_{C,i} &= \frac{1}{2\pi f_{0}C_{\mathrm{lam},i}Z_{0}}, \\
\frac{R_{\mathrm{sh},i}}{Z_{0}} &= Q_{0,i}x_{C,i}, \\
n_{\varepsilon} &= \frac{\varepsilon_{\mathrm{hi}}}{\varepsilon_{\mathrm{lo}}}, \\
\zeta_{e,i} &= Q_{0,i}\left( \sqrt{n_{\varepsilon}} - \frac{1}{\sqrt{n_{\varepsilon}}} \right).
\end{aligned}
\label{eq:xc}
\end{equation}

Here $x_{C,i}$ is the normalized reactance of the resonator capacitance $C_{\mathrm{lam},i}$ and $n_{\varepsilon}$ is the tuning ratio of the FE between the rails, the high rail $\varepsilon_{\mathrm{hi}} = \varepsilon(T,0)$ and the low rail $\varepsilon_{\mathrm{lo}}$ (Sec.~\ref{sec:command}). In the special case of this section the low rail is the permittivity at the maximum bias field, $\varepsilon_{\mathrm{lo}} = \varepsilon\left( T,E_{\mathrm{max}} \right)$. The designs place the low rail higher, at $\varepsilon\left( T - \Delta T_{r},E_{\mathrm{max}} \right)$, where the temperature interval $\Delta T_{r}$ is called the rail margin (Sec.~\ref{sec:authority}). The far rail of a resonator is the rail away from its resonance. Here $\zeta_{e,i}$ is the magnitude of the detuning $\zeta_{i}$ of Eq.~(\ref{eq:zi}) at the far rail of resonator $i$. It is the detuning across the tuning window. The resonance lies on the other rail, so the resonance frequency relative to the operating frequency is $f_{i}/f_{0} = n_{\varepsilon}^{\pm 1/2}$ at the far rail, and Eq.~(\ref{eq:zi}) gives the last form of Eq.~(\ref{eq:xc}). The detuning spans $\zeta_{\mathrm{G}} \in \left[ - \zeta_{e,\mathrm{G}},0 \right]$ and $\zeta_{\mathrm{P}} \in \left[ 0,\zeta_{e,\mathrm{P}} \right]$. At the maximum bias field $E_{\mathrm{max}} = 8$~MV/m the BST-Mg of Appendix A has $n_{\varepsilon} = 1.441$ with both rails at 40~\textdegree{}C. Two resonators are called equivalent when they have equal $R_{\mathrm{sh},i}$, $Q_{0,i}$, and $\zeta_{e,i}$. The common values of two equivalent resonators are written without the index $i$. Because they resonate at opposite rails, equivalent resonators need $C_{0,\mathrm{P}}/C_{0,\mathrm{G}} = n_{\varepsilon}$.

\emph{Absorbed fractions at a point of the lap.} At a point of the lap, that is at a given command, the absorbed fraction of resonator $i$ is
\begin{equation}
\begin{aligned}
\eta_{i} &= \frac{4\,\text{Re}\,z_{i}}{|z + 1|^{2}}, \\
\frac{\eta_{\mathrm{G}}}{\eta_{\mathrm{P}}} &= \frac{R_{\mathrm{sh},\mathrm{G}}\left( 1 + \zeta_{\mathrm{P}}^{2} \right)}{R_{\mathrm{sh},\mathrm{P}}\left( 1 + \zeta_{\mathrm{G}}^{2} \right)}.
\end{aligned}
\label{eq:etapoint}
\end{equation}

Here $z_{i}$ is the normalized impedance of resonator $i$ {[}Eq.~(\ref{eq:zi}){]}, and $z = z_{\mathrm{G}} + z_{\mathrm{P}}$ is the total normalized impedance at the input plane. The total absorbed fraction is $1 - |\Gamma|^{2} = 4\,\text{Re}\,z/|z + 1|^{2}$. The two resonators carry the same current, so each absorbs in proportion to $\text{Re}\,z_{i}$.

\emph{Maximum-loss points.} A maximum-loss point of the lap is a point of largest $\eta_{\mathrm{tot}}$. On each of the two edges of the rectangle where one resonator stays at its far rail, the other resonator is swept from its far rail toward its resonance. Its absorbed fraction grows on the way, and the total loss on the edge rises to a maximum, most of it in the swept resonator. The lap therefore has two maximum-loss points, one on each of these edges, each belonging to a different resonator. For equivalent resonators the two edges are alike, and the two points have equal $|\Gamma|$ and equal $\eta_{\mathrm{tot}}$, on opposite sides of the real axis of $z$.

\emph{Real-axis crossings.} The crossings give one condition for an endless lap: a lap image can wind around the match point $z = 1$ only if it crosses the real axis on both sides of it. On a resonator circle the normalized impedance $z_{i}$ of the resonator obeys $\text{Re}\,z_{i} = \left| z_{i} \right|^{2}Z_{0}/R_{\mathrm{sh},i}$. A lap image with $|W| = 1$ crosses the real axis of $z$ at $x_{-} < 1$ and at $x_{+} > 1$. The lap image is on the real axis where $\text{Im}\,z_{\mathrm{G}} = -\text{Im}\,z_{\mathrm{P}}$. For equivalent resonators, with $\text{Im}\,z_{i}$ of Sec.~\ref{sec:principle}, this is where $| \zeta_{\mathrm{G}} |/( 1 + \zeta_{\mathrm{G}}^{2} ) = | \zeta_{\mathrm{P}} |/( 1 + \zeta_{\mathrm{P}}^{2} )$. The function $|\zeta|/\left( 1 + \zeta^{2} \right)$ takes each of its values at both $|\zeta|$ and $1/|\zeta|$. A crossing $z = x$ therefore lies either where the two detunings have a common magnitude, $\left| \zeta_{\mathrm{G}} \right| = \left| \zeta_{\mathrm{P}} \right| = \zeta_{c}$ with $0 \leq \zeta_{c} \leq \zeta_{e}$, giving $x = 2R_{\mathrm{sh}}/\left[ Z_{0}\left( 1 + \zeta_{c}^{2} \right) \right]$, or where $\left| \zeta_{\mathrm{G}} \right|\left| \zeta_{\mathrm{P}} \right| = 1$, giving $x = R_{\mathrm{sh}}/Z_{0}$. Hence for any closed path in the tuning window $x_{-} \geq 2R_{\mathrm{sh}}/\left[ Z_{0}\left( 1 + \zeta_{e}^{2} \right) \right]$ and $x_{+} \leq 2R_{\mathrm{sh}}/Z_{0}$. Both bounds are reached at corners of the rectangle: both resonators at their far rails, and both resonators resonant. The rectangle therefore brackets the match point whenever $2R_{\mathrm{sh}}/\left[ Z_{0}\left( 1 + \zeta_{e}^{2} \right) \right] < 1 < 2R_{\mathrm{sh}}/Z_{0}$.

\emph{Closed form of the phase-weighted losses.} Away from resonance, where $\left| \zeta_{i} \right| \gg 1$, a resonator is a reactance with a small resistance, $z_{i} \approx jX_{i} + X_{i}^{2}Z_{0}/R_{\mathrm{sh},i}$, with $X_{i} = - R_{\mathrm{sh},i}/\left( Z_{0}\zeta_{i} \right)$. Without the losses the lap image is $z = jX$ with $X = X_{\mathrm{G}} + X_{\mathrm{P}}$, so that $\Gamma$ lies on the unit circle and $|d\varphi| = 2\,|dX|/\left( 1 + X^{2} \right)$. Let $X_{e,i} = R_{\mathrm{sh},i}/\left( Z_{0}\zeta_{e,i} \right)$ be the magnitude of the reactance of resonator $i$ at its far rail. Further, let $\Delta = X_{e,\mathrm{G}} - X_{e,\mathrm{P}}$ and $\psi = \arctan\Delta$. On the two edges where one resonator is at its far rail, $X$ runs over $( - \infty,\Delta)$ and $(\Delta,\infty)$. Together they make the full turn, $\oint|d\varphi| = 2\pi$. The two edges where one resonator is resonant add only terms of order $\left( Z_{0}/R_{\mathrm{sh},i} \right)^{2}$. Away from resonance $\eta_{i} \approx 4X_{i}^{2}Z_{0}/\left[ R_{\mathrm{sh},i}\left( 1 + X^{2} \right) \right]$. On the edge where P is at its far rail, $X_{\mathrm{G}} = X + X_{e,\mathrm{P}}$ and $X$ runs from $\Delta$ to $\infty$. On the edge where G is at its far rail, $X_{\mathrm{G}} = X_{e,\mathrm{G}}$ and $X$ runs from $-\infty$ to $\Delta$. The phase-weighted mean of $\eta_{\mathrm{G}}$ over the two edges is therefore
\begin{equation}
\langle\eta_{\mathrm{G}}\rangle = \frac{4Z_{0}}{\pi R_{\mathrm{sh},\mathrm{G}}}\left[ \int_{\Delta}^{\infty}\frac{\left( X + X_{e,\mathrm{P}} \right)^{2}}{\left( 1 + X^{2} \right)^{2}}\,dX + X_{e,\mathrm{G}}^{2}\int_{-\infty}^{\Delta}\frac{dX}{\left( 1 + X^{2} \right)^{2}} \right].
\label{eq:etaint}
\end{equation}

Both integrals have textbook solutions, obtained by writing $X$ as the tangent of an angle. The mean of $\eta_{\mathrm{P}}$ follows in the same way, with the roles of G and P exchanged. The results are
\begin{equation}
\begin{aligned}
\langle\eta_{\mathrm{G}}\rangle &= \frac{4Z_{0}}{\pi R_{\mathrm{sh},\mathrm{G}}}\left[ \Lambda + \frac{\pi}{4} - \frac{\psi}{2} + \frac{\sin 2\psi}{4} + X_{e,\mathrm{P}}\cos^{2}\psi \right], \\
\langle\eta_{\mathrm{P}}\rangle &= \frac{4Z_{0}}{\pi R_{\mathrm{sh},\mathrm{P}}}\left[ \Lambda + \frac{\pi}{4} + \frac{\psi}{2} - \frac{\sin 2\psi}{4} + X_{e,\mathrm{G}}\cos^{2}\psi \right],
\end{aligned}
\label{eq:etaGP}
\end{equation}
\begin{equation*}
\Lambda = X_{e,\mathrm{G}}^{2}\left( \frac{\pi}{4} + \frac{\psi}{2} + \frac{\sin 2\psi}{4} \right) + X_{e,\mathrm{P}}^{2}\left( \frac{\pi}{4} - \frac{\psi}{2} - \frac{\sin 2\psi}{4} \right).
\end{equation*}

Equation~(\ref{eq:etaGP}) does not require equal $Q_{0,i}$ or $\zeta_{e,i}$. It is general in the resonator parameters only: $d$ and $l_{\mathrm{short}}$ remain multiples of $\lambda/2$, and the fixed-$R_{\mathrm{sh},i}$ model holds. For equivalent resonators $\Delta = 0$ and
\begin{equation}
\begin{aligned}
\langle\eta_{\mathrm{G}}\rangle &= \langle\eta_{\mathrm{P}}\rangle = \frac{Z_{0}}{R_{\mathrm{sh}}}\left( 1 + \frac{4}{\pi}X_{e} + 2X_{e}^{2} \right), \\
\langle\eta_{\mathrm{tot}}\rangle &= 2\langle\eta_{\mathrm{G}}\rangle, \\
X_{e} &= \frac{R_{\mathrm{sh}}}{Z_{0}\zeta_{e}}.
\end{aligned}
\label{eq:etaid}
\end{equation}

\emph{Optimum.} The ratio $R_{\mathrm{sh}}/Z_{0}$ measures the coupling of a resonator to the line. With $R_{\mathrm{sh}}/Z_{0} = Q_{0}x_{C}$, the mean absorbed fraction $\langle\eta_{\mathrm{tot}}\rangle$ of Eq.~(\ref{eq:etaid}) is smallest at $X_{e} = 1/\sqrt{2}$, that is
\begin{equation}
\begin{aligned}
x_{C} &= \frac{\zeta_{e}}{\sqrt{2}\,Q_{0}}, \\
\langle\eta_{\mathrm{tot}}\rangle_{\mathrm{min}} &= \frac{4\sqrt{2} + 8/\pi}{\zeta_{e}}.
\end{aligned}
\label{eq:xcopt}
\end{equation}

At equal $Q_{0}$ and $\zeta_{e}$ the sum $\langle\eta_{\mathrm{G}}\rangle + \langle\eta_{\mathrm{P}}\rangle$ of Eq.~(\ref{eq:etaGP}) is also smallest at $X_{e,\mathrm{G}} = X_{e,\mathrm{P}} = 1/\sqrt{2}$. Within the fixed-$R_{\mathrm{sh},i}$ model two resonators of equal $Q_{0}$ and $\zeta_{e}$ are therefore best made equivalent. Resonators that are not equivalent increase the loss. Let the ratio $X_{e,\mathrm{P}}/X_{e,\mathrm{G}}$ be held fixed and both reactances be scaled together until the sum of Eq.~(\ref{eq:etaGP}) is smallest. This smallest value exceeds $\langle\eta_{\mathrm{tot}}\rangle_{\mathrm{min}}$ of Eq.~(\ref{eq:xcopt}) by 7.4\% at the ratio 1.44 and by 26\% at the ratio 2. The inverse ratios give the same excess.

The procedure nevertheless accepts resonators that are not equivalent. The power rating is set by the higher of the two peak FE temperatures, and the two resonators do not heat alike. The capacitances are therefore chosen to equalize the two peak FE temperatures, which raises the rating (Sec.~\ref{sec:balance}).

\begin{figure}[htbp]
\includegraphics[width=0.62\textwidth]{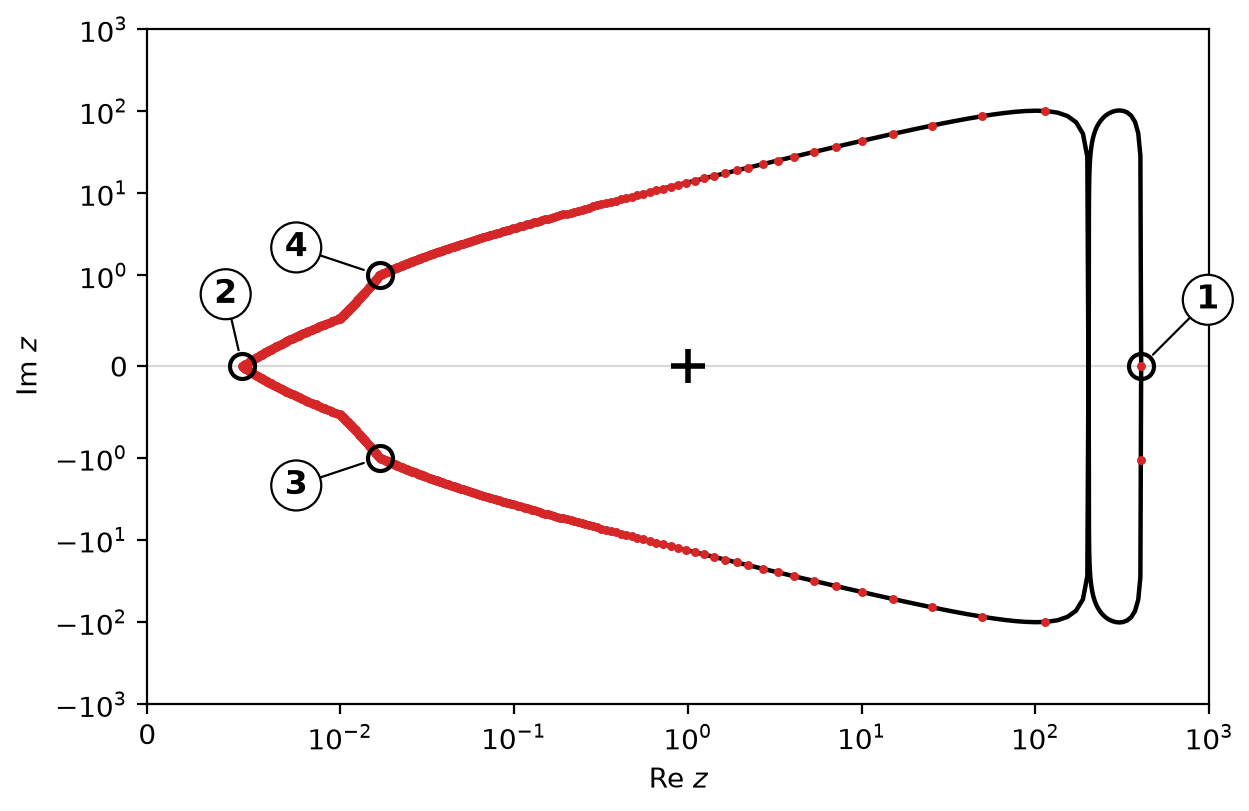}
\caption{\label{fig:lap}Lap image of the special case at 400~MHz and 40~\textdegree{}C ($Q_{0} = 783$, $R_{\mathrm{sh}}/Z_{0} = 203$, $n_{\varepsilon} = 1.441$ with both rails at 40~\textdegree{}C) in the $z$ plane, both axes symmetric-logarithmic (linear near zero). Black, the lap; red, the lowest-loss command for each phase. 1, both resonators resonant; 2, both resonators at their far rails; 3 and 4, the two maximum-loss points; +, the match point $z = 1$.}
\end{figure}

\begin{figure}[htbp]
\includegraphics[width=0.50\textwidth]{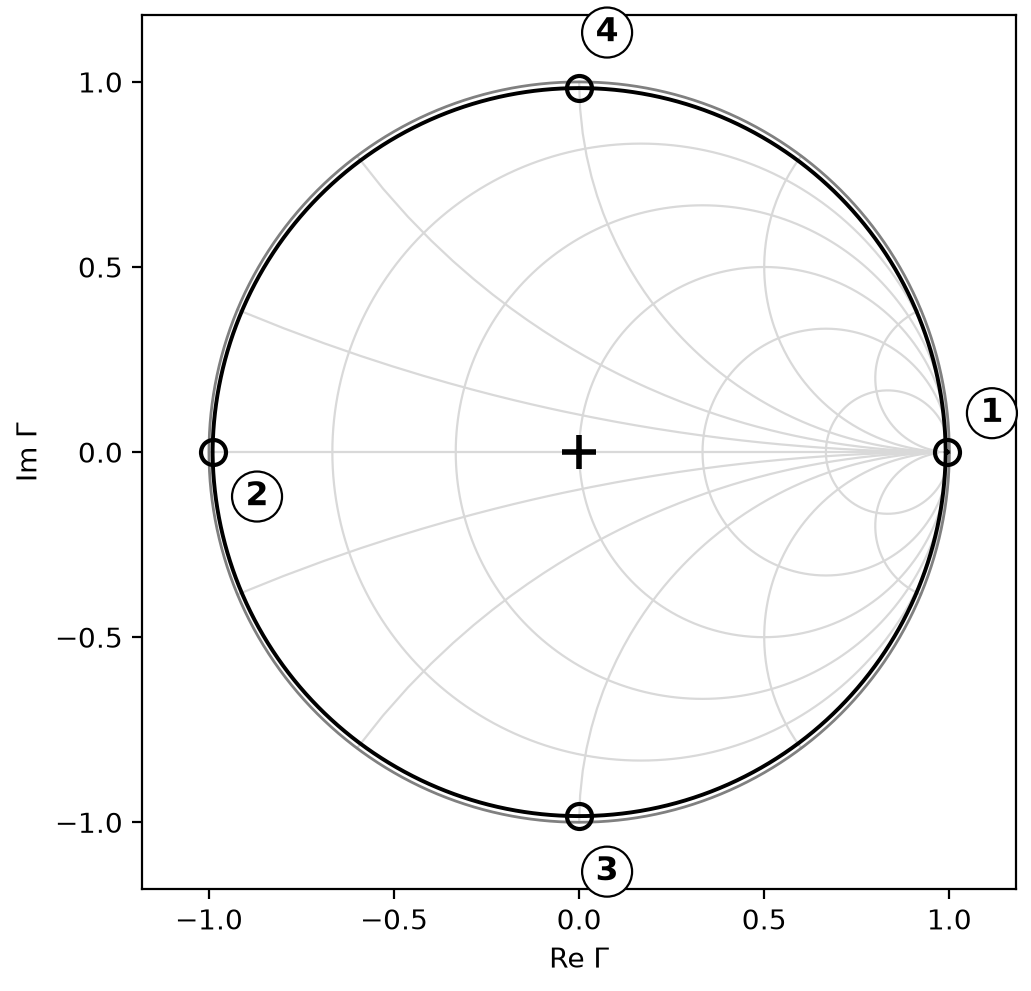}
\caption{\label{fig:lapsmith}The lap of Fig.~\ref{fig:lap} on the Smith chart, $\Gamma = (z - 1)/(z + 1)$; $n_{\varepsilon} = 1.441$ with both rails at 40~\textdegree{}C. Black, the lap; dark gray, $|\Gamma| = 1$; light gray, the circles of constant resistance and constant reactance. Call-outs as in Fig.~\ref{fig:lap}; +, the match point $\Gamma = 0$.}
\end{figure}

\emph{Lap image of an example.} Figure~\ref{fig:lap} shows the lap image of the special case at 400~MHz for equivalent resonators at the optimum of Eq.~(\ref{eq:xcopt}), at 40~\textdegree{}C, with $Q_{0} = 783$ and $R_{\mathrm{sh}}/Z_{0} = 203$. It also shows, for each of 720 bins of the phase $\varphi$, the command anywhere in the tuning window that delivers that phase with the smallest insertion loss. These points lie on the image of the rectangle, apart from small departures near the corner where both resonators are at resonance. For this lap the rectangle therefore delivers almost every phase at the lowest loss that the tuning window allows. Figure~\ref{fig:lapsmith} shows the image of the same lap on the Smith chart. The whole image lies close to the unit circle, $|\Gamma|$ near 1, and encircles the center once.

\emph{Dependence on the FE temperature.} The detuning at the far rail is $\zeta_{e} = 2Q_{0}\sinh\left( \tfrac{1}{2}\ln n_{\varepsilon} \right) \approx Q_{0}\ln n_{\varepsilon}$, within 1\% for $n_{\varepsilon} \leq 1.6$. The unloaded quality factor obeys $1/Q_{0} \approx \tan\delta + 1/Q_{\mathrm{cu}}$. The first term is the dielectric loss of the laminate. The second term is the copper loss of the cavity, with $Q_{\mathrm{cu}}$ the copper quality factor of the cavity {[}Eq.~(\ref{eq:qcu}){]}. Equation~(\ref{eq:xcopt}) then shows that $\langle\eta_{\mathrm{tot}}\rangle_{\mathrm{min}}$ scales as $\left( \tan\delta + 1/Q_{\mathrm{cu}} \right)/\ln n_{\varepsilon}$. Both $\tan\delta$ and $n_{\varepsilon}$ fall as the FE warms. How much they fall depends on the sample. For the BST-Mg sample measured in Ref.~\cite{Euclid23}, $\tan\delta$ falls by 17\% from 30 to 50~\textdegree{}C. Over the same range $n_{\varepsilon}$ falls from 1.54 to 1.36 at $E_{\mathrm{max}} = 8$~MV/m, and $\ln n_{\varepsilon}$ falls by 28\%. For this sample the narrowing of the tuning window outweighs the lower loss tangent. The insertion loss therefore favors a low $T_{\mathrm{lim}}$.

\begin{figure}[htbp]
\includegraphics[width=0.64\textwidth]{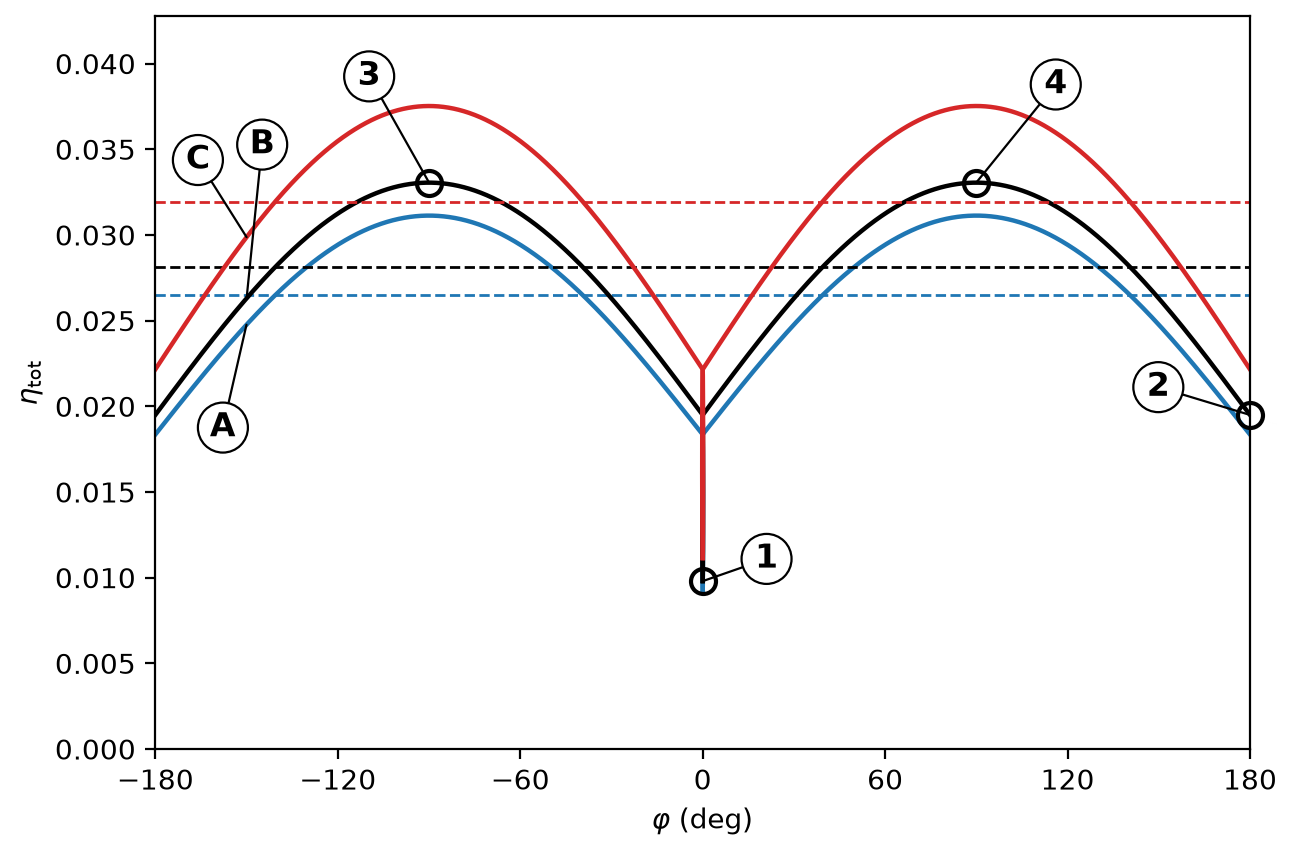}
\caption{\label{fig:etalap}Loss $\eta_{\mathrm{tot}} = 1 - |\Gamma|^{2}$ along the lap of the special case at 400~MHz against the phase $\varphi$. A, B, C: 30, 40, and 50~\textdegree{}C ($Q_{0} = 703$, 783, and 811), both rails at the temperature of the curve ($n_{\varepsilon} = 1.441$ at 40~\textdegree{}C); dashed, the phase-weighted means. Call-outs 1 to 4 on the 40~\textdegree{}C curve as in Fig.~\ref{fig:lap}.}
\end{figure}

Figure~\ref{fig:etalap} shows the loss $\eta_{\mathrm{tot}}$ along the lap of the special case at 400~MHz, at 30, 40, and 50~\textdegree{}C. At each temperature the two resonators are equivalent and at the optimum of Eq.~(\ref{eq:xcopt}). The rails, the loss tangent and the copper quality factor are those of that temperature. The loss is smallest where both resonators are at resonance and largest near $\varphi = \pm 90^{\circ}$. The phase-weighted means give $\mathrm{IL}_{\mathrm{a}} = 0.117$, 0.124, and 0.141~dB, and their ratios follow the scaling $\left( \tan\delta + 1/Q_{\mathrm{cu}} \right)/\ln n_{\varepsilon}$ to within 0.2\%.

\emph{Accuracy of the closed forms.} The closed forms neglect terms of order $Z_{0}/R_{\mathrm{sh},i}$, and they err on the high side. They were too high for every lap that was computed numerically, with $R_{\mathrm{sh},i}/Z_{0}$ from 20 to 500 and with resonators whose shunt resistances differ by up to a factor of 2. For the equivalent resonators of Fig.~\ref{fig:lap} ($Q_{0} = 783$, $R_{\mathrm{sh}}/Z_{0} = 203$, 40~\textdegree{}C), at the optimum of Eq.~(\ref{eq:xcopt}), Eq.~(\ref{eq:etaid}) gives $\langle\eta_{\mathrm{tot}}\rangle = 0.0285$ against 0.0281 on the lap computed numerically in the same model, 1.5\% high. The resonators of the worked examples are unequal. With their $R_{\mathrm{sh},i}$ and $\zeta_{e,i}$, the sum of Eq.~(\ref{eq:etaGP}) is 2.0, 3.2, and 6.6\% high at 400~MHz, 800~MHz, and 1.3~GHz, again against the lap computed numerically in the same model. The error grows as $R_{\mathrm{sh},i}/Z_{0}$ falls. At 1.3~GHz, $R_{\mathrm{sh},i}/Z_{0}$ is 46 in P and 68 in G.

\emph{Figure of merit against a single resonator.} A common figure of merit of a phase shifter is its phase range divided by its insertion loss. Here the loss is taken as the phase-averaged insertion loss $\mathrm{IL}_{\mathrm{a}}$ of Eq.~(\ref{eq:ILa}).

The single-resonator reflection phase shifter is treated in Ref.~\cite{BenZviMacpherson25}. It is the same circuit with one resonator, and its coupling trades phase range against loss. Its figure of merit is bounded by $\left( 9\ln 10/\pi \right)\zeta_{e} \approx 6.6\,\zeta_{e}$ \textdegree{}/dB. The bound is approached at small phase range, and the full circle is out of its reach.

The endless phase shifter covers the full circle. With the coupling optimized, Eq.~(\ref{eq:xcopt}), its figure of merit is $10.1\,\zeta_{e}$ \textdegree{}/dB. It thus exceeds the single resonator, taken where its figure of merit is highest, by a factor of 1.5.

\section{Thermal model and coolant}\label{sec:thermal}

The heat of each resonator reaches the coolant through the laminate, the diamond rings, and the copper. Section~\ref{sec:coolant} gives the coolant flow and the channels. Section~\ref{sec:chain} gives the thermal model and the power ratings it implies. Section~\ref{sec:authority} checks that the command stays within the reachable range of the bias at the settled temperature. Section~\ref{sec:tin} treats the dependence on the inlet temperature.

\subsection{Coolant flow and channels}\label{sec:coolant}

The coolant carries the heat away, and its flow sets two terms of the temperature rise: the warming of the water and the drop across the wall film. This subsection fixes the flow and lays out the channels that carry it.

The flow is not a free parameter. A faster flow warms less on its way and has a thinner wall film, so both terms fall as the velocity rises. The best velocity is therefore the largest allowed, $v = v_{\mathrm{cap}}$ in every torus, with $v_{\mathrm{cap}}$ the maximum velocity of Sec.~\ref{sec:variables}. The flow is set by $v_{\mathrm{cap}}$ and the channel geometry.

\begin{figure}[htbp]
\includegraphics[width=0.66\textwidth]{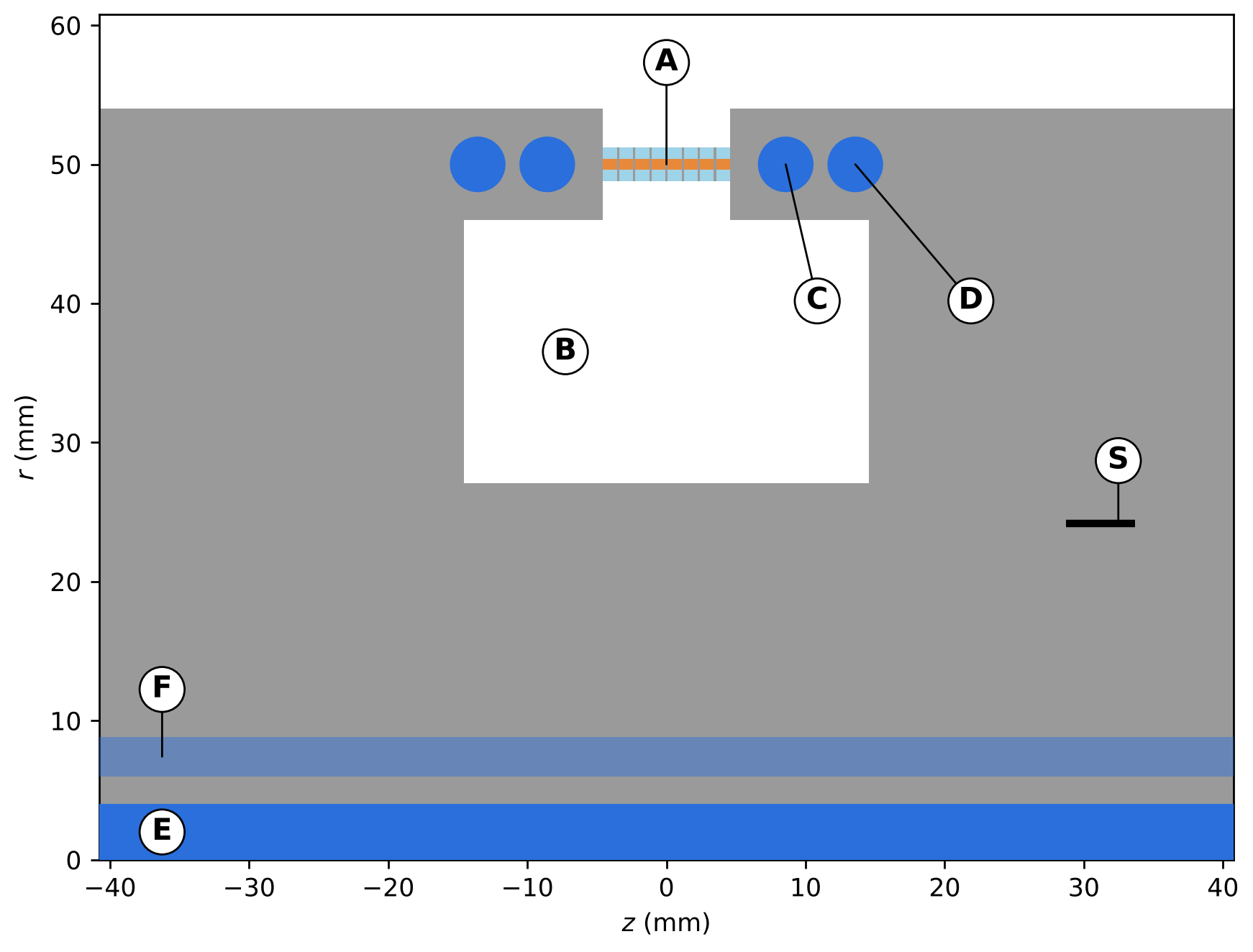}
\caption{\label{fig:channels}Resonator G of the 400~MHz phase shifter with its cooling channels, $r$--$z$ half-section. A, laminate; B, cavity; C, slot torus beside the laminate; D, end torus, beyond the slot torus in $z$; E, axial return bore; F, supply bores, in projection; S, 5~mm scale bar. Copper is gray, vacuum is white, and water is dark blue. The supply bores in projection are gray-blue. The FE rings are orange and the diamond rings are light blue.}
\end{figure}

\begin{figure}[htbp]
\includegraphics[width=0.50\textwidth]{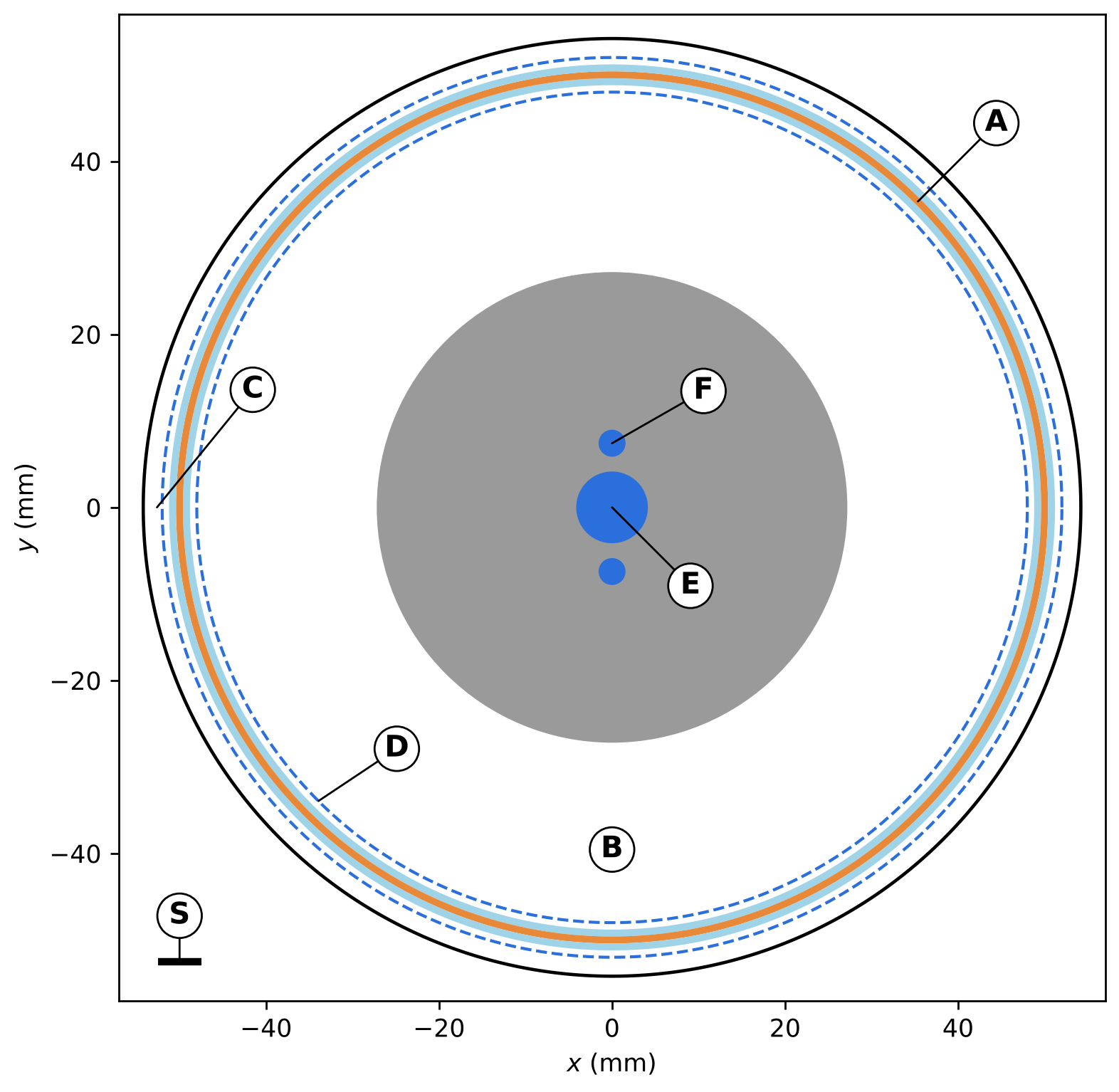}
\caption{\label{fig:feed}The same resonator in a plane through a wafer, $r$--$\varphi$ cross-section. Gray, copper (the inner conductor of the cavity is at the center); black circle, the surface of the inner conductor of the line, $r = a$. A, laminate rings; B, cavity and pocket; C, recess well; D, the two dashed circles, the inner and outer radii of the bore tori, which lie beside the laminate in $z$ and are seen here in projection; E, axial return bore; F, the two supply bores that pass the slot of G, at illustrative azimuths; S, 5~mm scale bar.}
\end{figure}

\emph{Channel rule.} The supply bores and the return bore that serve the tori are together called the coolant feed. The channel rule follows the construction practice of Ref.~\cite{BenZviMacpherson25}, extended here by the coolant feed. Figures~\ref{fig:channels} and \ref{fig:feed} show the result for resonator G.

\begin{itemize}\setlength{\itemsep}{0pt}
\item
  The cooling channels of a resonator are four bore tori of diameter $D_{B}$. The diameter $D_{B}$ is one of the cooling inputs of Sec.~\ref{sec:variables}.
\item
  One torus lies beside each place where the laminate meets the copper body, as close as the wall $g_{\mathrm{Cu}}$ allows. This is the slot torus. The laminate rests against the copper that holds it and is centered on its radius {[}Eq.~(\ref{eq:radialrules}){]}.
\item
  One torus lies beyond each slot torus, at the same radius and a separation $g_{\mathrm{ww}}$ farther out in $z$: its center is $D_{B} + g_{\mathrm{ww}}$ beyond that of the slot torus.
\item
  At least one wall $g_{\mathrm{Cu}}$ of copper separates every bore from every vacuum void and from the coaxial line, and two water channels have a separation of at least $g_{\mathrm{ww}}$.
\item
  Every torus runs at the maximum velocity $v_{\mathrm{cap}}$ and is a single loop: the water enters at one azimuth, runs once around, and leaves beside the entry into the return bore.
\item
  The water enters and leaves through the short plate. An axial return bore on the line axis carries the total flow. Around it run $n_{\mathrm{bores}}$ straight axial supply bores, at the radius $r_{s}$. There is one supply bore per torus. Each ends near the plane of its torus. The bores of the two port-side tori of G are the exception. They run on to a point 50~mm beyond the outermost torus of G on the port side. This point is the port-side end of the thermal model (Sec.~\ref{sec:chain}). The supply and return bores run at the velocity $v_{\mathrm{run}}$ of the engineering data, above $v_{\mathrm{cap}}$. Connecting bores of diameter $D_{B}$ lead from each supply bore to its torus and from the torus to the return bore. They are straight radial bores where a wall $g_{\mathrm{Cu}}$ of copper remains between them and the cavity, as at 1.3~GHz. At 400~MHz the planes of the tori cross the cavities, and at 800~MHz the slot tori lie too close to the ends of the cavities. There the connecting bores are led around the end wall of the cavity, which adds about 0.02 MPa to the supply pressure. The connecting bores are not included in the thermal model.
\item
  Each supply bore has an orifice. The supply pressure falls along the bores. Without orifices the tori near the short plate would therefore take more than their share of the flow. The orifices equalize the flow, so that every torus runs at $v_{\mathrm{cap}}$.
\end{itemize}

\emph{Flow and feed.} With $n_{\mathrm{bores}}$ tori in parallel at $v_{\mathrm{cap}}$, the heat-capacity rate is fixed, and the return and supply bores follow from $v_{\mathrm{run}}$:
\begin{equation}
\begin{aligned}
\dot{m}c_{p} &= n_{\mathrm{bores}}\,\frac{\pi D_{B}^{2}}{4}\,v_{\mathrm{cap}}\,\rho_{w}c_{p}, \\
D_{r} &= D_{B}\sqrt{\frac{n_{\mathrm{bores}}\,v_{\mathrm{cap}}}{v_{\mathrm{run}}}}, \\
D_{s} &= D_{B}\sqrt{\frac{v_{\mathrm{cap}}}{v_{\mathrm{run}}}}.
\end{aligned}
\label{eq:dret}
\end{equation}

Here $D_{r}$ is the diameter of the return bore and $D_{s}$ that of each supply bore. Water properties are taken at the inlet temperature. The supply bores are stacked on the return bore with one wall between, $r_{s} = D_{r}/2 + g_{\mathrm{Cu}} + D_{s}/2$, unless the wall between neighboring bores is the tighter condition, $r_{s} \geq \left( D_{s} + g_{\mathrm{Cu}} \right)/\left( 2\sin(\pi/n_{\mathrm{bores}}) \right)$. The return bore ($D_{r} = 8.0$~mm) and the supply bores ($D_{s} = 2.8$~mm, on a circle of radius $r_{s} = 7.4$~mm) are the same in all three phase shifters of Sec.~\ref{sec:examples}, because $D_{B}$, $n_{\mathrm{bores}}$ and the velocities are the same. The wall $g_{\mathrm{Cu}}$ then gives a lower bound on the radius $r_{\mathrm{in},i}$ of the inner conductor of the cavity: the cavity must clear the supply bores, $r_{\mathrm{in},i} \geq r_{s} + D_{s}/2 + g_{\mathrm{Cu}}$. The program requires that this lower bound lie at least $g_{\mathrm{cav}}$ below the radius of the outer conductor of the cavity, so that a cavity of the minimum gap fits. This condition is a lower bound on the line radius, $a > a_{\mathrm{min}} = r_{s} + D_{s}/2 + D_{B} + 3g_{\mathrm{Cu}} + g_{\mathrm{cav}}$. The bound does not depend on the frequency.

\emph{Velocities.} Both velocities rest on the operating experience of the Advanced Photon Source \cite{Sharma02}. There oxygen-free copper tubes carried high-purity water for four years at 3.7, 6.8, and 9.8~m/s. The straight sections showed no measurable erosion-corrosion. In the bends it was 0.025~mm at the two higher velocities. The tori are bends, and their maximum velocity $v_{\mathrm{cap}} = 3$~m/s lies below the lowest of these velocities. The straight supply and return bores run at $v_{\mathrm{run}} = 6$~m/s. The jet just past an orifice is faster. It reaches 24 to 26~m/s in the worked examples. The orifices are therefore stainless-steel inserts that extend past the jet. Stainless steels tolerate flow velocities above 20~m/s \cite{WaterUK23,Alleima}.

\emph{Pressure.} The supply pressure, the orifice diameters, and the pump power are outputs of the program. None of them enters the ratings. The pressure drop follows from the friction factor of a smooth pipe \cite{Petukhov70}, which is raised in the tori by the curvature factor of Ref.~\cite{Ito59}. The minor losses of the drilled turns and junctions and the discharge coefficient of the orifices are handbook values of the kind given in Ref.~\cite{Idelchik07}. The released design program (Sec.~\ref{sec:code}) contains these values. Each orifice is sized from the pressure that the branch of its torus needs. The pressure just downstream of each orifice is at least twice the pressure loss of the orifice, as a margin against cavitation. In the three phase shifters of Sec.~\ref{sec:examples} the absolute supply pressure is 0.69 to 0.85 MPa, the absolute return pressure is 0.43 to 0.53 MPa, and the pump power is about 100~W or less.

\subsection{Thermal model and power ratings}\label{sec:chain}

The ferroelectric loss heats the laminate, and the heat flows through the diamond rings and the copper to the coolant. The temperature in turn changes the permittivity and the loss, so the electromagnetic and the thermal equations are solved together. This subsection gives the thermal model and the power ratings that follow from the limit temperature.

\emph{Lumped form.} The FE temperature of resonator $i$ is
\begin{equation}
T_{\mathrm{FE},i} = T_{\mathrm{in}} + \frac{P_{\mathrm{tot}}}{\dot{m}\,c_{p}} + R_{\mathrm{th},i}\,P_{\mathrm{lam},i},
\label{eq:tfe}
\end{equation}
\begin{equation}
\begin{aligned}
\tan\delta_{\mathrm{eff},i} &= \tan\delta\left( T_{\mathrm{FE},i} \right), \\
C_{\mathrm{lam},i} &= C_{\mathrm{lam},i}\left( T_{\mathrm{FE},i},E_{i} \right).
\end{aligned}
\label{eq:tdc}
\end{equation}

Here $P_{\mathrm{tot}}$ is the total absorbed power, $\dot{m}$ is the mass flow of the coolant, $c_{p}$ is its specific heat, $R_{\mathrm{th},i}$ is the thermal resistance from the FE to the coolant, and $E_{i}$ is the bias field. Equation~(\ref{eq:tdc}) evaluates the loss tangent of Sec.~\ref{sec:stationckt} and the laminate capacitance at the FE temperature. At the rating this temperature is the limit temperature, $T = T_{\mathrm{lim}}$. The term $P_{\mathrm{tot}}/(\dot{m}c_{p})$ is the rise of the coolant from inlet to outlet. It is called the outlet rise. The conduction solution below takes the water at every cooled wall at the inlet temperature $T_{\mathrm{in}}$, and the outlet rise is added to every FE temperature. It is that of the combined flow of all tori. Using it for every torus is an approximation. The orifices equalize the flow through the tori, not their heat. A torus beside the hotter laminate therefore warms by more than the outlet rise. The water of each torus also warms along its loop from entry to exit. Equations~(\ref{eq:tfe}) and (\ref{eq:tdc}) close a loop with the electromagnetic equations of Secs.~\ref{sec:station} and \ref{sec:branch}: the loss and the capacitance depend on $T_{\mathrm{FE},i}$, and $T_{\mathrm{FE},i}$ depends on the loss. The equations are iterated to a self-consistent temperature. The ratings replace the last term of Eq.~(\ref{eq:tfe}) by the conduction solution below, in which every copper surface of the resonator is a heat source (Sec.~\ref{sec:absorbed}).

The thermal resistance of Eq.~(\ref{eq:tfe}) has a conduction part and a film part:
\begin{equation}
\begin{aligned}
R_{\mathrm{th},i} &= R_{\mathrm{cond},i} + \frac{1}{h_{\mathrm{film}}\,A_{w,i}}, \\
\dot{m} &= \rho_{w}\,v\,A_{\mathrm{ch}}.
\end{aligned}
\label{eq:rth}
\end{equation}

Here $R_{\mathrm{cond},i}$ is the conduction resistance from the FE to the wetted copper wall, $h_{\mathrm{film}}$ is the film coefficient, $A_{w,i}$ is the wetted area, $\rho_{w}$ is the density of water, $v$ is the coolant velocity and $A_{\mathrm{ch}}$ is the total cross-section of the bores in parallel. At fixed absorbed fractions the outlet rise falls as $1/v$. The film term falls as $v^{-0.8}$, by the correlation of Dittus and Boelter \cite{DittusBoelter30}. This is the ground of the velocity rule of Sec.~\ref{sec:coolant}. More flow cannot remove the conduction part. As $\dot{m} \rightarrow \infty$ both flow terms vanish, and $T_{\mathrm{FE},i} \rightarrow T_{\mathrm{in}} + R_{\mathrm{cond},i}\,P_{\mathrm{lam},i}$.

\emph{Domain.} The peak FE temperature rise of resonator $i$ is found by an axisymmetric conduction solution in $(r, z)$ over a domain that holds both resonators. The domain runs in $r$ from the wall of the return bore, $r = D_{r}/2$, where $D_{r}$ is the diameter of the return bore {[}Eq.~(\ref{eq:dret}){]}, to the line radius $a$. In $z$ it runs from 50~mm beyond the outermost torus of G on the port side to 50~mm beyond the short plate, and it includes the plate out to 8~mm beyond the outer radius $b$ of the line. The short plate has the smallest thickness that keeps a wall $g_{\mathrm{Cu}}$ behind cavity P and behind the tori of P. The outer boundaries are adiabatic. The FE ring and the diamond rings of a wafer are separate parts. Construction leaves no thermal contact across their radial faces, so these faces are adiabatic in the solution.

\emph{Heat sources.} The source groups $q$ are the inner conductor of the cavity, its outer conductor and its end walls, the pocket walls, the recess-well walls, the inner-conductor surface of the line, the electrode faces, the FE and the diamond.

Along $z$ the heat of the inner conductor of the cavity and of the outer conductor is uniform, as the current of the dominant (TEM) radial mode (Sec.~\ref{sec:oddmm}); on the end walls the heat per unit area falls as $1/r^{2}$. The heat per unit area of the pocket walls and of the recess-well walls also falls as $1/r^{2}$.

In the unit-source solution the heat of the FE and of the diamond is uniform over the volume of their rings. For the rating the heat of each cell is scaled to the temperature $T$ of that cell. The heat of an FE cell is multiplied by $\tan\delta(T)/\tan\delta(T_{\mathrm{lim}})$. The heat of a copper cell is multiplied by $\sqrt{\rho_{\mathrm{Cu}}(T)/\rho_{\mathrm{Cu}}(T_{\mathrm{lim}})}$. The heat thus follows the temperature across the thickness and along the radius. On the inner-conductor surface of the line the reference is $\rho_{\mathrm{Cu}}$ at 20.6~\textdegree{}C, the value used in Eq.~(\ref{eq:gammaline}). The field in the FE is kept as computed at $T_{\mathrm{lim}}$, so its change with the local permittivity is not included.

The electrode faces are the spacer faces and the slot faces next to the wafers. Their heat has the radial distribution of Sec.~\ref{sec:spacer}, with $u$ at the same rail permittivity for the whole lap.

One conduction solution holds both resonators. The peak FE temperature of each resonator therefore includes the heat conducted to it from the other, along the inner conductor.

Some surfaces are heated by the current of the line, not by the loop current $I_{c}$ of Eq.~(\ref{eq:armcur}). These surfaces are the recess-well walls, the spacer faces from the radius $r_{x}$, where the current crosses the gap, to the outer rim at $r_{O}$, and the inner-conductor surface of the line. Together these losses are below 2\% of the heat of a resonator in the three phase shifters. All three losses are already in the reflection coefficient $\Gamma$. Those of the recess-well walls and of the spacer faces are in the series element of the resonator (Sec.~\ref{sec:resonance}). That of the inner-conductor surface of the line is in the attenuation $\alpha$ of Eq.~(\ref{eq:gammaline}). The thermal model therefore adds nothing to $\langle\eta_{\mathrm{tot}}\rangle$. In the conduction solution the recess-well walls and the inner-conductor surface of the line are separate heat sources. The heat of the spacer faces is part of the electrode group.

The inner-conductor surface of the line that is charged to resonator $i$ runs on both sides of its slot. It extends to the midpoint between the slots, and to the port-side end of the domain for G or to the short plate for P. Its heat is uniform along $z$. Per unit length it is $\alpha Z_{0}|I_{s,i}|^{2}\,b/(a+b)$, where $b/(a+b)$ is the share of the copper loss of the line that falls on its inner conductor. Resonator P also takes the loss of the shorted section and of the short plate. These heats are at most 0.7\% of the heat of a resonator at 400~MHz and 1.1\% at 1.3~GHz.

\emph{Cooled surfaces.} Heat leaves through the walls of the bore tori, the return bore and the supply bores (Sec.~\ref{sec:coolant}). Heat passes from each wall to the water through the boundary layer of the flow. This layer is called the film. The film coefficient $h_{\mathrm{film}}$ is the heat flux per unit wall area and per kelvin between the wall and the water. It is taken from the correlation of Dittus and Boelter \cite{DittusBoelter30} at the water velocity of each wall. Curvature raises the average film coefficient, so the straight-tube value is conservative. The wall of the return bore is the inner boundary of the domain. The supply bores lie inside the domain on a circle of radius $r_{s}$, each of diameter $D_{s}$ {[}Eq.~(\ref{eq:dret}){]}. They are not axisymmetric. In the solution they are replaced by their average over the azimuth, an annulus from $r_{s} - D_{s}/2$ to $r_{s} + D_{s}/2$. In the annulus the copper conductivity is scaled by the fraction of the circumference that is copper. Each cell of the annulus takes the film conductance of those parts of the walls of the supply bores that lie within the radial band of the cell. The total wetted area and the mean radial conductance are thus exact. The azimuthal average discards a ripple of the temperature around the azimuth. The ripple depends on the order of the supply bores around the axis. Here the bores of successive tori lie on opposite sides of the axis. The ripple at the FE rings is then at most about 0.08~K in the three phase shifters, and it lowers the power rating by at most 0.2\%. With the bores in turn around the axis it would reach about 0.4~K and 1\%. The feed layout of Sec.~\ref{sec:coolant} sets the number of supply bores and the flow in the return bore at each axial position.

\emph{Unit-source fields.} Each group is solved alone with a source of 1~W. The conductivities, the contact resistance and the film coefficients are taken independent of temperature. The conduction problem is therefore linear. The temperature field at any power is the unit-source field multiplied by the power. This gives $\theta_{q,i'}(r,z)$, the temperature rise at $(r,z)$ above the inlet water temperature per watt dissipated in group $q$ of resonator $i'$ (K/W). The warming of the water is the outlet rise of Eq.~(\ref{eq:tfe}), added separately. By superposition, at the forward power $P_{f}$ the FE of resonator $i$ rises by $P_{f}\sum_{i',q}\eta_{q,i'}\,\theta_{q,i'}(r,z)$ above the inlet water. The sum runs over both resonators, $i'$ = G and P. The peak FE temperature rise is the largest value of this sum over the cells of the mesh that lie in the FE rings of resonator $i$. These cells are called the FE cells. The cell where the largest value occurs is called the peak cell. The copper heat adds to the peak FE temperature rise; Sec.~\ref{sec:ratings3} gives its share in the worked examples.

\emph{Power ratings.} In operation the phase follows a demand that cannot be predicted. The power rating therefore assumes that every phase is visited equally, in any order, over a time short compared with the thermal time constants of the resonators. Phase rotation is the repeated traversal of the lap at a constant rate of phase advance. It is one state that meets this assumption, and its rating is taken to hold for every operation that meets it. Dwell is the holding of one delivered phase until thermal steady state, at a command that delivers it.

A lap that is short compared with the thermal time constants heats with the phase-weighted means of Eq.~(\ref{eq:mean}). With $T_{\mathrm{FE},i} = T_{\mathrm{lim}}$ and the absorbed fractions inserted, the power rating under rotation is
\begin{equation}
\begin{aligned}
P_{\mathrm{rot},i} &= \frac{T_{\mathrm{lim}} - T_{\mathrm{in}}}{\langle\eta_{\mathrm{tot}}\rangle/\left( \dot{m}c_{p} \right) + \max_{\mathrm{FE},i}\sum_{i',q}\langle\eta_{q,i'}\rangle\,\theta_{q,i'}}, \\
P_{\mathrm{rot}} &= \min_{i}P_{\mathrm{rot},i}.
\end{aligned}
\label{eq:prot}
\end{equation}

Here $\max_{\mathrm{FE},i}$ marks the largest value of the sum $\sum_{i',q}\langle\eta_{q,i'}\rangle\,\theta_{q,i'}$ over the FE cells of resonator $i$. This value is the peak FE temperature rise per watt of forward power, with the phase-weighted means of the absorbed fractions as weights. The quantity $\dot{m}c_{p}$ is the heat-capacity rate of the coolant. $P_{\mathrm{rot}}$ is the forward power at which the higher peak FE temperature reaches $T_{\mathrm{lim}}$ under rotation.

The power rating in dwell follows from the dwell commands. A phase can be held at any command that delivers it, not only at its point on the lap. The dwell command of a phase is the command that delivers it at the highest forward power at which the dwell is stable. A dwell is stable when both peak FE temperatures are at or below $T_{\mathrm{lim}}$ and both permittivities of the command are within reach of the bias, each evaluated with the heat of that command itself. A permittivity is within reach when the bias can produce it at the actual temperature of the FE. The test uses the effective permittivity of the laminate at its temperature field (Sec.~\ref{sec:authority}). The rails are defined at $T_{\mathrm{lim}}$. A resonator that absorbs little power in a dwell is cooler than $T_{\mathrm{lim}}$, and its permittivity at zero bias is higher than the high rail. A dwell command may therefore place that resonator above the high rail, with a light bias. With $P(\varphi)$ the power of the dwell command of phase $\varphi$, the power rating in dwell is
\begin{equation}
P_{\mathrm{dwell}} = \min_{\varphi}P(\varphi).
\label{eq:pdwell}
\end{equation}

This minimum occurs at one phase. The program finds the dwell commands on a grid of commands. The grid covers the tuning window in both permittivities. It continues above the high rail up to the permittivity of the FE at zero bias and at the inlet temperature. The phases delivered by the grid commands are grouped in narrow bins. In each bin $P(\varphi)$ is the highest stable power among its commands. A narrower bin can only lower $P(\varphi)$, so the bin width is kept small. The grid has 121 points across the tuning window in each permittivity, and the bins are 2.5\textdegree{} wide. At a command the limit temperature is reached at the power of Eq.~(\ref{eq:prot}), with the absorbed fractions taken at that command in place of their phase-weighted means. Where the command lies above the high rail, the reachable range bounds $P(\varphi)$ from above. A command near the low rail is usable only where its own heat warms the FE enough for the bias to reach it. The power rating under rotation and the dwell commands use the same unit-source fields $\theta_{q,i'}$. They differ only in the weights. For rotation the weights are the phase-weighted means of the absorbed fractions. For a dwell they are the absorbed fractions at the dwell command. Dwell is understood as holding the delivered phase. A feedback loop on the measured phase (Sec.~\ref{sec:bias}) holds it while the temperatures settle, as long as the permittivities it needs stay within reach of the bias.

\emph{Rating convention.} The loss tangent and the capacitance depend on $T_{\mathrm{FE},i}$ {[}Eq.~(\ref{eq:tdc}){]}, so Eqs.~(\ref{eq:prot}) and (\ref{eq:pdwell}) are implicit. The electromagnetic solution is taken at $T_{\mathrm{lim}}$, so the rails, the field in the FE, and the absorbed fractions are those of $T_{\mathrm{lim}}$. The heat of each cell then follows its own temperature, as described under the heat sources above. The power is iterated until the peak FE temperature of the rated resonator reaches $T_{\mathrm{lim}}$. At that power only the peak cell of the FE is at $T_{\mathrm{lim}}$, and the FE is cooler elsewhere. There its loss tangent is higher (Appendix A). With every property held at $T_{\mathrm{lim}}$ instead, the ratings of the phase shifters of Sec.~\ref{sec:examples} would be 2 to 3\% higher. The ratings are quoted at a thermal mesh of 0.0125~mm at the laminates with the bore walls resolved on the true circles. Each rating is repeated at 0.00625~mm, and the change is quoted as its mesh uncertainty (Sec.~\ref{sec:ratings3}). The searches of the design procedure (Sec.~\ref{sec:steps}) run at a thermal mesh of 0.05~mm. Every boundary between two rings of the laminate lies on a cell edge at every mesh.

\emph{Runaway.} The steady state at a held command is free of thermal runaway when the loop gain $G_{\mathrm{loop},i} = R_{\mathrm{th},i}\,dP_{\mathrm{lam},i}/dT_{\mathrm{FE},i}$ is below 1. The FE contribution is $G_{\mathrm{loop},\mathrm{FE},i} = P_{\mathrm{FE},i}\,\theta_{\mathrm{FE},i}\,d\ln\tan\delta/dT$. The copper contribution is $\sum_{q \in \mathrm{Cu}}P_{q,i}\,\theta_{q,i}\,d\ln R_{s}/dT$. Here $\theta_{\mathrm{FE},i}$ and $\theta_{q,i}$ are the values of $\theta_{\mathrm{FE},i}(r,z)$ and $\theta_{q,i}(r,z)$ at the peak cell of resonator $i$. The heats of the FE and of copper group $q$ of resonator $i$ are $P_{\mathrm{FE},i}$ and $P_{q,i}$. Below 50~\textdegree{}C the loss tangent of BST-Mg falls with temperature (Appendix A), so that $G_{\mathrm{loop},\mathrm{FE},i} < 0$ and the FE path is stabilizing. The copper path is destabilizing. The surface resistance $R_{s}$ of the copper rises by $d\ln R_{s}/dT = \alpha_{\mathrm{Cu}}/2 \approx 0.2$\%/K, where $\alpha_{\mathrm{Cu}}$ is the temperature coefficient of the copper resistivity. At the ratings of the three phase shifters the FE contribution lies between $-0.19$ and $-0.25$, and the copper contribution is at most $+0.01$. The loop gain is therefore negative. The solution of Eq.~(\ref{eq:prot}) is meaningful only where $G_{\mathrm{loop},i} < 1$.

\subsection{Reachable range of the bias}\label{sec:authority}

This subsection checks that the bias can reach every command of the lap when the temperature of the FE is not uniform.

The rails move with temperature. The lap is defined at the limit temperature $T_{\mathrm{lim}}$ of the FE, with the low rail placed slightly above the full-bias permittivity at $T_{\mathrm{lim}}$, as described below. At the actual FE temperature $T$ the bias reaches only the permittivities between the full-bias value $\varepsilon(T, E_{\mathrm{max}})$ and the zero-bias value $\varepsilon(T, 0)$. This interval is called the reachable range of the bias.

The measure of the reachable range needs the temperature field. The bias field is taken uniform through each wafer, $E = V_{b}/t_{\mathrm{layer}}$, with $V_{b}$ the bias voltage across a wafer and $t_{\mathrm{layer}}$ the wafer thickness: every cell of the FE sees the same field. Under DC the displacement is continuous through the thickness. Where the temperature varies through the wafer, the permittivity varies with it, and the actual field varies inversely with the local permittivity. This variation is neglected. The temperature of the FE is not uniform. The permittivity that the resonator presents to the RF field is therefore an effective value. The FE ring of a wafer is a parallel set of radial columns. Each column is a series stack through the wafer thickness. The $N_{w}$ wafers are in series. With $T(r,z)$ from the conduction solution,
\begin{equation}
\begin{aligned}
\varepsilon_{\mathrm{eff}}(E) &= \frac{N_{w}}{\sum_{n}1/\varepsilon_{n}(E)}, \\
\varepsilon_{n}(E) &= \frac{\sum_{r}A_{r}\,\varepsilon_{\mathrm{col}}(r,E)}{\sum_{r}A_{r}}, \\
\varepsilon_{\mathrm{col}}(r,E) &= t_{\mathrm{layer}}\left[ \int\frac{dz}{\varepsilon\left( T(r,z),E \right)} \right]^{-1}.
\end{aligned}
\label{eq:epseff}
\end{equation}

Here $\varepsilon_{n}$ is the effective permittivity of wafer $n$, $\varepsilon_{\mathrm{col}}$ that of the column at radius $r$ and $A_{r}$ the face area of the column. With the temperature profile of the laminate, the reachable range is the interval between $\varepsilon_{\mathrm{eff}}\left( E_{\mathrm{max}} \right)$ and $\varepsilon_{\mathrm{eff}}(0)$, and a commanded permittivity $\varepsilon_{i}$ is within the reachable range when $\varepsilon_{\mathrm{eff}}( E_{\mathrm{max}} ) \leq \varepsilon_{i} \leq \varepsilon_{\mathrm{eff}}(0)$. The reachable range can fail on two sides. On the hot side the FE is so warm that even zero bias gives less than the command. On the cold side the FE is so cool that even $E_{\mathrm{max}}$ leaves more than the command.

Two consequences follow. First, the high rail $\varepsilon(T_{\mathrm{lim}},0)$ is within the reachable range as long as no FE cell exceeds $T_{\mathrm{lim}}$. The reason is that $\varepsilon_{\mathrm{eff}}(0)$ is a mean of column values. While every cell is cooler than $T_{\mathrm{lim}}$, all these values exceed $\varepsilon(T_{\mathrm{lim}},0)$. When the peak cell reaches $T_{\mathrm{lim}}$, its own zero-bias permittivity equals the high rail, and that of every other cell is higher. The limit on the peak FE temperature therefore keeps the high rail within reach. Second, a low rail $\varepsilon(T_{\mathrm{lim}},E_{\mathrm{max}})$ would be within the reachable range only if the whole FE were at $T_{\mathrm{lim}}$. At any power at or below the rating the FE mean is below $T_{\mathrm{lim}}$, and such a rail would be out of reach. The bias could then not bring the resonator to the low-rail edge of the lap. The procedure therefore does not place the low rail at $\varepsilon\left( T_{\mathrm{lim}},E_{\mathrm{max}} \right)$. It places the low rail at $\varepsilon_{\mathrm{lo}} = \varepsilon\left( T_{\mathrm{lim}} - \Delta T_{r},E_{\mathrm{max}} \right)$, and resonator P is sized to resonate at the operating frequency $f_{0}$ there. This is the full-bias permittivity of an FE that is cooler than $T_{\mathrm{lim}}$ by the interval $\Delta T_{r}$. This interval is called the rail margin. The tuning window is therefore narrower than the range that the bias offers at $T_{\mathrm{lim}}$. A larger rail margin raises the low rail, which the bias then reaches more easily, and it narrows the tuning window further.

The rail margin follows from a rule. It is a fixed fraction of the rise of the limit temperature above the inlet temperature $T_{\mathrm{in}}$ of the coolant, $\Delta T_{r} = k_{\mathrm{rail}}\left( T_{\mathrm{lim}} - T_{\mathrm{in}} \right)$. The fraction $k_{\mathrm{rail}}$ is a parameter of the procedure. Its default value is 0.20. When the design is complete, one check is made. For each resonator, Eq.~(\ref{eq:epseff}) gives the lowest permittivity that the bias reaches under rotation at $P_{\mathrm{rot}}$. If the higher of the two values does not exceed the low rail, the bias reaches the low rail. Otherwise the check reports the value of $k_{\mathrm{rail}}$ that is needed, and the design is made again with that value.

The rule gives a rail margin of 5.2~K for all three worked examples. With a margin of 4.0 to 4.2~K, the bias would just reach the low rail. The margin of 5.2~K is therefore sufficient. With it, the bias reaches $\varepsilon_{\mathrm{lo}}$ with 1.0 to 1.2~K of FE temperature to spare under rotation at $P_{\mathrm{rot}}$. The dwell commands are within reach by their definition (Sec.~\ref{sec:chain}). At lower power the FE is cooler, and the reachable range moves to higher permittivity. Section~\ref{sec:below} gives the inlet temperature that keeps $\varepsilon_{\mathrm{lo}}$ within it at each power.

\subsection{Dependence on the inlet temperature}\label{sec:tin}

The power ratings depend on the coolant inlet temperature in more ways than through the temperature difference to the limit. This subsection lists the further effects, which enter through the water and the copper.

Equations~(\ref{eq:prot}) and (\ref{eq:pdwell}) show $T_{\mathrm{in}}$ only through the difference $T_{\mathrm{lim}} - T_{\mathrm{in}}$. At the limit the peak cell of the FE is at $T_{\mathrm{lim}}$. The other cells lie between $T_{\mathrm{in}}$ and $T_{\mathrm{lim}}$, so their loss tangent depends on $T_{\mathrm{in}}$. The inlet temperature also enters nonlinearly through the coolant and the copper.

\begin{itemize}\setlength{\itemsep}{0pt}
\item
  \emph{Film.} The viscosity of water falls with temperature, so $h_{\mathrm{film}}$ rises with the bulk coolant temperature $T_{b} = T_{\mathrm{in}} + P_{\mathrm{tot}}/\left( \dot{m}c_{p} \right)$. At $v = 3$~m/s and $D_{B} = 4$~mm, $h_{\mathrm{film}} = 12.9$, 14.5, and 16.7~kW/(m$^{2}$ K) at 14, 25, and 40~\textdegree{}C. So $R_{\mathrm{th},i}$ depends on $T_{\mathrm{in}}$ and on the power.
\item
  \emph{Copper.} The resistivity $\rho_{\mathrm{Cu}}$ rises with temperature. From 14 to 40~\textdegree{}C the surface resistance $R_{s}$ grows by 5.1\%. In the thermal model the heat of each copper cell is scaled to the temperature of that cell (Sec.~\ref{sec:chain}). The copper walls are near the coolant temperature, so their heat depends on $T_{\mathrm{in}}$. The electromagnetic solution does not depend on $T_{\mathrm{in}}$. It takes the copper of the resonators at $T_{\mathrm{lim}}$ (Sec.~\ref{sec:stationckt}) and the line at the fixed conductivity of Eq.~(\ref{eq:gammaline}). Taking all copper of the resonators at $T_{\mathrm{lim}}$ covers the copper of the laminate, which runs hotter than the walls.
\item
  \emph{Velocity limits.} Both velocities rest on cold-water experience \cite{Sharma02} and would need review for a warm outlet.
\end{itemize}

The power ratings of Eqs.~(\ref{eq:prot}) and (\ref{eq:pdwell}) are therefore not exactly proportional to $T_{\mathrm{lim}} - T_{\mathrm{in}}$.

The ratings of Sec.~\ref{sec:chain} take $\tan\delta$ and $\rho_{\mathrm{Cu}}$ at the temperature of each cell, inside the iteration on the power. The film coefficient and the other water properties are taken at $T_{\mathrm{in}}$. Since $h_{\mathrm{film}}$ rises with the bulk temperature, this choice slightly understates the cooling.

\section{Determination of the design variables}\label{sec:determination}

This section determines the six design variables of Sec.~\ref{sec:variables} using the equations of Secs.~\ref{sec:station} to \ref{sec:thermal}. The line radius $a$ is an input. The variables are determined in a fixed order. Each one follows from the inputs, the designer's choices, and the variables determined before it.

The procedure has four steps.

Step 1 compares candidate pairs of the limit temperature $T_{\mathrm{lim}}$ and the number of wafers $N_{w}$. The designer chooses the pair.

Steps 2 and 3 are carried out for a series of values of the capacitance $C_{0,\mathrm{G}}$ of resonator G. It is raised in steps of 7\%, and each of its values is called a level.

Step 2 determines the slot separation $d$, the radii $r_{\mathrm{in},\mathrm{G}}$ and $r_{\mathrm{in},\mathrm{P}}$, and the two cavity lengths. It does so for a given level and a given capacitance ratio $\chi = C_{0,\mathrm{P}}/C_{0,\mathrm{G}}$.

Step 3 determines the ratio $\chi$ at each level. It repeats step 2 for a series of trial values of $\chi$, and takes the value at which the power rating under rotation is greatest.

In step 4 the designer chooses the level. This gives the capacitance $C_{0,\mathrm{G}}$, and with it all the other design variables.

Step 1 uses the lowest-order circuit of the resonators (Sec.~\ref{sec:stationckt}), so that many pairs of $T_{\mathrm{lim}}$ and $N_{w}$ can be compared at little cost. The capacitances found in it are not final. Steps 2 to 4 use the detailed resonator model, for the chosen pair only.

A final check reports whether the bias reaches the low rail at the power rating under rotation (Sec.~\ref{sec:authority}). Section~\ref{sec:ex400} shows the procedure at work for the 400~MHz phase shifter.

\subsection{Constraints}\label{sec:constraints}

The design variables satisfy
\begin{equation}
\begin{aligned}
|W| &= 1, \\
T_{\mathrm{FE},i} &\leq T_{\mathrm{lim}}, \\
t_{\mathrm{septum}} &\geq t_{\mathrm{septum},\mathrm{min}}, \\
l_{\mathrm{cav},i} &\geq w_{\mathrm{slot},i},
\end{aligned}
\label{eq:constraints1}
\end{equation}
\begin{equation}
\begin{aligned}
r_{\mathrm{in},i} &\geq r_{s} + \frac{D_{s}}{2} + g_{\mathrm{Cu}}, \\
w_{\mathrm{FE},i} &\geq w_{\mathrm{min}}, \\
t_{\mathrm{spc},i} &\geq t_{\mathrm{spc},\mathrm{min}}, \\
\frac{3}{2}\, w_{\mathrm{FE},i} &\leq \frac{D_{B}}{2} + g_{\mathrm{Cu}}.
\end{aligned}
\label{eq:constraints2}
\end{equation}

Here $T_{\mathrm{FE},i}$ is the peak FE temperature in resonator $i$, and $t_{\mathrm{spc},i}$ the spacer thickness of resonator $i$. The septum keeps a separation of at least $g_{\mathrm{ww}}$ between the outermost tori of the two resonators and at least the wall $g_{\mathrm{Cu}}$ between the two cavities: $t_{\mathrm{septum},\mathrm{min}} = \max( g_{\mathrm{Cu}},\ z_{o,\mathrm{G}} + z_{o,\mathrm{P}} + D_{B} + g_{\mathrm{ww}} - ( l_{\mathrm{cav},\mathrm{G}} + l_{\mathrm{cav},\mathrm{P}} )/2 )$, with $D_{B}$ the bore diameter and $z_{o,i}$ the axial distance of the outermost torus of resonator $i$ from its slot center. The lower bound on the radius $r_{\mathrm{in},i}$ of the inner conductor of the cavity keeps a wall between the cavity and the coolant feed, the supply bores of diameter $D_{s}$ at the radius $r_{s}$ around the axial return bore (Sec.~\ref{sec:coolant}). The last condition is the radial fit of the laminate. The diamond rings have the radial width of the FE ring, so the ring set spans $3w_{\mathrm{FE},i}$, centered on the radius $r_{c}$. By Eq.~(\ref{eq:radialrules}) the radial room on either side of $r_{c}$, down to $r_{\mathrm{oc}}$ and up to $a$, is $D_{B}/2 + g_{\mathrm{Cu}}$.

The radial fit is a rule of this construction and not a physical limit. The laminate and the tori of a resonator could be placed deeper below the radius $a$, with a smaller radius $r_{\mathrm{oc}}$, and the rings could then be wider. Wider rings are nevertheless of limited use. The heat leaves the FE ring through areas that grow with its width, but the resistance of the copper between the laminate and the coolant hardly depends on the width. The temperature rise per watt of heat therefore falls with the width only down to a constant value. The heat itself grows. To lowest order in the losses, the heat in the FE of resonator $i$ per watt of forward power is $2\varepsilon_{i}\tan\delta\,|\partial\varphi/\partial\varepsilon_{i}|$, with $\varphi$ the phase of the reflection coefficient. This follows from Eq.~(\ref{eq:etapoint}) and the reactive form of $z_{i}$ in Sec.~\ref{sec:halfwave}. A larger capacitance turns the same phase within a narrower range of $\varepsilon_{i}$, so $|\partial\varphi/\partial\varepsilon_{i}|$ and the heat are larger. For wide rings the phase-weighted mean of this heat grows in proportion to the width. The power rating of a resonator under rotation is therefore greatest at a finite width of its rings. In the three phase shifters of Sec.~\ref{sec:examples} the FE rings of P are 0.8, 1.3, and 2.0~mm wide, and the radial fit allows 2.7~mm.

\subsection{The balance condition}\label{sec:balance}

The two resonators have different laminates. This subsection defines the condition that relates their capacitances.

The two laminates have the same number of wafers $N_{w}$, the same wafer thickness $t_{\mathrm{layer}}$, and the same arrangement of rings. They differ in the radial width $w_{\mathrm{FE},i}$ of the FE ring, and therefore in the geometric capacitances $C_{0,\mathrm{G}}$ and $C_{0,\mathrm{P}}$ {[}Eq.~(\ref{eq:clam}){]}. The capacitance ratio is $\chi = C_{0,\mathrm{P}}/C_{0,\mathrm{G}}$.

Each resonator has its own power rating under rotation {[}Eq.~(\ref{eq:prot}){]}. The rating $P_{\mathrm{rot},\mathrm{G}}$ is the forward power of the phase shifter at which the hottest point of the FE of resonator G reaches $T_{\mathrm{lim}}$. The rating $P_{\mathrm{rot},\mathrm{P}}$ is the forward power of the phase shifter at which the hottest point of the FE of resonator P reaches $T_{\mathrm{lim}}$. Both represent the same quantity, the forward power at the input plane. They are not the powers absorbed in the two resonators.

The two resonators absorb different powers and are cooled through different laminates. Their ratings are therefore different in general. As the forward power is raised, the resonator with the lower rating reaches $T_{\mathrm{lim}}$ first, while the other is still cooler. The power rating under rotation of the phase shifter, $P_{\mathrm{rot}}$, is the lower of the two.

The ratio $\chi$ changes both ratings. It sets the width of the FE ring of P, and with it the power that each resonator absorbs. At some values of $\chi$ the two ratings can be equal, $P_{\mathrm{rot},\mathrm{G}} = P_{\mathrm{rot},\mathrm{P}}$. The hottest points of both laminates then reach $T_{\mathrm{lim}}$ at the same forward power, although the laminates are different. This condition is called the balance.

\subsection{Choice of the limit temperature $T_{\mathrm{lim}}$}\label{sec:tlim}

For the BST-Mg of this paper a low $T_{\mathrm{lim}}$ gives a low insertion loss (Sec.~\ref{sec:halfwave}). But a low $T_{\mathrm{lim}}$ limits the power that can be applied before $T_{\mathrm{lim}}$ is reached, and higher power ratings need a higher $T_{\mathrm{lim}}$.

The power that brings the FE to $T_{\mathrm{lim}}$ grows about as $\left( T_{\mathrm{lim}} - T_{\mathrm{in}} \right)/\langle\eta_{\mathrm{tot}}\rangle$, with $T_{\mathrm{in}}$ the inlet temperature of the coolant. For the BST-Mg of Appendix A this quantity rises with $T_{\mathrm{lim}}$ up to 50~\textdegree{}C, where the loss data end (Sec.~\ref{sec:specs}). The power rating therefore has no maximum in this range. The designer weighs the gain in power against the added insertion loss. Section~\ref{sec:ex400} shows this for the 400~MHz example. At fixed design variables Eqs.~(\ref{eq:prot}) and (\ref{eq:pdwell}) link $T_{\mathrm{lim}}$ and the power, so that choosing one fixes the other.

\subsection{The procedure in order}\label{sec:steps}

This subsection gives the procedure step by step.

\emph{Before the steps.} The line radius $a$ is an input. The rules of Secs.~\ref{sec:bridge} and \ref{sec:coolant} give the coolant heat-capacity rate $\dot{m}c_{p}$, the bore diameters $D_{r}$ and $D_{s}$, the lower bound on $r_{\mathrm{in},i}$, and the smallest line radius that the coolant channels and the minimum cavity gap $g_{\mathrm{cav}}$ allow. The outer radius $b$ follows from the TE$_{11}$ margin $m_{11}$ (Sec.~\ref{sec:variables}). It is the largest outer radius at which the TE$_{11}$ cutoff of the line lies at $m_{11}$ times the operating frequency $f_{0}$. The cutoff is taken from the exact root of the cutoff condition for the ratio $b/a$ \cite{Marcuvitz51}. The characteristic impedance $Z_{0}$ follows from Eq.~(\ref{eq:z0}). When $Z_{0}$ is the input in place of the margin, $b$ follows from Eq.~(\ref{eq:z0}). The radii $r_{c}$ and $r_{\mathrm{oc}}$ follow from $a$ {[}Eq.~(\ref{eq:radialrules}){]}.

\emph{Length to the short.} The length $l_{\mathrm{short}}$ is set by the rule $l_{\mathrm{short}} = w_{\mathrm{slot},\mathrm{P}}/2 + g_{\mathrm{Cu}}$ in all steps. The first term is half the slot width, from the center of the slot of P to its edge. The second term is the clearance between that edge and the face of the short plate. The clearance is given the value $g_{\mathrm{Cu}}$ of the minimum copper wall. It is the smallest clearance at which the near-field capacitance was compared with finite-difference calculations (Sec.~\ref{sec:resonance}). If the construction calls for another clearance, the phase shifter is designed again with that value.

This is the smallest length that the construction allows. The reason for the rule is found in the half-wave special case of Sec.~\ref{sec:halfwave}. There $l_{\mathrm{short}}$ is zero or a multiple of half the wavelength, and the short plate adds no reactance in series with resonator P. The length cannot be zero, because half the slot width and the clearance must fit between the center of the slot and the plate. The rule gives the possible length closest to zero. Section~\ref{sec:discussion} gives the effect of a greater length.

\emph{Step 1: limit temperature and number of wafers.} This step determines the limit temperature $T_{\mathrm{lim}}$ and the number of wafers $N_{w}$. The designer gives a list of candidate values of each. For each candidate pair the program designs a phase shifter at every level of $C_{0,\mathrm{G}}$. The designer chooses the pair from the results.

The designs of step 1 serve for this comparison. They are made in a simplified form, so that many pairs can be compared at little cost. Steps 2 and 3 make the design again for the chosen pair, with the detailed resonator model.

The rails and the tuning ratio of a candidate pair follow from its limit temperature. The high rail is $\varepsilon_{\mathrm{hi}} = \varepsilon\left( T_{\mathrm{lim}},0 \right)$. The low rail is $\varepsilon_{\mathrm{lo}} = \varepsilon\left( T_{\mathrm{lim}} - \Delta T_{r},E_{\mathrm{max}} \right)$, with the rail margin $\Delta T_{r}$ of Sec.~\ref{sec:authority}. The tuning ratio $n_{\varepsilon}$ is the ratio of the high rail to the low rail {[}Eq.~(\ref{eq:xc}){]}.

The lowest level is $C_{0,\mathrm{G},\mathrm{min}} = w_{\mathrm{min}}\,\varepsilon_{0}\,2\pi r_{c}/( N_{w}t_{\mathrm{layer}} )$, at which the FE ring of G is $w_{\mathrm{min}}$ wide. Each further level is 7\% higher. The series ends when $P_{\mathrm{rot}}$ and $P_{\mathrm{rot}}/\mathrm{IL}_{\mathrm{a}}$ have both passed their maxima, or when no device can be computed.

The simplified design differs from steps 2 and 3 as follows. The resonator model is the lowest-order circuit (Secs.~\ref{sec:cavity} to \ref{sec:qcu}), without the near-field capacitance and the capacitance offset of Sec.~\ref{sec:resonance}. The radii $r_{\mathrm{in},i}$ are not searched. Each is at the maximum of the copper quality factor $Q_{\mathrm{cu},i}$, or, when the cavity is the slot itself, at the radius at which the cavity is as long as the slot. The slot separation $d$ is the one of least phase-averaged loss at these radii. It is searched over the whole range of $d$ near $\lambda/2$ in which $|W| = 1$ (Sec.~\ref{sec:phase}).

The rest is as in steps 2 and 3. The widths of the two FE rings follow from Eq.~(\ref{eq:clam}), and the two spacer thicknesses from the rule of Sec.~\ref{sec:geometry4}. The power ratings follow from the thermal model of Sec.~\ref{sec:chain}.

At each level the ratio $\chi$ is set at a maximum of $P_{\mathrm{rot}}$. This is normally the balance (Sec.~\ref{sec:balance}). The ratio is searched over the whole range that the laminate of P allows. This range runs from the ratio at which the FE ring of P is $w_{\mathrm{min}}$ wide to the ratio at which the ring set of P fills the radial room of Eq.~(\ref{eq:constraints2}). There can be more than one maximum in this range. A maximum need not be a balance. It can also be a value of $\chi$ at which the lower of the two ratings has its own maximum, or an end of the range. The scan finds all the maxima, and shows the one at which $P_{\mathrm{rot}}/\mathrm{IL}_{\mathrm{a}}$ is greatest. No level is excluded in step 1.

For each pair the scan shows $P_{\mathrm{rot}}$ and the phase-averaged insertion loss $\mathrm{IL}_{\mathrm{a}}$ at the best-ratio level. This is the level at which the ratio $P_{\mathrm{rot}}/\mathrm{IL}_{\mathrm{a}}$ is greatest. Near this level a small gain in power costs an equal percentage of loss. It is therefore a neutral basis for the comparison. The designer chooses the pair from these values. Where the best-ratio level of a pair is the first level, a narrower ring might give a better ratio. The scan reports this, and the designer may lower $w_{\mathrm{min}}$.

\emph{Step 2: slot separation and resonator radii.} This step determines $d$, $r_{\mathrm{in},\mathrm{G}}$, $r_{\mathrm{in},\mathrm{P}}$ and the two cavity lengths, for a trial pair of capacitances $C_{0,\mathrm{G}}$ and $C_{0,\mathrm{P}}$. It uses the detailed resonator model (Secs.~\ref{sec:pi} to \ref{sec:resonance}).

The length $l_{\mathrm{short}}$ follows from the slot width of resonator P. The slot separation $d$ and the radii $r_{\mathrm{in},\mathrm{G}}$ and $r_{\mathrm{in},\mathrm{P}}$ are the values at which the mean absorbed fraction $\langle\eta_{\mathrm{tot}}\rangle$ of Eq.~(\ref{eq:mean}) is smallest:
\begin{equation}
\begin{aligned}
\min_{d,\,r_{\mathrm{in},\mathrm{G}},\,r_{\mathrm{in},\mathrm{P}}}\langle\eta_{\mathrm{tot}}\rangle\quad\text{subject to}\quad|W| &= 1, \\
l_{\mathrm{cav},i} &\geq w_{\mathrm{slot},i}.
\end{aligned}
\label{eq:step4}
\end{equation}

The phase shifter is assembled by Eq.~(\ref{eq:assembly}). At each trial point, the cavity length $l_{\mathrm{cav},i}$ follows from the resonance condition of Eq.~(\ref{eq:resphys}), with the near-field capacitance in P and the capacitance offset (Sec.~\ref{sec:resonance}). Each radius is searched from its lower bound up to $r_{\mathrm{oc}} - g_{\mathrm{cav}}$ {[}Eq.~(\ref{eq:radialrules}), Sec.~\ref{sec:qcu}{]}. The lower bound is the larger of the bound of Eq.~(\ref{eq:constraints2}) and the radius at which the cavity is as long as the slot (Sec.~\ref{sec:bridge}). When that radius lies above $r_{\mathrm{oc}} - g_{\mathrm{cav}}$, no cavity with a gap of at least $g_{\mathrm{cav}}$ is longer than the slot. The cavity is then the slot itself, and $r_{\mathrm{in},i}$ is that radius. The search for $d$ starts from $\lambda/2$, or from the value found at a neighboring trial point. The septum condition of Eq.~(\ref{eq:constraints1}) is checked at the result.

\emph{Step 3: capacitance ratio.} This step determines the capacitance ratio $\chi$ at a level of $C_{0,\mathrm{G}}$. It uses the detailed resonator model, as step 2 does.

At each trial value of $\chi$ the capacitance of P is $C_{0,\mathrm{P}} = \chi\,C_{0,\mathrm{G}}$. The width of the FE ring of P follows from Eq.~(\ref{eq:clam}), and its spacer thickness from the rule of Sec.~\ref{sec:geometry4}. The dimensions that step 2 gives depend on the capacitances, and the power ratings depend strongly on these dimensions, on the slot separation $d$ in particular. Step 2 is therefore carried out again at each trial value. The thermal model of Sec.~\ref{sec:chain} then gives the power ratings of the two resonators under rotation, $P_{\mathrm{rot},\mathrm{G}}$ and $P_{\mathrm{rot},\mathrm{P}}$ {[}Eq.~(\ref{eq:prot}){]}. The power rating $P_{\mathrm{rot}}$ of the phase shifter is the lower of the two. The ratio $\chi$ is the trial value at which $P_{\mathrm{rot}}$ is greatest.

Where one of these ratings rises with $\chi$ and the other falls, $P_{\mathrm{rot}}$ is greatest at their crossing, which is the balance. The search for $\chi$ ends when the two ratings differ by no more than 0.25\%. In the three phase shifters of Sec.~\ref{sec:examples} they differ by 0.02\% or less in the final design. Where both rise through a crossing, or both fall, $P_{\mathrm{rot}}$ has no maximum there. Such a crossing is passed over. The greatest $P_{\mathrm{rot}}$ then lies elsewhere in the range of $\chi$, and the remaining imbalance of the two ratings is reported. The two ratings can be equal at more than one value of $\chi$. Each such value is called a root of the balance. Step 3 keeps every root at which $P_{\mathrm{rot}}$ has a maximum. A maximum that is not a balance is looked for only where no balance has one, or next to a crossing that was passed over. Step 3 can therefore lead to another maximum than the one that step 1 shows.

The ratio $\chi$ has a lower and an upper limit, the same as in step 1. If $P_{\mathrm{rot}}$ still rises where $\chi$ reaches one of these limits, the greatest $P_{\mathrm{rot}}$ lies at the limit, and $\chi$ is set there. It can also happen that the power ratings of the two resonators under rotation are equal only at a value of $\chi$ below the lower limit. The FE ring of P would then be narrower than $w_{\mathrm{min}}$, and this value cannot be used. Step 3 then sets $\chi$ at the value within the limits at which $P_{\mathrm{rot}}$ is greatest.

\emph{Step 4: capacitance of resonator G.} This step determines the capacitance $C_{0,\mathrm{G}}$. The designer chooses its level.

The levels of $C_{0,\mathrm{G}}$ are those of step 1. In step 1 the greatest $P_{\mathrm{rot}}$ of a level changes with $C_{0,\mathrm{G}}$. The curve of this power against $C_{0,\mathrm{G}}$, for the pair $(T_{\mathrm{lim}}, N_{w})$ that the designer has chosen, is called the ridge. Its highest point is the ridge maximum. The levels of step 4 end three levels above the ridge maximum.

Step 3 is carried out at each of these levels, beginning with the level of the ridge maximum. There the roots of the balance are found by a scan of $\chi$ with the detailed resonator model. The scan runs from $0.5\,n_{\varepsilon}$ to $1.9\,n_{\varepsilon}$, as far as the ring set of P fits the radial room of Eq.~(\ref{eq:constraints2}). For comparison, $\chi = n_{\varepsilon}$ for equivalent resonators (Sec.~\ref{sec:halfwave}).

Each root is then followed to the other levels. A root can change by a factor of two over the range of levels, so the search at each level needs its own start value. Step 1 provides it. Step 1 has the maxima of $P_{\mathrm{rot}}$ at every level, but only with the lowest-order circuit, so its values of $\chi$ are not used as results. They show by what factor a root changes from one level to another. The root found at the first level, multiplied by this factor, is the start value. The search of step 3 then finds the root with the detailed resonator model.

Each root gives one design at each level. The designs of one root form a balanced family. If step 2 finds no values of $d$, $r_{\mathrm{in},\mathrm{G}}$ and $r_{\mathrm{in},\mathrm{P}}$ that satisfy the conditions of Eq.~(\ref{eq:step4}) at any trial value of $\chi$, no design exists at that level. The level is then reported and skipped.

For each level the balanced family gives the power rating under rotation $P_{\mathrm{rot}}$ and the phase-averaged insertion loss $\mathrm{IL}_{\mathrm{a}}$. The designer chooses the root and the level, among the levels that satisfy the constraints of Sec.~\ref{sec:constraints}. The default is the best-ratio level of the family, defined as in step 1.

Designs of different roots can have nearly the same power rating and insertion loss, and still respond differently to an error of a resonator capacitance. The program therefore tests the best-ratio level of each root. It adds errors of 0 and $\pm 35$~fF to the capacitances of the two resonators, in all combinations, and shows the greatest insertion loss on the lap that results. A root whose loss hardly changes is the better choice. Section~\ref{sec:ex400} gives an example.

\emph{Count of conditions.} At each level of $C_{0,\mathrm{G}}$, steps 2 and 3 determine the six design variables with six conditions. The slot separation $d$ and the radii $r_{\mathrm{in},\mathrm{G}}$ and $r_{\mathrm{in},\mathrm{P}}$ follow from the least loss, and the two cavity lengths from the resonance conditions. The capacitance $C_{0,\mathrm{P}}$ follows from the greatest $P_{\mathrm{rot}}$. The designer makes three choices: $T_{\mathrm{lim}}$ and $N_{w}$ in step 1, and the level of $C_{0,\mathrm{G}}$ in step 4. All other quantities are inputs, engineering data, material properties, or dimensions that follow by rule (Sec.~\ref{sec:variables}).

\section{Worked examples}\label{sec:examples}

Three phase shifters are worked out by the same procedure: one at 400~MHz, shown step by step as a demonstration, and two more at 800~MHz and 1.3~GHz. The inputs common to all three are given next. Tables~\ref{tab:build} and \ref{tab:ratings} give the dimensions and the ratings of all three. The dimensions that are common to all three are among these inputs and in Sec.~\ref{sec:coolant}. Section~\ref{sec:below} gives the operation below the rating.

\emph{Common inputs.} The three phase shifters differ in two inputs, the operating frequency $f_{0}$ and the line radius $a$. The line radius is 54~mm at 400~MHz, 39~mm at 800~MHz, and 27~mm at 1.3~GHz. All other inputs are the same. The specification is the ferroelectric BST-Mg with the maximum bias field $E_{\mathrm{max}} = 8$~MV/m (the field of the bias measurement of Appendix A), and the TE$_{11}$ margin $m_{11} = 1.10$ (Sec.~\ref{sec:steps}). The cooling inputs are the inlet temperature $T_{\mathrm{in}} = 14$~\textdegree{}C and the bore diameter $D_{B} = 4$~mm. The designer's choices of step 1 are the limit temperature $T_{\mathrm{lim}} = 40$~\textdegree{}C and the number of wafers $N_{w} = 8$. The capacitance offset is the constant $\delta C = 35$~fF (Sec.~\ref{sec:resonance}). The rail margin is $\Delta T_{r} = 5.2$~K at all three frequencies, with the default fraction $k_{\mathrm{rail}} = 0.20$ (Sec.~\ref{sec:authority}).

The engineering data are those of Appendix A. The minimum copper wall is $g_{\mathrm{Cu}} = 2$~mm, and the minimum separation of two water channels is $g_{\mathrm{ww}} = 1$~mm. The minimum width of the FE ring is $w_{\mathrm{min}} = 0.5$~mm, the minimum spacer thickness is $t_{\mathrm{spc},\mathrm{min}} = 0.125$~mm, and the wafer thickness is $t_{\mathrm{layer}} = 1.00$~mm. The contact resistance of a wafer--spacer interface is $R_{\mathrm{int}}$ = $3 \times 10^{-7}$ m$^{2}$ K/W. The coolant velocity is at most $v_{\mathrm{cap}} = 3$~m/s in the bore tori, and it is $v_{\mathrm{run}} = 6$~m/s in the supply and return bores. Equation~(\ref{eq:dret}) then gives the coolant heat-capacity rate $\dot{m}c_{p} = 1.26$~kW/K and a water flow of 0.302~L/s. The limit temperature gives the rails $\varepsilon_{\mathrm{hi}} = 144.4$ at $T_{\mathrm{lim}}$ and $\varepsilon_{\mathrm{lo}} = 101.8$ at $T_{\mathrm{lim}} - \Delta T_{r} = 34.8$~\textdegree{}C, so that the tuning ratio is $n_{\varepsilon} = 1.419$ (Appendix A).

\subsection{The 400~MHz phase shifter}\label{sec:ex400}

The 400~MHz phase shifter is designed here step by step, to show the procedure of Sec.~\ref{sec:steps} at work. The inputs and the dimensions fixed by rules come first, and then each design variable as it is determined.

\emph{Inputs and dimensions by rule.} The inputs are the common inputs given above, with the line radius $a = 54$~mm. Equation~(\ref{eq:dret}) gives the coolant flow and the diameters of the supply bores and the return bore. The supply bores set the lower bound on $r_{\mathrm{in},\mathrm{G}}$ and $r_{\mathrm{in},\mathrm{P}}$. With this bound and the minimum cavity gap $g_{\mathrm{cav}}$, the smallest line radius is 20.8~mm. The largest line radius that satisfies the TE$_{11}$ margin is 99.5~mm, with a line impedance of at least 10 $\Omega$. The chosen line radius lies well inside this range. The TE$_{11}$ margin then gives the outer radius $b = 168.9$~mm and the characteristic impedance $Z_{0} = 68.4$ $\Omega$. Equation~(\ref{eq:radialrules}) gives the center radius $r_{c} = 50.0$~mm of the ring set and the radius $r_{\mathrm{oc}} = 46.0$~mm of the outer conductor of the cavity (Table~\ref{tab:build}).

\begin{figure}[htbp]
\includegraphics[width=0.64\textwidth]{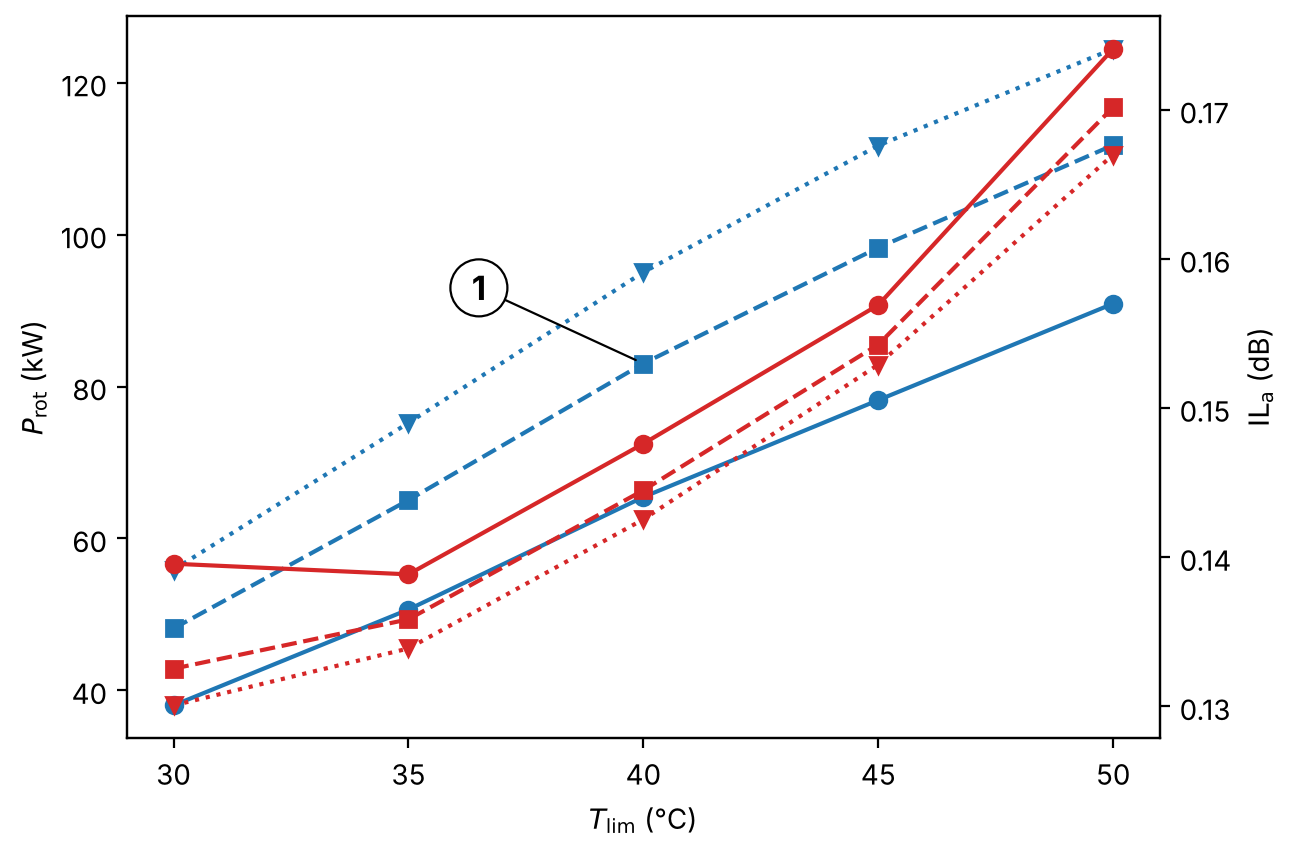}
\caption{\label{fig:tlim}Best-ratio levels of the 400~MHz phase shifter against $T_{\mathrm{lim}}$: the power rating under rotation $P_{\mathrm{rot}}$ (blue, left axis) and the phase-averaged insertion loss $\mathrm{IL}_{\mathrm{a}}$ (red, right axis) for $N_{w} = 6$ (circles, solid), 8 (squares, dashed), and 10 (triangles, dotted). 1, the choice $T_{\mathrm{lim}} = 40$~\textdegree{}C, $N_{w} = 8$.}
\end{figure}

\emph{Step 1.} Figure~\ref{fig:tlim} shows the results of step 1. Each point is a balanced device designed at $T = T_{\mathrm{lim}}$. It is taken at the best-ratio level, the level of $C_{0,\mathrm{G}}$ at which $P_{\mathrm{rot}}/\mathrm{IL}_{\mathrm{a}}$ is greatest. The power ratings of the steps below are computed at the thermal mesh of the search, 0.05~mm (Sec.~\ref{sec:chain}).

The scan stops at 50~\textdegree{}C, the upper limit of the loss data (Appendix A). $P_{\mathrm{rot}}$ rises with $T_{\mathrm{lim}}$ at every $N_{w}$. Above 35~\textdegree{}C, $\mathrm{IL}_{\mathrm{a}}$ rises as well.

The choice was $T_{\mathrm{lim}} = 40$~\textdegree{}C and $N_{w} = 8$. There the best-ratio level has $C_{0,\mathrm{G}} = 0.244$~pF and the capacitance ratio $\chi = 1.27$, with $P_{\mathrm{rot}} = 83.0$~kW and $\mathrm{IL}_{\mathrm{a}} = 0.144$~dB. It lies inside the scanned range of $C_{0,\mathrm{G}}$, and $P_{\mathrm{rot}}/\mathrm{IL}_{\mathrm{a}}$ is lower on both sides. At 45~\textdegree{}C, $P_{\mathrm{rot}}$ would be 18\% higher and $\mathrm{IL}_{\mathrm{a}}$ 7\% higher. Ten wafers would raise $P_{\mathrm{rot}}$ by 14\% and lower $\mathrm{IL}_{\mathrm{a}}$ by 1\%. Eight wafers were kept to limit the number of wafers and spacers to be made and assembled per laminate.

\begin{figure}[htbp]
\includegraphics[width=0.64\textwidth]{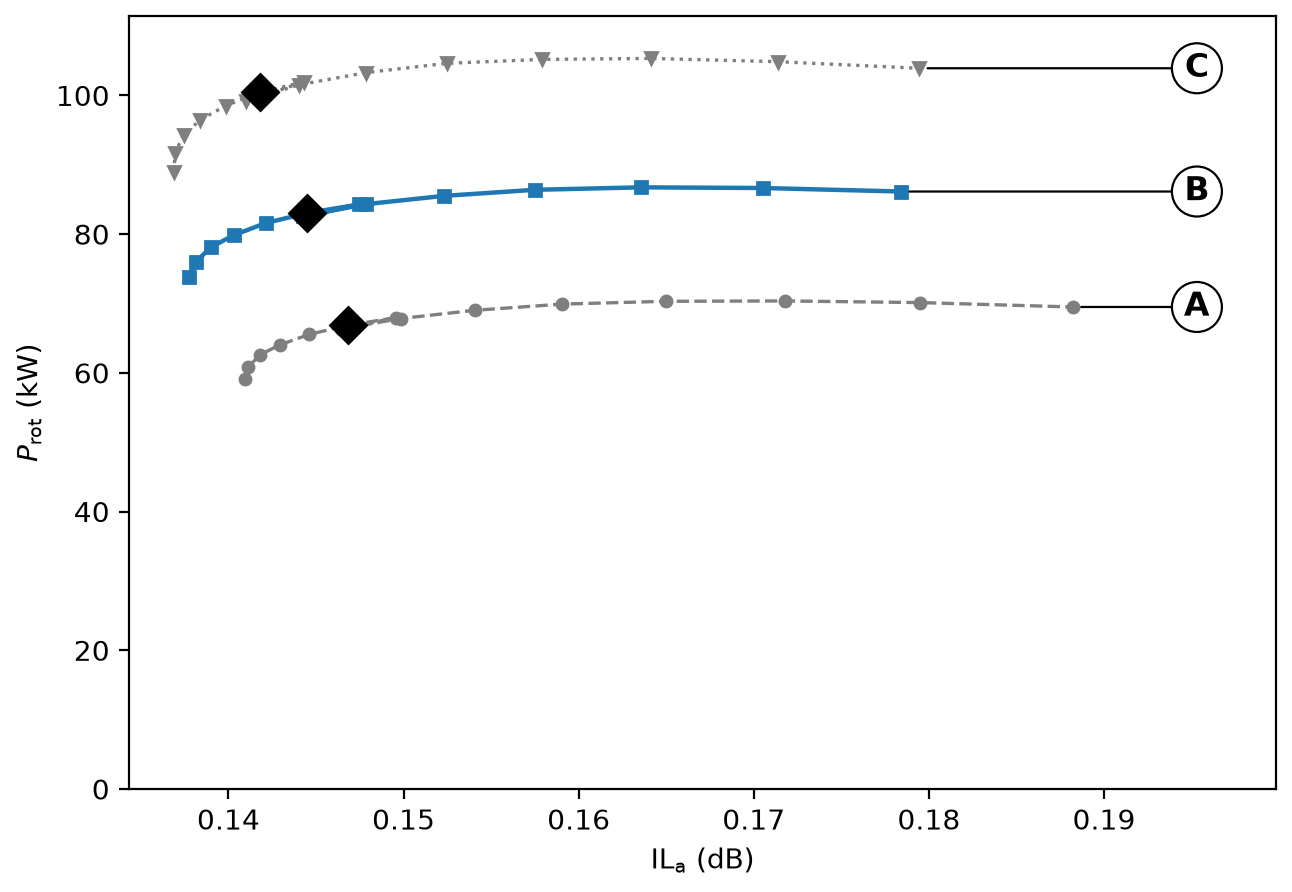}
\caption{\label{fig:radius400}Step 1 of the 400~MHz phase shifter at three line radii, $T_{\mathrm{lim}} = 40$~\textdegree{}C and $N_{w} = 8$: the power rating under rotation $P_{\mathrm{rot}}$ against the phase-averaged insertion loss $\mathrm{IL}_{\mathrm{a}}$. A, $a = 43.2$~mm; B, $a = 54.0$~mm, the choice; C, $a = 64.8$~mm. Diamonds, the best-ratio levels.}
\end{figure}

\emph{Line radius.} Figure~\ref{fig:radius400} shows step 1 for the chosen pair at three line radii, 43.2, 54.0, and 64.8~mm. The outer two are 20\% below and 20\% above the chosen radius. Each point is one level of $C_{0,\mathrm{G}}$. At the three best-ratio levels $P_{\mathrm{rot}}$ is 66.9, 83.0, and 100.5~kW, in proportion to the line radius to within 1\%. $\mathrm{IL}_{\mathrm{a}}$ is 0.147, 0.144, and 0.142~dB, a change of only 2\% for each step of the radius. At 400~MHz the line radius thus sets $P_{\mathrm{rot}}$ at nearly the same loss. At some levels the balance has two roots, and the point with the greater $P_{\mathrm{rot}}/\mathrm{IL}_{\mathrm{a}}$ is shown. Each curve steps back slightly where the choice passes from one root to the other.

\begin{figure}[htbp]
\includegraphics[width=0.64\textwidth]{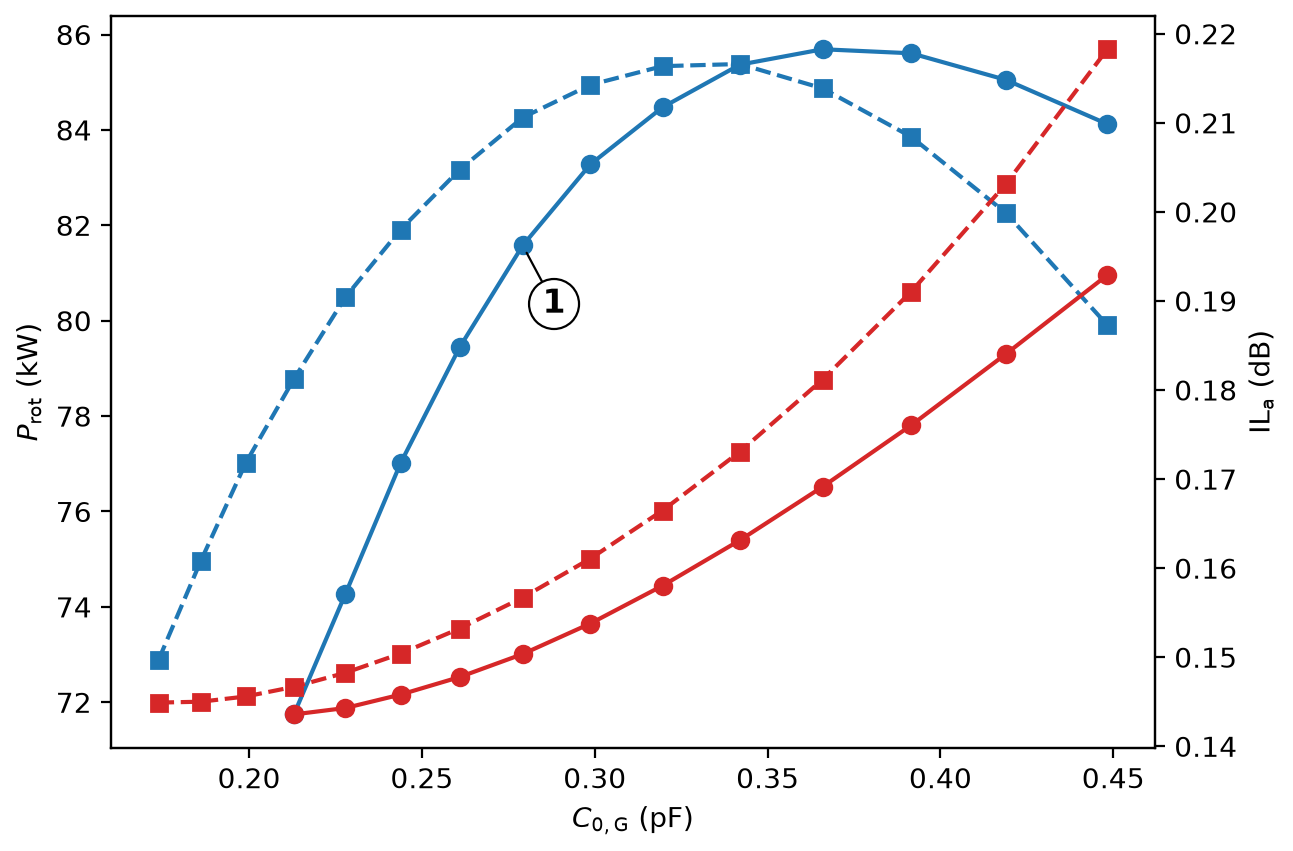}
\caption{\label{fig:family400}Balanced families of the 400~MHz phase shifter at $T_{\mathrm{lim}} = 40$~\textdegree{}C and $N_{w} = 8$: $P_{\mathrm{rot}}$ (blue, left axis) and $\mathrm{IL}_{\mathrm{a}}$ (red, right axis) against $C_{0,\mathrm{G}}$. Circles, solid, the lower root; squares, dashed, the higher root. 1, the choice.}
\end{figure}

\emph{Balance with the detailed resonator model.} Step 3 looks for the capacitance ratio $\chi = C_{0,\mathrm{P}}/C_{0,\mathrm{G}}$ at which the power ratings of the two resonators under rotation are equal. Each such value of $\chi$ is a root of the balance (Sec.~\ref{sec:steps}). With the detailed resonator model there are two roots at 400~MHz, one near $\chi = 1$ and one near $\chi = 1.3$. Each root gives a balanced family of its own (Fig.~\ref{fig:family400}). The family of the lower root has 12 levels, and that of the higher root has 15. In the family of the lower root, the power ratings of the two resonators under rotation are equal at all but the three lowest levels. At these three levels $\chi$ is set where $P_{\mathrm{rot}}$ is greatest.

The best-ratio levels of the two families have nearly the same performance, 81.6~kW for the lower root and 81.9~kW for the higher root, both at $\mathrm{IL}_{\mathrm{a}} = 0.150$~dB. They differ in their response to an error of the resonator capacitance. An added capacitance of 35~fF in G raises the largest insertion loss of the device of the higher root from 0.19 to 0.30~dB. It changes that of the device of the lower root by less than 0.001~dB. The lower root was therefore chosen. At the finer mesh of the ratings, its $P_{\mathrm{rot}}$ is 81.9~kW (Table~\ref{tab:ratings}).

The chosen level has $C_{0,\mathrm{G}} = 0.279$~pF and $\chi = 0.94$. It lies two levels above the best-ratio level of step 1. The level of greatest $P_{\mathrm{rot}}$ in the same family has 5\% more power, at 0.019~dB more $\mathrm{IL}_{\mathrm{a}}$. The level of least $\mathrm{IL}_{\mathrm{a}}$ has 0.007~dB less loss, at 12\% less $P_{\mathrm{rot}}$. Both cavities are longer than their slots, by 19.9~mm in G and 25.6~mm in P.

\emph{Step 2 and the final design.} At the chosen level of $C_{0,\mathrm{G}}$, the scan of step 1 had already found the lower root with the lowest-order circuit. At this level the design of step 1 can be compared with the final design. The difference shows how much step 2 changes the design. Step 1 takes the radii $r_{\mathrm{in},i}$ at the maxima of the copper quality factor. Step 2 uses the detailed resonator model and the capacitance offset $\delta C$, and it searches for the radii of least loss. The radii $r_{\mathrm{in},i}$ increase by 1.0~mm in G and by 1.7~mm in P, and the cavities become shorter by 0.3 and 1.5~mm. The slot separation $d$ and the ratio $\chi$ change by less than 1\%. At $d = 375.9$~mm the separation is slightly above half the wavelength, $\lambda/2 = 374.7$~mm. $P_{\mathrm{rot}}$ falls by 1\%, from 82.6 to 81.6~kW, and $\mathrm{IL}_{\mathrm{a}}$ rises by 4\%, from 0.144 to 0.150~dB.

The same comparison gives a change of $P_{\mathrm{rot}}$ by $-1$\% and of $\mathrm{IL}_{\mathrm{a}}$ by $+2$\% at 800~MHz, and by $-3$\% and $+5$\% at 1.3~GHz. A change of $T_{\mathrm{lim}}$ by 5~\textdegree{}C, or of $N_{w}$ by two wafers, changes $P_{\mathrm{rot}}$ or $\mathrm{IL}_{\mathrm{a}}$ by more than 10\% in all three phase shifters. The lowest-order circuit of step 1 is therefore accurate enough for the choice of $T_{\mathrm{lim}}$ and $N_{w}$.

\emph{Laminates and resonators.} The dimensions are in Table~\ref{tab:build}. Both spacers sit at their thermal optimum $t_{\mathrm{opt},i}$, 0.163~mm in G and 0.155~mm in P. This is above the minimum $t_{\mathrm{spc},\mathrm{min}} = 0.125$~mm. The diamond rings lower the tuning ratio from 1.419 for the FE alone to 1.377 for the laminate capacitance $C_{\mathrm{lam},i}$. This holds in all three phase shifters.

\emph{Performance.} The ratings are in Table~\ref{tab:ratings}. The lap image of each of the three devices has winding number $W = -1$ (Sec.~\ref{sec:phase}). At $P_{\mathrm{rot}}$ the bias reaches the whole lap (Sec.~\ref{sec:authority}). Each device is therefore endless at its power rating under rotation. Section~\ref{sec:below} gives the inlet temperature that keeps it endless at lower power.

The power rating in dwell of the 400~MHz device is 37.8~kW, or 46\% of $P_{\mathrm{rot}}$. The minimum of Eq.~(\ref{eq:pdwell}) occurs at the phase $-$86.2\textdegree{}, near the phase of largest loss on the lap. The dwell command of this phase is $(\varepsilon_{\mathrm{G}},\varepsilon_{\mathrm{P}})$ = (106, 115). It lies inside the tuning window, but off the lap. If every phase were held at its point on the lap instead, this rating would be 33.8~kW.

At $P_{\mathrm{dwell}}$, the RF loss of the two resonators is very unequal. Resonator P dissipates 89\% of it, and resonator G the remaining 11\%. The FE of P is at 40~\textdegree{}C at its peak and at 27~\textdegree{}C at its coolest cell. The FE of G stays below 19~\textdegree{}C. Because of such temperature differences, the reachable range of the bias must be evaluated with the temperature field (Sec.~\ref{sec:authority}).

\begin{figure}[htbp]
\includegraphics[width=0.66\textwidth]{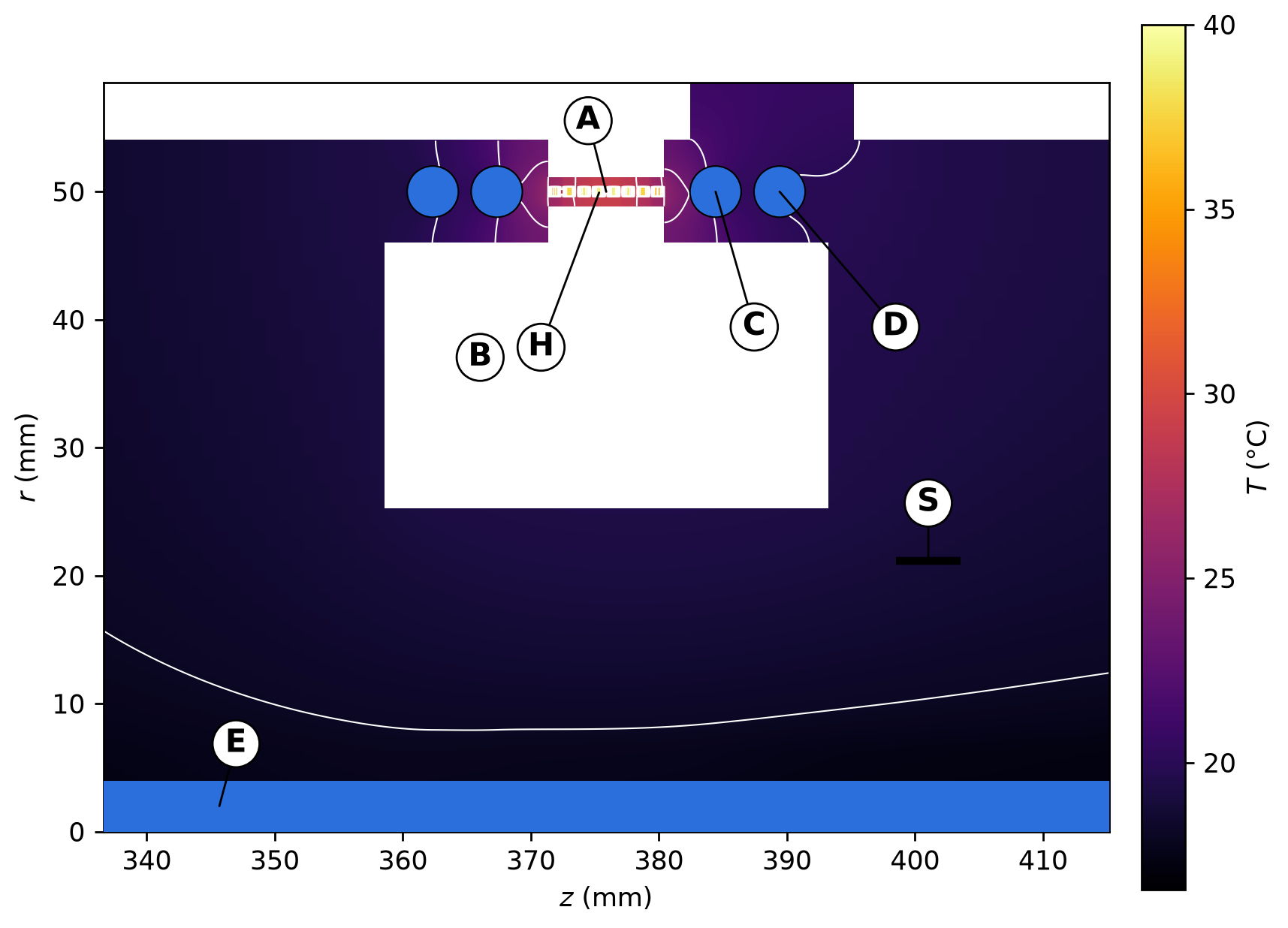}
\caption{\label{fig:tmap400}Temperature of resonator P of the 400~MHz phase shifter under rotation at $P_{\mathrm{rot}}$ and $T_{\mathrm{in}} = 14$~\textdegree{}C, $r$--$z$ half-section; white lines are isotherms every 2~K. A, laminate; B, cavity; C, slot torus; D, end torus; E, return bore; H, the hottest FE point, at $T_{\mathrm{lim}}$; S, 5~mm scale bar.}
\end{figure}

Figure~\ref{fig:tmap400} shows the temperature of a resonator under rotation at $P_{\mathrm{rot}}$, with the phase-weighted mean heat of Eq.~(\ref{eq:prot}). The coolant warms by 2.2~K from inlet to outlet at $P_{\mathrm{rot}}$.

\begin{figure}[htbp]
\includegraphics[width=0.64\textwidth]{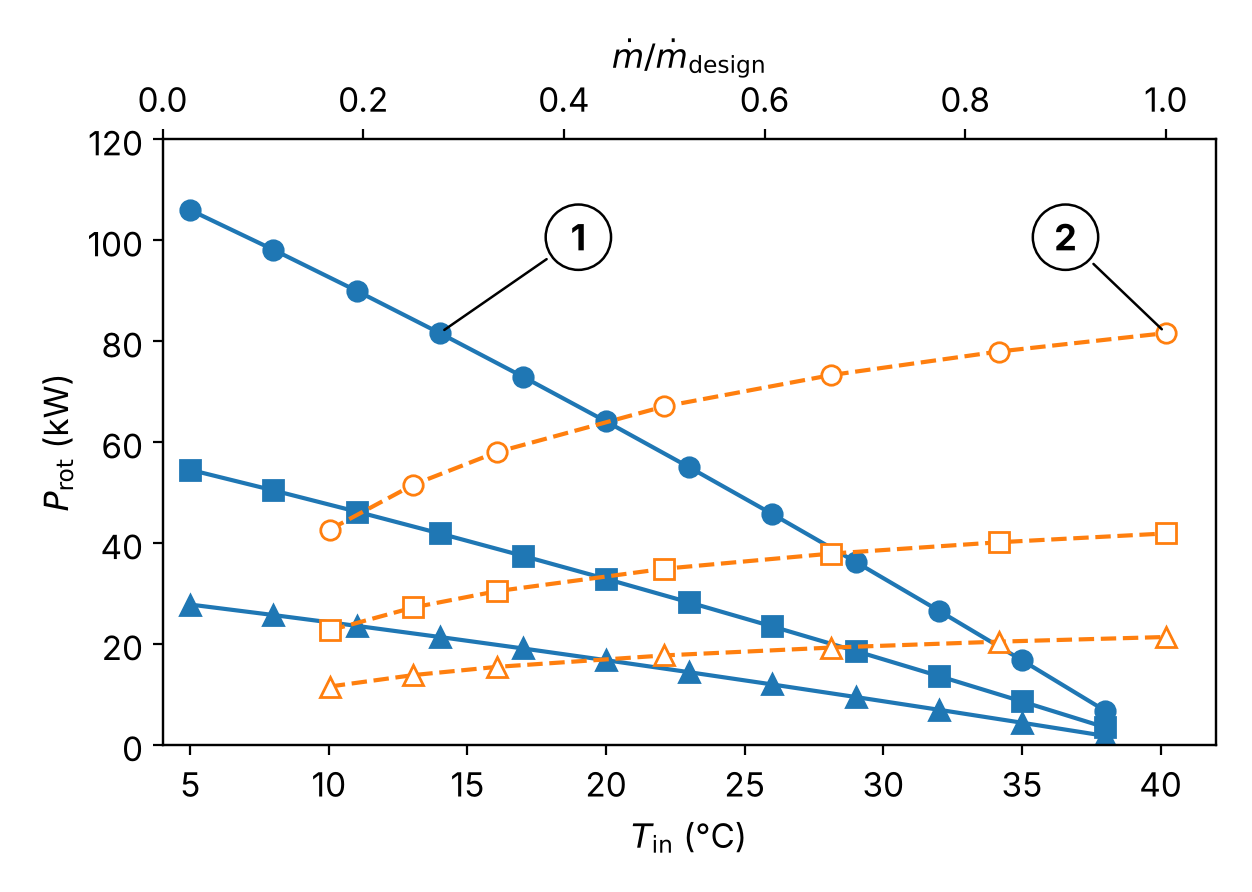}
\caption{\label{fig:envelope}Power rating under rotation of the 400~MHz (circles), 800~MHz (squares), and 1.3~GHz (triangles) phase shifters against the coolant inlet temperature at the design flow (filled markers, solid lines, lower axis) and against the mass flow as a fraction of the design flow at $T_{\mathrm{in}} = 14$~\textdegree{}C (open markers, dashed lines, upper axis). 1, the design point $T_{\mathrm{in}} = 14$~\textdegree{}C; 2, the design flow at $v_{\mathrm{cap}} = 3$~m/s.}
\end{figure}

\emph{Operating envelope.} The ratings above hold for $T_{\mathrm{in}} = 14$~\textdegree{}C and the flow of Eq.~(\ref{eq:dret}). Figure~\ref{fig:envelope} gives the power rating under rotation against the inlet temperature at the design flow. It also gives this rating against the mass flow at $T_{\mathrm{in}} = 14$~\textdegree{}C. For this second curve the bore diameters are held and every water velocity is lowered in proportion to the flow. The film coefficients therefore fall with the flow. The curves are computed at the optimization mesh of 0.05~mm. The insertion loss is the same at every point, because the rating convention evaluates it at $T_{\mathrm{lim}}$. A cooler inlet raises the power rating but does not change the loss.

\subsection{The 800~MHz and 1.3~GHz phase shifters}\label{sec:ex2}

The 800~MHz and 1.3~GHz phase shifters show that the same procedure gives designs at other frequencies. The line radius $a$ is an input, 39~mm at 800~MHz and 27~mm at 1.3~GHz. The power ratings under rotation that result are about 42~kW and 21~kW. The designer's choices are made afresh from the results of the procedure, and nothing is carried over from the 400~MHz geometry. The loss tangent of BST-Mg at both frequencies is the extrapolation of Appendix A, which every loss figure of these examples inherits.

\emph{800~MHz.} Only $f_{0}$ and $a$ differ from the inputs of the 400~MHz phase shifter. At $T_{\mathrm{lim}} = 40$~\textdegree{}C the best-ratio levels of step 1 have $P_{\mathrm{rot}} = 33.8$, 41.7, and 48.0~kW for $N_{w} = 6$, 8, and 10. The corresponding values of $\mathrm{IL}_{\mathrm{a}}$ are 0.247, 0.242, and 0.247~dB. The choice was again $T_{\mathrm{lim}} = 40$~\textdegree{}C and $N_{w} = 8$. Ten wafers would raise $P_{\mathrm{rot}}$ by 15\% at nearly the same loss. Eight were kept for the reason given at 400~MHz.

With the detailed resonator model the balance has one root, and the power ratings of the two resonators under rotation are equal at every level of the balanced family. The best-ratio level was chosen. It has $C_{0,\mathrm{G}} = 0.224$~pF and $\chi = 1.38$. The choice is a compromise between power and loss. The level of greatest $P_{\mathrm{rot}}$ has 3\% more power, at 0.027~dB more $\mathrm{IL}_{\mathrm{a}}$. Both cavities are longer than their slots, by 2.8~mm in G and 2.3~mm in P.

\emph{1.3~GHz.} The inputs again differ only in $f_{0}$ and $a$. At $T_{\mathrm{lim}} = 40$~\textdegree{}C the best-ratio levels of step 1 have $P_{\mathrm{rot}} = 18.8$, 22.2, and 19.9~kW for $N_{w} = 6$, 8, and 10. The corresponding values of $\mathrm{IL}_{\mathrm{a}}$ are 0.362, 0.390, and 0.377~dB. Ten wafers do not raise the power here. With more wafers the rings must be wider for the same capacitance. With ten wafers, at the upper twelve of the 22 levels, the power rating of P under rotation stops rising at wide rings and stays below that of G (Sec.~\ref{sec:constraints}). At these levels $P_{\mathrm{rot}}$ has its maxima away from the balance. The best-ratio level is one of them, with $\chi = 0.62$. The greatest $P_{\mathrm{rot}}$ found at any level is 22.7~kW with ten wafers, and it is 22.6~kW with eight. As at the other two frequencies, $T_{\mathrm{lim}} = 40$~\textdegree{}C and $N_{w} = 8$ were chosen.

Here too, the balance has one root with the detailed resonator model, and the power ratings of G and P are equal at every level. The best-ratio level was chosen. It has $C_{0,\mathrm{G}} = 0.168$~pF and $\chi = 1.89$. The level of greatest $P_{\mathrm{rot}}$ has 2\% more power, at 0.036~dB more $\mathrm{IL}_{\mathrm{a}}$. In both resonators the cavity is the slot itself, $l_{\mathrm{cav},i} = w_{\mathrm{slot},i}$ (Sec.~\ref{sec:bridge}). At this frequency the slot alone is long enough for the resonance.

\subsection{Dimensions and ratings of the three phase shifters}\label{sec:ratings3}

This subsection gives the dimensions and the ratings of the three phase shifters and the limits that are active in each.

\begin{table}[htbp]
\caption{\label{tab:build}Dimensions of the three phase shifters, with resonator values given as G / P. Lengths in mm unless stated in the row. The slot centers of G and P are the distance $d$ apart, and the short lies the distance $l_{\mathrm{short}}$ beyond the slot center of P. In the two torus rows, $z$ is the distance along the axis from the center of a torus to the slot center of its own resonator. Each resonator has a slot torus and an end torus on both sides of its slot, at the same $z$.}
\footnotesize
\begin{ruledtabular}
\begin{tabular}{p{4.1cm} c c c p{4.7cm}}
\tleft{Quantity} & 400~MHz & 800~MHz & 1.3~GHz & \tleft{Basis} \\
\hline
\tleft{$a$} & 54 & 39 & 27 & \tleft{input} \\
\tleft{$b$} & 168.91 & 70.80 & 40.14 & \tleft{TE$_{11}$ margin 1.10, Sec.~\ref{sec:steps}} \\
\tleft{$Z_{0}$ ($\Omega$)} & 68.4 & 35.8 & 23.8 & \tleft{Eq.~(\ref{eq:z0})} \\
\tleft{$C_{0,\mathrm{G}}$ (pF per unit permittivity)} & 0.279 & 0.224 & 0.168 & \tleft{choice on the balanced family, Sec.~\ref{sec:steps}} \\
\tleft{$C_{0,\mathrm{P}}$ (pF per unit permittivity)} & 0.264 & 0.310 & 0.319 & \tleft{$\chi C_{0,\mathrm{G}}$, with $\chi$ from step 3, Sec.~\ref{sec:steps}} \\
\tleft{$w_{\mathrm{FE},i}$ = each diamond ring width} & 0.803 / 0.758 & 0.919 / 1.272 & 1.052 / 1.991 & \tleft{Eq.~(\ref{eq:clam}) from $C_{0,i}$} \\
\tleft{$r_{c}$, center radius of the ring set and of all tori} & 50.00 & 35.00 & 23.00 & \tleft{Eq.~(\ref{eq:radialrules})} \\
\tleft{$r_{\mathrm{oc},i}$} & 46.00 / 46.00 & 31.00 / 31.00 & 21.42 / 20.01 & \tleft{Eq.~(\ref{eq:radialrules}); $r_{c} - 3w_{\mathrm{FE},i}/2$ where the cavity is the slot itself, Sec.~\ref{sec:bridge}} \\
\tleft{$t_{\mathrm{spc},i}$} & 0.163 / 0.155 & 0.183 / 0.250 & 0.204 / 0.365 & \tleft{$\max(t_{\mathrm{spc},\mathrm{min}}, t_{\mathrm{opt},i})$, Sec.~\ref{sec:geometry4}} \\
\tleft{$w_{\mathrm{slot},i}$} & 9.14 / 9.08 & 9.28 / 9.75 & 9.43 / 10.55 & \tleft{Eq.~(\ref{eq:slotwidth})} \\
\tleft{$r_{\mathrm{in},i}$} & 27.05 / 25.30 & 21.75 / 21.77 & 16.82 / 18.08 & \tleft{step 2, Eq.~(\ref{eq:step4})} \\
\tleft{$l_{\mathrm{cav},i}$} & 29.07 / 34.66 & 12.09 / 12.06 & 9.43 / 10.55 & \tleft{step 2, Eq.~(\ref{eq:resphys})} \\
\tleft{slot torus, center $z$} & 8.57 / 8.54 & 8.64 / 8.87 & 8.71 / 9.27 & \tleft{$w_{\mathrm{slot},i}/2 + g_{\mathrm{Cu}} + D_{B}/2$} \\
\tleft{end torus, center $z$} & 13.57 / 13.54 & 13.64 / 13.87 & 13.71 / 14.27 & \tleft{$D_{B} + g_{\mathrm{ww}}$ beyond the slot torus} \\
\tleft{$d$} & 375.88 & 171.59 & 93.58 & \tleft{step 2, Eq.~(\ref{eq:step4})} \\
\tleft{$l_{\mathrm{short}}$} & 6.54 & 6.87 & 7.28 & \tleft{$w_{\mathrm{slot},\mathrm{P}}/2 + g_{\mathrm{Cu}}$, Sec.~\ref{sec:steps}} \\
\end{tabular}
\end{ruledtabular}
\end{table}

\emph{Active limits.} At 1.3~GHz both cavities sit on the bound $l_{\mathrm{cav},i} = w_{\mathrm{slot},i}$ of Eq.~(\ref{eq:step4}). All other bounds hold with margin. The minimum gap $g_{\mathrm{cav}}$ is the smallest distance between the two cylindrical copper walls of a cavity, at the radii $r_{\mathrm{in},i}$ and $r_{\mathrm{oc}}$. A cavity that is the slot itself has no outer wall, since the laminate lies above its inner wall. The minimum gap therefore does not apply to the two resonators at 1.3~GHz. In resonator P the distance from the inner wall to the laminate is 1.93~mm.

\begin{table}[htbp]
\caption{\label{tab:ratings}Ratings of the three phase shifters at the rating convention of Sec.~\ref{sec:chain} (thermal mesh 0.0125~mm).}
\begin{ruledtabular}
\begin{tabular}{l c c c}
 & 400~MHz & 800~MHz & 1.3~GHz \\
\hline
$P_{\mathrm{rot}}$ (kW) & 81.9 & 42.0 & 21.5 \\
$\mathrm{IL}_{\mathrm{a}}$ / $\mathrm{IL}_{\mathrm{max}}$ (dB) & 0.150 / 0.200 & 0.251 / 0.330 & 0.403 / 0.590 \\
$P_{\mathrm{dwell}}$ (kW) & 37.8 & 18.2 & 8.9 \\
\end{tabular}
\end{ruledtabular}
\end{table}

\emph{Copper heat.} In the three phase shifters, at 40~\textdegree{}C with $N_{w} = 8$, the copper heat adds 4 to 27\% to the peak FE temperature rise caused by the laminate heat alone. The addition is largest in resonator P at 1.3~GHz. The copper produces 25 to 31\% of the device heat.

\emph{Mesh uncertainty.} A thermal mesh of 0.00625~mm moves $P_{\mathrm{rot}}$ by $-$0.09 to +0.02\%. At the 0.05~mm mesh of the search $P_{\mathrm{rot}}$ is 0.4 to 0.5\% lower than in Table~\ref{tab:ratings}. Its error in the balance is at most 0.03\%, well inside the balance tolerance of 0.25\% (Sec.~\ref{sec:steps}).

\emph{Cold side.} At $P_{\mathrm{rot}}$ the low rail lies 0.29 to 0.36 permittivity units inside the reachable range. This corresponds to 1.0 to 1.2~K of FE temperature (Sec.~\ref{sec:authority}). An error that consumed this distance would be restored by raising the inlet temperature by the same 1.0 to 1.2~K. This would cost 4 to 5\% of $P_{\mathrm{rot}}$.

\emph{Comparison.} A device for a higher frequency is not a scaled copy of the 400~MHz device. Electromagnetic scaling would require the copper conductivity to scale as the inverse of the scale factor, and the loss tangent rises with frequency (Appendix A). The procedure is therefore run at each frequency. In the three examples, the power rating under rotation falls with the frequency and the phase-averaged loss rises. The loss rises at about the same rate as the loss tangent. The rating falls for two reasons. The heat in the FE grows with the loss tangent, and the line radius is smaller at a higher frequency. The TE$_{11}$ margin limits the radius, since the largest radius that it allows falls as the inverse of the frequency. The radii chosen here are 54\%, 78\%, and 88\% of the largest radius at 400~MHz, 800~MHz, and 1.3~GHz. At a given frequency, the power rating under rotation at first increases with the line radius. Beyond a certain radius it can decrease again, as it does at 1.3~GHz. There the best-ratio levels of step 1 have $P_{\mathrm{rot}} = 15.6$, 22.2, and 21.1~kW at $a = 21.6$, 27.0, and 30.6~mm. The last is the largest radius, and its phase-averaged loss is 13\% higher than at 27.0~mm. The line radius of greatest power is therefore not always the largest one allowed. The electrical width of the FE ring, $k_{r}w_{\mathrm{FE},i}$ (Sec.~\ref{sec:tnet}), grows with the frequency. At the high rail it is at most 0.08 at 400~MHz, 0.26 at 800~MHz, and 0.65 at 1.3~GHz. The T-network is therefore a close approximation at 400~MHz and a coarse one at 1.3~GHz.

\subsection{Operation below the rating}\label{sec:below}

\emph{Fixed inlet temperature.} At lower power the FE is cooler and the reachable range moves up. If the inlet temperature is held at its design value, the bias no longer reaches the low rail below a certain power. In the worked examples this happens only a few percent below $P_{\mathrm{rot}}$. The lap must then end at a higher permittivity, the lowest one that the bias still reaches.

The effect of this shorter lap differs from one design to another. In the 800~MHz and 1.3~GHz phase shifters, $\mathrm{IL}_{\mathrm{max}}$ rises only slowly as the power falls, and the phase still rotates at every power. In the 400~MHz phase shifter, $\mathrm{IL}_{\mathrm{max}}$ rises steeply, and below about half of $P_{\mathrm{rot}}$ the phase shifter is no longer endless.

A designer should therefore expect that operation below the rating may require a higher inlet temperature. The following paragraph describes this temperature. The design program computes it for each design, at several powers below the rating.

\begin{figure}[htbp]
\includegraphics[width=0.60\textwidth]{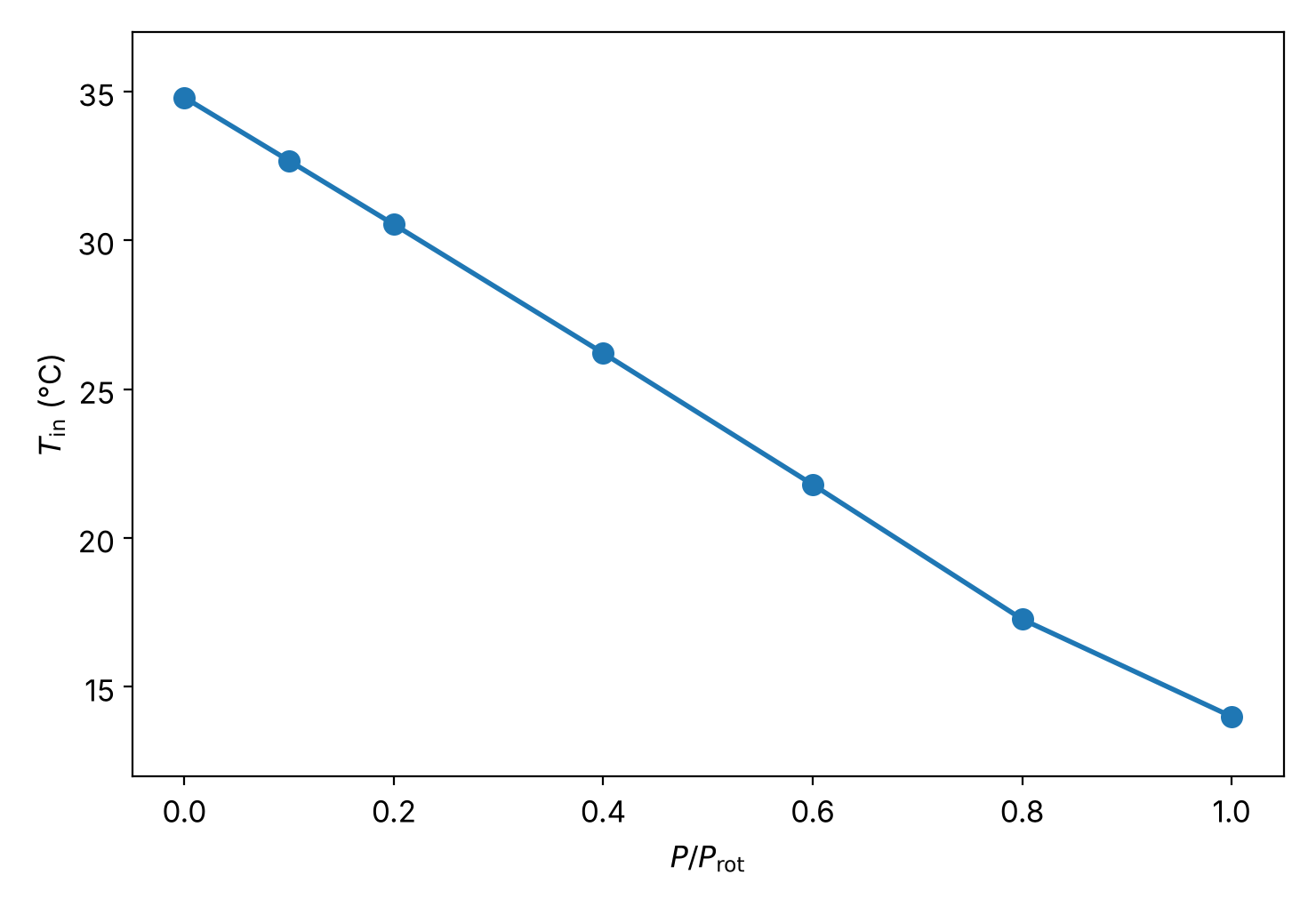}
\caption{\label{fig:tinsched}Lowest inlet temperature under rotation against the power, for the 400~MHz phase shifter. The 800~MHz and 1.3~GHz phase shifters agree with it within 0.2~K. It is a lower limit: at a cooler inlet the FE runs too cool and the low rail leaves the reachable range. The upper limit is set by the power rating under rotation against the inlet temperature (Fig.~\ref{fig:envelope}).}
\end{figure}

\emph{Inlet temperature below the rating.} As the RF power falls, the inlet temperature is raised by just enough to keep the low rail within the reachable range under rotation. This lowest inlet temperature is nearly linear in the power (Fig.~\ref{fig:tinsched}). As a function of $P/P_{\mathrm{rot}}$ it is the same for all three phase shifters to within 0.2~K, although their frequencies and line radii differ. The reason is that the peak FE temperature at $P_{\mathrm{rot}}$ lies above the inlet temperature by the same difference $T_{\mathrm{lim}} - T_{\mathrm{in}}$ in every design, and that the temperature rise of the FE is nearly proportional to the power. At zero power the FE is at the inlet temperature, and the low rail is within reach for $T_{\mathrm{in}} \geq T_{\mathrm{lim}} - \Delta T_{r} = 34.8$~\textdegree{}C.

In the three phase shifters, with the inlet temperature at this lowest value, the peak FE temperature stays below $T_{\mathrm{lim}}$. The inlet temperature must also not be too high, since the power rating under rotation falls as the inlet gets warmer (Fig.~\ref{fig:envelope}). At every power there is a range of allowed inlet temperatures between these two limits.

\emph{Start-up.} A cold phase shifter reaches its operating temperature through its own RF loss. It is held at a command with a large absorbed fraction. The power is chosen to keep the peak FE temperature below $T_{\mathrm{lim}}$. This state is kept until the low rail is within reach. The command then moves to the lap or to the requested phase. The inlet temperature, raised as described above, holds the FE there. Transients of operation follow the same path, on the thermal time constants given below. Examples are a power increase and an RF trip, after which the FE cools toward the coolant within a few seconds.

\emph{Dwell.} The power rating in dwell is the power that the phase shifter can hold at any phase (Sec.~\ref{sec:chain}). In the three phase shifters, at the inlet temperature of the designs, $T_{\mathrm{in}} = 14$~\textdegree{}C, every phase can also be held at every lower power, down to zero. On the lap, almost every phase is delivered by a single command. Away from the lap, mostly in its interior, many other commands of the command plane deliver the same phase. The dwell command of a phase (Sec.~\ref{sec:chain}) is used only to compute the rating. At a lower power several of the commands that deliver the phase are stable, and the phase is held at the one with the lowest insertion loss.

The insertion loss of a held phase can be higher than $\mathrm{IL}_{\mathrm{max}}$, the largest loss on the lap. In the three phase shifters, the largest loss of a held phase lies between about 10\% below and 16\% above $\mathrm{IL}_{\mathrm{max}}$.

Rotation and dwell at the same power need different inlet temperatures. In all three phase shifters, between about 0.1 of $P_{\mathrm{rot}}$ and $P_{\mathrm{dwell}}$, the inlet that rotation needs is too warm for holding every phase. At 0.2 of $P_{\mathrm{rot}}$, for example, every phase can be held only up to 28~\textdegree{}C, and rotation needs a warmer inlet than this. The inlet temperature must therefore be adjusted when the operation changes from one to the other. At about 0.1 of $P_{\mathrm{rot}}$ and below, an inlet near 34~\textdegree{}C serves both.

\emph{Thermal time constants.} The times given here follow from the conduction solution of Sec.~\ref{sec:chain} made transient. The FE follows the RF power much faster than it follows the coolant. In the three phase shifters, the peak FE temperature completes 90\% of its change within 1.5 to 3~s after a step of the RF power. After a step of the coolant temperature it takes about 10~s at 1.3~GHz and about 40~s at 400~MHz. The volumetric heat capacity of BST-Mg used here, 2.57 MJ/(m$^{3}$ K), is an estimate, because no measured value was available to us. A change of this value by $\pm$50\% moves these times by at most 1~s.

The power should therefore be raised no faster than the inlet temperature can be lowered. Otherwise the peak FE temperature can exceed $T_{\mathrm{lim}}$ for a time. When the power falls, the low rail can be out of reach until the inlet temperature has risen.

\section{Finite-difference verification}\label{sec:fdtd}

The analytic procedure determines the design; a finite-difference time-domain (FDTD) calculation tests the losses and the phase on which the ratings rest. The complete 800~MHz and 1.3~GHz phase shifters of Sec.~\ref{sec:examples} are simulated at several commands, and their losses and phase are compared with those of the analytic solution (Sec.~\ref{sec:intro}). The 400~MHz phase shifter was not simulated because of its long running time and large mesh.

\emph{Solver.} The solver computes the axisymmetric ($m = 0$) fields on a uniform mesh in $(r, z)$, with the field components staggered on the Yee cell \cite{Yee66,Taflove05}. In the field update copper is a perfect conductor. Its loss is computed afterwards as a perturbation. It follows from the azimuthal magnetic field of the settled solution on every conducting surface and from the surface resistance. Dielectric loss enters as the equivalent conductivity $\sigma = \omega\varepsilon_{0}\varepsilon\tan\delta$. The port is terminated by a graded lossy layer backed by a conductor. The corners are right-angled, as in the model (Sec.~\ref{sec:geometry}). The laminate is resolved: each wafer and each diamond ring has its own permittivity, and the copper spacers are conductors. The FDTD thus tests the description of the laminate in the analytic solution. This description averages the wafers and spacers along $z$ into the permittivities $\varepsilon F_{h}$ and the permeability $\mu_{0}/F_{h}$ of Sec.~\ref{sec:oddmm}, with $F_{h}$ the field-concentration factor of the laminate.

\emph{Analytic checks.} The solver was checked on the 1.3~GHz line against two cases with exact solutions, a shorted air-filled line and the same line with a lossy dielectric section (permittivity $\varepsilon = 9$, loss tangent $\tan\delta = 0.01$). The phase of the reflection coefficient $\Gamma$ agrees within 0.001\textdegree{}, the dielectric dissipation within 0.15\% and 0.07\% at mesh pitches of 0.125 and 0.0625~mm, and the copper loss of the walls and the short plate within 0.4\% and 0.2\%. This error is of first order in the mesh. The magnitude of $\Gamma$ extracted from the fields has an error of 1 to 2 $\times$ 10$^{-3}$. In the second case this error puts $1 - |\Gamma|^{2}$ up to 17\% below the dissipated fraction. In the complete phase shifters the error is a few percent of the loss. The comparisons below therefore use the dissipation integrals.

\emph{Realized dimensions.} Every dimension that the mesh realizes is snapped to a grid of 0.0625~mm, and the analytic solution is evaluated at the same snapped dimensions. The comparison of the two therefore tests the model, and not the snapping. The meshes $\Delta_{m} = 0.0625$ and 0.03125~mm then realize an identical geometry, so that a comparison across $\Delta_{m}$ isolates the discretization error. The exact dimensions of the worked examples differ slightly from the snapped ones. The exact dimensions are evaluated by the analytic solution alone.

\emph{Runs.} The calculation tests all parts of the model at once: the resonators, the line between them, the short plate, and the loss partition. Each phase shifter is simulated from the port to the short plate, with resolved laminates, at four commands. The first is the command of largest insertion loss. At this command the FE dissipation in one of the two resonators is also the largest. The second is the command of largest FE dissipation in the other resonator. The third is a command whose loss is near the mean over the lap. The fourth is the command of least loss. The mesh is $\Delta_{m} = 0.0625$~mm, with 5.2 and 2.2 million cells at 800~MHz and 1.3~GHz, and the first command of each phase shifter is repeated at 0.03125~mm. The source is raised slowly, over 20 to 105 RF periods, so that it does not excite a resonance of the line between the resonators. A run is settled when the reflection coefficient lies within 3 $\times$ 10$^{-4}$ of its steady value, which is extrapolated from the decay of the transient. All runs settled within 40 to 130 RF periods.

\emph{Basis of the comparison.} In the FDTD and in the analytic solution alike, the insertion loss is formed from the absorbed fractions, $\mathrm{IL} = -10\log_{10}\left( 1 - \eta_{\mathrm{FE}} - \eta_{\mathrm{dia}} - \eta_{\mathrm{cu}} \right)$, with each $\eta$ the dissipation per watt of forward power (Sec.~\ref{sec:absorbed}). In the FDTD, $\eta_{\mathrm{FE}}$ and $\eta_{\mathrm{dia}}$ are the volume integrals of $\sigma|E|^{2}/2$ over the FE and the diamond of both resonators.

The copper fraction $\eta_{\mathrm{cu}}$ is found in the same way in both. The fields and the currents are first computed with copper as a perfect conductor. The copper loss is then computed from these currents and the surface resistance of copper. The reduction of the currents by the copper loss itself is neglected in both. The design program does not neglect it when it computes the insertion losses of Sec.~\ref{sec:examples}. The insertion loss of the program is therefore slightly lower than that of the analytic solution used in this comparison. The walls of the line between the port and G are left out of $\eta_{\mathrm{cu}}$, because this part of the line lies before the reference plane at the slot of G.

\emph{Results.} The FDTD and the analytic solution were compared at all eight commands, four for each of the two phase shifters. The insertion loss agrees within 0.2\% at 800~MHz and within 1.3\% at 1.3~GHz. The insertion loss that the design program gives is lower than that of the FDTD, by 0.5 to 1.3\% at 800~MHz and by 0.3 to 2.3\% at 1.3~GHz. The dissipation in the FE and the diamond, which is the larger part of the heat behind the power ratings, agrees within 0.3\% and 1.1\%. The phase of the reflection coefficient agrees within 0.3\textdegree{}, except 1.2\textdegree{} at the 1.3~GHz command of largest insertion loss. The finer mesh changes the insertion loss by at most 0.1\%.

The copper loss of the FDTD differs from that of the analytic solution by $-0.3$ to $+0.1$\% at 800~MHz and by $-1.5$ to $+0.3$\% at 1.3~GHz.

\begin{figure}[htbp]
\includegraphics[width=0.98\textwidth]{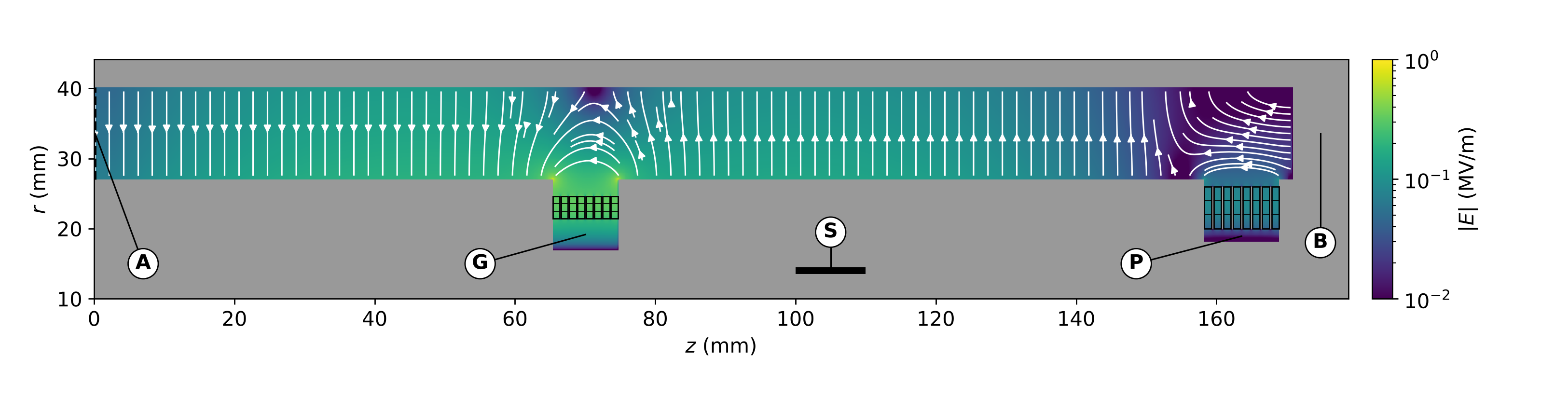}
\caption{\label{fig:efield}Electric field of the complete 1.3~GHz phase shifter at $P_{\mathrm{rot}}$, $r$--$z$ half-section. Color, $|E|$ on a logarithmic scale; white lines, the field direction; gray, copper; black outlines, the rings of the laminates. A, port plane; B, short plate; G and P, the resonators; S, 10~mm scale bar.}
\end{figure}

\emph{Field of the complete phase shifter.} Figure~\ref{fig:efield} shows the electric field of the complete 1.3~GHz phase shifter at the forward power $P_{\mathrm{rot}}$, at the command of largest FE dissipation in resonator G. Between the resonators the line carries the standing wave of a nearly total reflection. The largest field in vacuum sits at the re-entrant corners of the slot and grows as the mesh is refined, as a corner singularity does.

\section{Bias network}\label{sec:bias}

This section outlines a bias network that brings the DC bias to every wafer while presenting a high impedance at the operating frequency $f_{0}$. Every wafer must receive the full bias voltage $V_{b} = E\,t_{\mathrm{layer}}$, up to 8~kV with the inputs of Sec.~\ref{sec:examples}, while the bias network presents a high impedance to the RF voltage of the laminate. Here $E$ is the bias field and $t_{\mathrm{layer}}$ is the wafer thickness. The outline is given for the laminate of resonator G of the 400~MHz phase shifter of Sec.~\ref{sec:ex400}. The wafers are biased in parallel through chains of self-resonant inductors. The inductors lie in the recess well, between the ring set and the surface of the inner conductor of the line. Each inductor lies along the circumference and spans two spacer rims. The eight inductors of a laminate sit at separate azimuths. The spacers are counted from the slot face on the port side. One chain joins the odd spacers 1, 3, 5, and 7. A second chain, at another azimuth in the same recess well, joins the even spacers 2, 4, and 6. The second chain ends at both slot faces, which are at the potential of the inner conductor of the line. No inductor is placed in the pocket, where the field of the resonator is high.

The high voltage is fed at one end of the odd chain, through an inductor identical to those of the chain. The feed lead lies along the surface of the inner conductor of the line, in an insulating sleeve. Beyond the outermost torus of the resonator it enters an insulated channel in the inner conductor of the line. Through this channel it runs to the short plate with the coolant feed. One supply of 0 to 8~kV per resonator suffices.

The bias network of this section is an outline, and it requires further research and development before a device is built. For this reason the inductors are not introduced into the analytic solution and do not appear in the finite-difference simulations of Sec.~\ref{sec:fdtd}.

\emph{Self-resonant inductors.} For RF the $N_{w}$ wafers are in series. They divide the laminate voltage $V_{\mathrm{stack}}$ equally. Spacer $n$ is therefore at the voltage $nV_{\mathrm{stack}}/N_{w}$ against the slot face on the port side. Each chain inductor spans two wafers and sees the RF voltage $2V_{\mathrm{stack}}/N_{w}$. The feed inductor, at the end of the chain, sees $V_{\mathrm{stack}}/N_{w}$. At the power rating under rotation $P_{\mathrm{rot}}$ the largest peak RF voltage across the laminate on the lap is about 8~kV at 400~MHz, 4~kV at 800~MHz, and 2.5~kV at 1.3~GHz. An inductor of inductance $L_{\mathrm{ind}}$ and winding resistance $R_{\mathrm{ind}}$ across a fixed RF voltage $V_{\mathrm{ind}}$ carries the wire current $V_{\mathrm{ind}}/\omega L_{\mathrm{ind}}$. It dissipates $V_{\mathrm{ind}}^{2}R_{\mathrm{ind}}/\left( 2\omega^{2}L_{\mathrm{ind}}^{2} \right)$. A low loss therefore calls for a large $L_{\mathrm{ind}}$. The stray capacitance $C_{\mathrm{ind}}$ of the mounted inductor bounds $L_{\mathrm{ind}}$ from above through the self-resonance $f_{\mathrm{sr}} = 1/\left( 2\pi\sqrt{L_{\mathrm{ind}}C_{\mathrm{ind}}} \right)$.

\emph{Form of the inductor.} The azimuthal magnetic field of the line current threads the turns of the inductor and induces a voltage in it. The winding is therefore folded. Two coils with equal numbers of turns lie side by side, and the fluxes that link them cancel. The self-resonance of the mounted inductor is placed about 5\% above $f_{0}$. At $f_{0}$ the inductor then presents a reactive impedance of about 10, 5, and 3 k$\Omega$ at 400~MHz, 800~MHz, and 1.3~GHz. The inductor of the 400~MHz phase shifter has 34 turns and measures about 7~mm by 4.5~mm. Its inductance is 0.36 $\mu$H, with a stray capacitance of 0.40~pF. The coils are wound on a form of aluminum nitride, which carries their heat to the cooled copper.

\emph{Effect on the resonators.} At $f_{0}$ each inductor presents the reactive impedance of its offset self-resonance. The reactive currents of the chains shift the capacitance of each resonator by $-18$~fF. This shift is not in the analytic solution. Its sign and size are known, and it could be included in the same way as the near-field capacitance $C_{\mathrm{nf}}$. Section~\ref{sec:discussion} gives its effect on the three phase shifters. The loss part corresponds to a parallel resistance of about 0.36, 0.18, and 0.11 M$\Omega$ per inductor at 400~MHz, 800~MHz, and 1.3~GHz. At any point of the lap the network dissipates at most 0.10\% of the forward power in all three phase shifters. This raises the insertion loss by less than 0.005~dB. The hottest inductor dissipates about 5, 3, and 2~W.

\emph{Bias response.} The bias load is the parallel capacitance of the wafers, FE and diamond together, $N_{w}^{2}C_{0,i}\left( \varepsilon_{i} + 2\varepsilon_{\mathrm{dia}} \right)$. Here $C_{0,i}$ is the geometric capacitance of the FE of resonator $i$, and $\varepsilon_{i}$ and $\varepsilon_{\mathrm{dia}}$ are the permittivities of the FE and of diamond. The load changes as the permittivity of the FE changes from the low rail to the high rail. For the two resonators at 400~MHz it changes within the range of 1.9 to 2.8 nF. In the other phase shifters this range is 1.2 to 3.2 nF. With the inductors this load forms a resonant circuit. The winding resistance damps it only weakly, so the damping is supplied mainly by the series resistance $R_{\mathrm{sup}}$ of the supply. It is chosen for fast settling at an overshoot below 2\%. This gives about 41 $\Omega$ at 400~MHz, 24 $\Omega$ at 800~MHz, and 18 $\Omega$ at 1.3~GHz. A step of the bias voltage then settles to 1\% within 0.59, 0.28, and 0.15~$\mu$s. The supply must also slew the load: a bias step of 8~kV in 1~$\mu$s into the 2.8 nF of a 400~MHz laminate takes a driver current of about 22 A.

\emph{Phase control.} The bias voltages do not set the output phase by themselves, because the map from voltage to phase moves with the temperature of the FE, with the forward power, and with the errors of the material data of Appendix A. The permittivity falls as the FE warms, by about 1.3 per kelvin at 40~\textdegree{}C and zero bias {[}Eq.~(\ref{eqA:cw}){]}. At fixed bias voltages the phase therefore drifts as the resonators warm. A servo holds the phase. The phase of the output is compared with the master reference in a phase detector, for example a double-balanced mixer, and the error drives the position along the lap. The lap is stored as a map. For each delivered phase the map gives the pair $\left( \varepsilon_{\mathrm{G}},\varepsilon_{\mathrm{P}} \right)$, and the material relations then give the two bias voltages. The single measured phase thus steers a single variable. Since the map is parameterized by the delivered phase, the gain of the loop is the same everywhere on the lap. The servo corrects any error that changes slowly compared with its bandwidth. The bandwidth must exceed the rate of the thermal drift, and it must match the rate of phase change of the application. The settling of the bias network, below 1~$\mu$s, does not limit it. The servo holds a phase only while the permittivities that the phase requires lie inside the reachable range of the bias (Sec.~\ref{sec:authority}).

\section{Discussion}\label{sec:discussion}

\emph{Optimality.} The procedure optimizes the design variables in turn (Sec.~\ref{sec:steps}). This does not prove that the result is a global optimum. Only the half-wave special case of Sec.~\ref{sec:halfwave} has a proven optimum, for equivalent resonators.

The optimum is flat in nearly every variable. In the three phase shifters, a change of $C_{0,\mathrm{G}}$ by 7\% lowers $P_{\mathrm{rot}}/\mathrm{IL}_{\mathrm{a}}$ by less than 1\%, and a change of $\chi$ by 5\% lowers $P_{\mathrm{rot}}$ by less than 3\%. Where the inner radii are free, a change of 1~mm raises $\mathrm{IL}_{\mathrm{a}}$ by about 0.1\% or less. A change of the slot separation by 2\% raises $\mathrm{IL}_{\mathrm{a}}$ by about 1\%. The exception is an increase of the slot separation at 400~MHz. The optimum lies there close to the upper end of the range in which $|W| = 1$, and the loss rises steeply toward this end. The length $l_{\mathrm{short}}$ is set by rule at the smallest value that can be built. A length 2~mm greater, with $d$ and $\chi$ chosen again, lowers $P_{\mathrm{rot}}/\mathrm{IL}_{\mathrm{a}}$ by 1 to 3\%. A length 5~mm greater lowers it by 3 to 6\%.

The complete procedure was tested by a direct search around one design. The design is a 1.3~GHz phase shifter with a line radius of 25.5~mm. Its other inputs are those of the 1.3~GHz example of Sec.~\ref{sec:examples}, whose line radius is 27~mm. Seven quantities were varied together with the Nelder--Mead method \cite{NelderMead65}: the two capacitances $C_{0,\mathrm{G}}$ and $C_{0,\mathrm{P}}$, the slot separation $d$, the two radii $r_{\mathrm{in},i}$, and the two cavity lengths $l_{\mathrm{cav},i}$. The length $l_{\mathrm{short}}$ kept the value of its rule. The capacitance offset and the constraints of Sec.~\ref{sec:constraints} were kept. Each search evaluated 250 designs. One search looked for a greater $P_{\mathrm{rot}}$ at no more insertion loss. It gained 0.3\% in power. This gain is about the tolerance to which the power ratings of the two resonators under rotation are made equal (Sec.~\ref{sec:steps}). The other search looked for less insertion loss at no less $P_{\mathrm{rot}}$. Its gain was below 0.01\%. The search thus found no better design in the neighborhood of the one that the procedure gives, beyond the tolerance of the procedure. It was made for one design, and it cannot exclude a better design far from it.

The radius $a$ of the inner conductor of the coaxial line is an input and is not optimized. The wafer thickness $t_{\mathrm{layer}}$ is set by fabrication and is not optimized. At a given geometric capacitance $C_{0,i}$ and number of wafers $N_{w}$, the temperature rise of the FE across its own thickness does not depend on it.

\begin{figure}[htbp]
\includegraphics[width=0.64\textwidth]{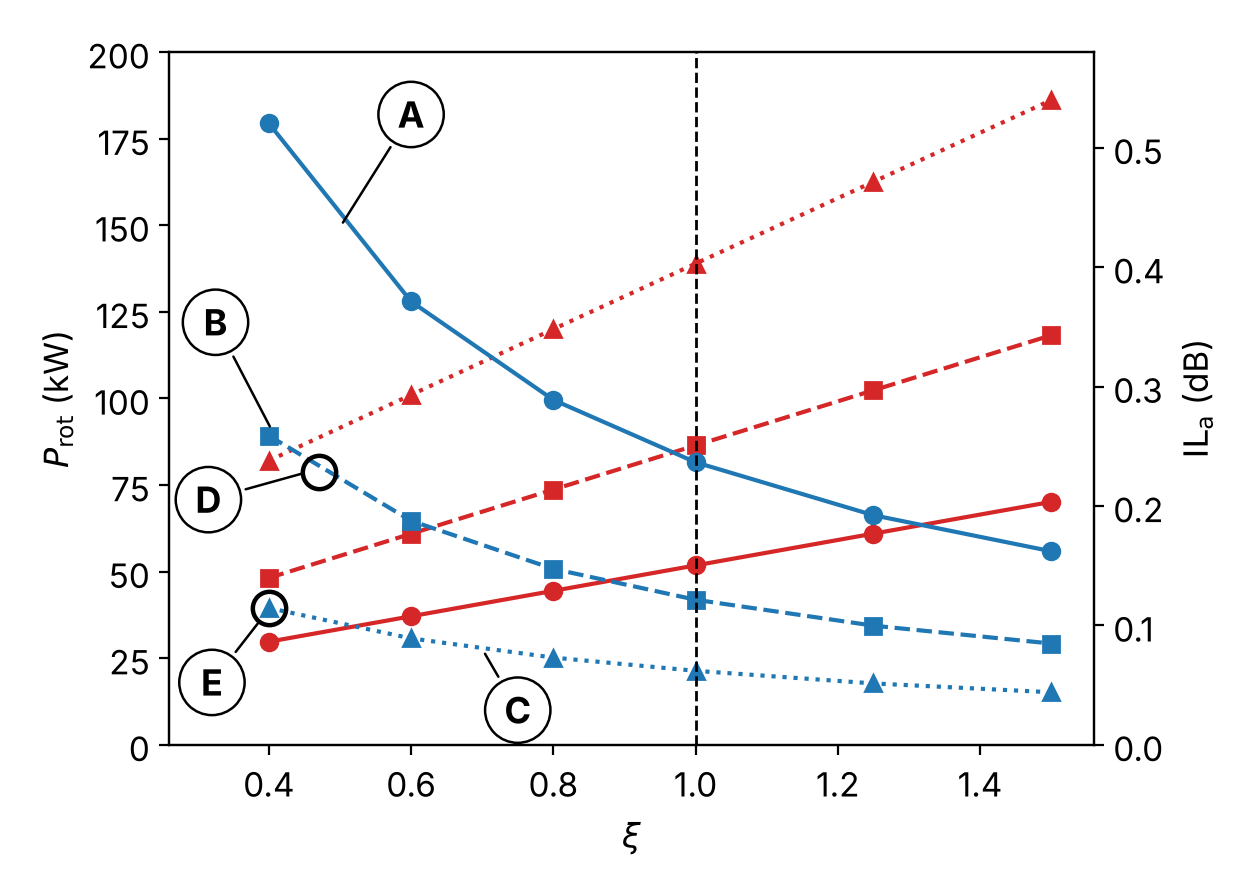}
\caption{\label{fig:tand}Power rating under rotation $P_{\mathrm{rot}}$ (blue, left axis) and phase-averaged insertion loss $\mathrm{IL}_{\mathrm{a}}$ (red, right axis) of the three phase shifters, designs held, against the factor $\xi$ on the FE loss tangent; dashed, $\xi = 1$. A, 400~MHz; B, 800~MHz; C, 1.3~GHz; D, reported value at 800~MHz \cite{Jing15}; E, reported upper bound at 1.3~GHz \cite{Kanareykin26}.}
\end{figure}

\emph{Loss tangent.} The FE loss tangent is the least certain input of the design. The design uses the loss tangent measured at 400~MHz, with its temperature dependence. At other frequencies it uses an assumed rule, the power law $f^{0.783}$ of Eq.~(\ref{eqA:freq}), whose exponent is taken from Ref.~\cite{BenZviTuner25}. The rule is likely to be conservative. The values reported for material of this class at 800~MHz and 1.3~GHz lie at half of its values or below (Appendix A). Figure~\ref{fig:tand} shows the ratings of the three phase shifters with the design held and the loss tangent multiplied by a factor $\xi$, with the reported values marked. The phase-averaged insertion loss $\mathrm{IL}_{\mathrm{a}}$ is linear in $\xi$, and 68 to 74\% of the loss is in the FE. The power rating under rotation $P_{\mathrm{rot}}$ falls somewhat more slowly than $1/\xi$. The winding number stays at $W = -1$ over the whole range of $\xi$. At the reported values the held 800~MHz and 1.3~GHz designs can take nearly twice their power rating at about 60\% of the insertion loss.

At 400~MHz, where the loss is measured, a loss tangent 20\% lower raises the rating by about 20\%, and a loss tangent 20\% higher lowers it by about 15\%. The loss tangent under bias has not been measured, and every loss figure of this paper rests on the zero-bias value (Appendix A).

\emph{Contact resistance.} The power ratings also depend on the thermal resistance $R_{\mathrm{int}}$ of the joint between a wafer and a copper spacer. It does not enter the insertion loss. The value used here, $3 \times 10^{-7}$ m$^{2}$ K/W, is that of an indium solder layer about 30~$\mu$m thick. It requires a joint of high quality, because it includes nothing for the metallized faces of the wafers. A joint with three times this resistance lowers $P_{\mathrm{rot}}$ by about 11\% (Appendix A). The contact resistance of a sample joint should therefore be measured before a phase shifter is built.

\emph{Reachable range.} The bias reaches only a limited range of permittivity, and this range moves with the temperature of the FE (Sec.~\ref{sec:authority}). Below the rating the FE is cooler, and the inlet temperature is raised to keep the low rail within reach (Sec.~\ref{sec:below}). Operation below the rating therefore needs a coolant loop with a controlled inlet temperature. The hot side needs no remedy, since the high rail stays within the reachable range as long as the limit temperature is not exceeded.

\emph{RF field in the ferroelectric.} The maximum field $E_{\mathrm{max}}$ limits the bias alone, and the RF field adds to it in the wafers. At $P_{\mathrm{rot}}$ the peak RF field in the wafers, at the least favorable point of the lap, is 0.95, 0.49, and 0.32~MV/m at 400~MHz, 800~MHz, and 1.3~GHz. This is 4 to 12\% of $E_{\mathrm{max}}$. The sum of the bias field and the RF field is largest at the low rail, in resonator P at 400~MHz, where it reaches 8.8~MV/m. This is well below the bulk dielectric strength of about 20~MV/m \cite{BenZvietal24}.

The RF field also detunes the resonators. By the term $a_{J}\varepsilon(T)^{3}E^{2}$ of Eq.~(\ref{eqA:johnson}), the RF field at $f_{0}$ lowers the effective permittivity by the fraction $a_{J}\varepsilon^{3}E_{1}^{2}/12$. Here $a_{J}$ is the Johnson coefficient of Eq.~(\ref{eqA:johnson}) and $E_{1}$ the peak RF field. The resulting capacitance shift grows linearly with power. It matters most at the zero-bias end of the lap, where the bias cannot compensate it. At $P_{\mathrm{rot}}$ it is at most 0.2\% of the resonator capacitance. The largest shift is $-73$~fF at 400~MHz, $-16$~fF at 800~MHz, and $-4$~fF at 1.3~GHz. Its effect on the insertion loss is small, as shown below.

\emph{Harmonics.} The same modulation of the permittivity generates harmonics \cite{BenZvietal24}. The power in the harmonics is a further loss of the fundamental. The frequency of the cubic term is three times the operating frequency, $3f_{0}$, with an electric-displacement amplitude of at most $6 \times 10^{-4}$ of that at $f_{0}$ over the 400~MHz lap. The TM$_{01}$ cutoff of the line lies above $3f_{0}$ in all three phase shifters. The axially symmetric harmonics therefore travel on the line in its TEM mode only.

Under bias the RF field also generates a second harmonic. With $\varepsilon(T,E)$ of Eq.~(\ref{eqA:johnson}) as the small-signal permittivity at the bias $E_{\mathrm{dc}}$ and $\varepsilon' = \partial\varepsilon/\partial E$ there, a peak RF field $E_{1}$ produces a polarization at $2f_{0}$ of amplitude $\varepsilon_{0}|\varepsilon'|E_{1}^{2}/4$. The wafers of a laminate are in series between the spacers. They act as one current source across the slot at the FE ring. Its current is the polarization current density $\omega\varepsilon_{0}|\varepsilon'|E_{1}^{2}/2$ integrated over the FE ring, $I_{h} = \pi\omega\varepsilon_{0}|\varepsilon'|\int r\,E_{1}^{2}\,dr$, where $E_{1}$ is the field in a wafer at the radius $r$. The harmonic power is $|I_{h}|^{2}\,\mathrm{Re}\,Z_{h}/2$, with $Z_{h}$ the impedance at $2f_{0}$ seen at the ring. This impedance is that of the radial line of the resonator with copper loss. At the opening of the slot, at the radius $a$, the radial line is loaded by the line, the other resonator, and the shorted section of length $l_{\mathrm{short}}$, all at $2f_{0}$.

The harmonic power depends on the termination that the harmonic sees at the input port. With the port matched at $2f_{0}$, the harmonic power at $P_{\mathrm{rot}}$ is 42, 7, and 1~W at 400~MHz, 800~MHz, and 1.3~GHz. These values are $-33$, $-38$, and $-42$~dB relative to the forward power. They raise $\mathrm{IL}_{\mathrm{a}}$ by 0.002~dB or less.

A port that reflects the harmonic changes this result. At certain reflection phases the reflected harmonic forms a resonance at $2f_{0}$ with the device, and the harmonic power rises steeply. On the 400~MHz phase shifter, with a reflection coefficient of magnitude 0.9 at $2f_{0}$, the harmonic power reaches about 650~W. This raises $\mathrm{IL}_{\mathrm{a}}$ by 0.03~dB. The high values occur within about 15\textdegree{} of one phase. The length of the line between the phase shifter and a component that reflects the harmonic should therefore be chosen away from this phase.

\emph{Capacitance offset.} An error of a resonator capacitance changes mainly $\mathrm{IL}_{\mathrm{max}}$, which is the loss at one point of the lap. An added capacitance in P moves its resonance past the low rail, and a reduced capacitance in G moves its resonance past the high rail. The capacitance offset $\delta C = 35$~fF of Sec.~\ref{sec:resonance} is the margin against such an error.

These errors were found by finite-difference simulation of each resonator alone at both rails. At 400~MHz the short plate was included in the simulation of P. The offset acts at the high rail of G and at the low rail of P, where the resonators are resonant. There the finite-difference value less the model value is $+6$~fF in G and $-18$~fF in P at 400~MHz. It is $-3$~fF in G and less than 1~fF in P at 800~MHz. It is $-6$~fF in G and $+34$~fF in P at 1.3~GHz. The last value is about equal to the offset. When these differences are added to the model, $\mathrm{IL}_{\mathrm{max}}$ of the three phase shifters rises by less than 0.001~dB, and the winding number stays at $W = -1$.

At the other rail the differences are larger, except at 400~MHz. In G at its low rail they are below 1~fF, $-23$~fF, and $-45$~fF at 400~MHz, 800~MHz, and 1.3~GHz. In P at its high rail they are $-9$, $+36$, and $+170$~fF. The value of $+170$~fF is five times $\delta C$. This is 0.3\% of the laminate capacitance at that rail. Its cause was not identified. An error of this size in resonator P, applied over the whole lap, lowers $\mathrm{IL}_{\mathrm{max}}$ by 0.004~dB and $\mathrm{IL}_{\mathrm{a}}$ by 0.002~dB, and it leaves $W$ unchanged.

In the analytic solution, errors of 0 and $\pm 35$~fF were applied to the two resonators in all combinations. They change $\mathrm{IL}_{\mathrm{max}}$ by less than 0.001~dB at 400~MHz, less than 0.002~dB at 800~MHz, and less than 0.005~dB at 1.3~GHz. They change $\mathrm{IL}_{\mathrm{a}}$ by less than 1\% in all three phase shifters. The winding number stays at $W = -1$.

\emph{Correction after a simulation.} The program proposes the dimensions of a phase shifter. The user can then simulate the complete device with an electromagnetic code. The input port is placed half a wavelength in front of the slot center of G, where the reflection phase is the same as at the slot center. For this simulation the program lists four settings of the permittivities of the two resonators, with the insertion loss and the reflection phase that it predicts at each. The copper losses move the reflection phase. The program therefore gives the values for copper with its losses and for lossless conductors, and the user compares with those of his simulation.

When the simulation agrees with the prediction, as in Sec.~\ref{sec:fdtd}, the design is complete.

A large discrepancy is attributed to an error of the resonator capacitances that exceeds the offset. The user enters the four simulated phases into the program. The program finds the capacitance error of each resonator at which the analytic solution gives these phases. Two errors must explain four phases, and this tests the attribution. The program then changes one dimension of each resonator to compensate for its error. This is the cavity length, or the radius $r_{\mathrm{in},i}$ where the cavity is the slot itself. The user simulates the device again with the corrected dimensions.

Two further terms are known in sign and size and are not in the analytic solution. The first is the inductive shunt of the inductors of the bias network, $-18$~fF at every resonator (Sec.~\ref{sec:bias}). It depends on the bias network, which is laid out after the resonators. The second is the detuning by the RF field itself, described above. It is proportional to the forward power, so a design that included it would be correct at one power only. The two terms were applied to the three phase shifters as built. The shift by the RF field was taken at its value at each point of the lap. At 400~MHz the two terms together reach $-91$~fF in resonator G, which is more than the offset. Their effect is still small. At $P_{\mathrm{rot}}$ they raise $\mathrm{IL}_{\mathrm{max}}$ of the 400~MHz phase shifter by 0.003~dB. They do not raise it at 800~MHz and 1.3~GHz. $\mathrm{IL}_{\mathrm{a}}$ and the winding number $W$ are unchanged.

\emph{The line impedance.} With the line radius as an input and the outer radius at the TE$_{11}$ margin, the line impedance is a result of the design (Table~\ref{tab:build}). This has a practical cost. At 400~MHz the outer conductor of the line is 338~mm in diameter. Each device also needs a transition to the line of the RF system, outside the device. For a 50 $\Omega$ system the impedance ratio is about 1.4:1 at 400~MHz, 1:1.4 at 800~MHz, and 1:2.1 at 1.3~GHz.

\emph{Accuracy of the approach.} The design procedure of this paper is an approximate analytic approach, and its approximations are stated where they are made. Its electromagnetic accuracy was tested on complete devices. The analytic solution agrees with finite-difference simulation of the complete 800~MHz and 1.3~GHz phase shifters (Sec.~\ref{sec:fdtd}). The thermal side of the ratings is checked by refining the mesh of the same conduction solution (Sec.~\ref{sec:chain}). The verification of the electromagnetic solution rests on these two simulations of complete devices.

\section{Code availability}\label{sec:code}

The design procedure of this paper is implemented in a standalone Python program. The program applies the procedure as described, from the inputs and the designer's choices to the list of dimensions, the ratings, and drawings of the device. When the user has simulated a finished design, the program can also correct its dimensions from the simulated reflection phases (Sec.~\ref{sec:discussion}). The material data of Appendix A form a replaceable module. The program is deposited on Zenodo \cite{EPSdesign}. The finite-difference checks of Sec.~\ref{sec:fdtd} can be repeated on the finished designs with commercial electromagnetic simulation software. The design program and the finite-difference solver of Sec.~\ref{sec:fdtd} were written with AI coding assistants (Claude, Anthropic) under the author's direction, and their results were verified as described in Secs.~\ref{sec:chain} and \ref{sec:fdtd}. All figures are plots and drawings rendered by plotting scripts from computed data or from the design dimensions; none is a generated image.

\section{Summary}\label{sec:summary}

A continuous-wave endless phase shifter of high power, high speed, and low loss was designed in detail in this paper. It is a reflection phase shifter with two resonators tuned by ferroelectric capacitors. A closed loop of the two bias voltages advances the phase without bound (Sec.~\ref{sec:circuit}). A freely available standalone program designs such a phase shifter for another frequency or specification (Sec.~\ref{sec:code}). The inputs of the program are the frequency, the inlet temperature, the FE material, the maximum bias field, the TE$_{11}$ margin, the coolant bore diameter, and the radius $a$ of the inner conductor of the line. The designer makes three choices during the design. They set the limit temperature of the FE, the number of wafers per laminate, and the geometric capacitance of resonator G. Together they trade the power rating against the insertion loss. A complete physical design of the phase shifter is then specified by six more variables, the design variables (Sec.~\ref{sec:variables}). The program determines all six design variables in a sequence of optimization steps. The other dimensions follow from them by rule. The electromagnetic model, the thermal model, and the coolant flow are combined in one self-consistent calculation (Secs.~\ref{sec:branch} to \ref{sec:determination}).

The worked examples at 400~MHz, 800~MHz, and 1.3~GHz are rated at 82, 42, and 21~kW under continuous rotation of the phase, with phase-averaged insertion losses of 0.15, 0.25, and 0.40~dB (Table~\ref{tab:ratings}). When a single phase is held until the temperatures settle, the power ratings are 38, 18, and 9~kW. The complete 800~MHz and 1.3~GHz phase shifters were simulated by finite differences at four commands each, with every wafer and spacer of the laminates in the mesh. The simulation reproduces the insertion loss of the analytic solution within 0.2\% at 800~MHz and within 1.3\% at 1.3~GHz, when both compute the copper loss in the same way. The design program includes the effect of the copper loss on the currents, and its insertion loss is lower than the simulated one by at most 1.3\% and 2.3\%. The simulation reproduces the phase within 0.3\textdegree{}, except 1.2\textdegree{} at one command (Sec.~\ref{sec:fdtd}). Below the rating, raising the inlet temperature as the power falls keeps the phase shifter endless at every power down to zero (Sec.~\ref{sec:below}). When the loss tangent of the ferroelectric is varied with the designs held, the insertion loss follows it linearly, and the power rating falls somewhat less steeply than its inverse (Sec.~\ref{sec:discussion}).

Several results follow from the analytic theory itself. In the ideal model of two equivalent resonators, the coupling to the line at which the insertion loss is lowest is found in closed form (Sec.~\ref{sec:branch}). In phase range per decibel of insertion loss, the two-resonator phase shifter of this model exceeds the single-resonator phase shifter at its best by a factor of 1.5 (Sec.~\ref{sec:halfwave}). The detailed resonator model rests on the field solution and the dimensions alone (Sec.~\ref{sec:pi}). The approximate analytic solution was compared with the finite-difference simulation of two complete devices (Sec.~\ref{sec:fdtd}).

The new features of the construction are the following. The resonators are cavities inside the inner conductor of the coaxial line, each under a circumferential slot bridged by its laminate (Sec.~\ref{sec:geometry}). Each ferroelectric ring has diamond rings beside it, which carry its heat along the laminate to the cooled copper (Sec.~\ref{sec:geometry4}).

Every wafer receives its bias through chains of folded self-resonant inductors (Sec.~\ref{sec:bias}). The bias network is an outline. In the three examples its estimated settling time is below 1~$\mu$s, given a bias driver that can change its voltage on that time scale, and its loss is at most 0.10\% of the forward power.

\begin{acknowledgments}

During the research and the preparation of this paper (from August through December 2026) the author used Claude Opus 5 and Claude Fable 5 series models (Anthropic) as AI assistants, directed through interactive sessions in which the author specified each design question, computation, and edit, and ruled on every design decision. The assistants helped survey the literature, develop and program the design program of Sec.~\ref{sec:code} and the finite-difference solver of Sec.~\ref{sec:fdtd}, run optimizations and simulations, and draft text. The AI tools are not authors; the author takes full responsibility for the scientific accuracy, validity, and integrity of all content of this publication.

\end{acknowledgments}

\appendix
\section{Materials and engineering data}\label{app:A}

This appendix gives every material property and engineering value used in the design, with its validity range and its source. Four materials have an electromagnetic or thermal function: the ferroelectric, the diamond of the rings, OFHC copper, and the coolant water. The engineering data of Sec.~\ref{sec:variables} follow in Appendix A 6.

\subsection{Physical constants}

The vacuum permittivity is $\varepsilon_{0} = 8.854 \times 10^{-12}$ F/m and the vacuum permeability is $\mu_{0} = 4\pi \times 10^{-7}$ H/m. The speed of light $c = 1/\sqrt{\mu_{0}\varepsilon_{0}}$ and the wave impedance $\eta_{0} = \sqrt{\mu_{0}/\varepsilon_{0}}$ follow.

\subsection{The ferroelectric: BST-Mg}

\emph{Source.} Barium strontium titanate with magnesium-based additives, measured at 400~MHz by Euclid Techlabs in 2023 \cite{Euclid23}. Because that report is unpublished, Table~\ref{tab:bstdata} reproduces the data used here, in the form in which they enter this paper. Temperatures are in degrees Celsius unless a kelvin symbol is used; fields are in V/m.

\begin{table}[htbp]
\caption{\label{tab:bstdata}BST-Mg data of the 400~MHz measurement \cite{Euclid23}.}
\begin{ruledtabular}
\begin{tabular}{p{4.6cm} p{8.2cm} p{2.6cm}}
\tleft{Quantity} & \tleft{Form or value} & \tleft{Range} \\
\hline
\tleft{permittivity, zero bias} & \tleft{Curie--Weiss, $C_{\mathrm{CW}} = 15962$~K, $T_{\mathrm{CW}} = 202.6$~K} & \tleft{10 to 50~\textdegree{}C} \\
\tleft{loss tangent at 400~MHz, zero bias} & \tleft{$5 \times 10^{-7}\,T^{2} - 5 \times 10^{-5}\,T + 2.2 \times 10^{-3}$ ($T$ in \textdegree{}C)} & \tleft{10 to 50~\textdegree{}C} \\
\tleft{permittivity under bias} & \tleft{130 at zero bias, 96.4 at 8~MV/m} & \tleft{one point, 50~\textdegree{}C} \\
\end{tabular}
\end{ruledtabular}
\end{table}

\emph{Permittivity, unbiased.} The temperature dependence is Curie--Weiss \cite{LinesGlass77},
\begin{equation}
\begin{aligned}
\varepsilon(T) &= \frac{C_{\mathrm{CW}}}{T_{K} - T_{\mathrm{CW}}}, \\
C_{\mathrm{CW}} &= 15962\ \text{K}, \\
T_{\mathrm{CW}} &= 202.6\ \text{K},
\end{aligned}
\label{eqA:cw}
\end{equation}
with $T_{K} = T + 273.15$ the absolute temperature and $T_{\mathrm{CW}}$ the Curie--Weiss temperature. The measurement report \cite{Euclid23} also gives a quadratic fit to the same data. That fit turns upward above 61~\textdegree{}C, so it cannot be used to extrapolate. The Curie--Weiss form is therefore used throughout. Representative values: $\varepsilon(14\,^{\circ}\text{C}) = 188.79$, $\varepsilon(40\,^{\circ}\text{C}) = 144.39$, $\varepsilon(50\,^{\circ}\text{C}) = 132.41$. The slope at 40~\textdegree{}C is $-1.31$ per kelvin, or $-0.9$\% per kelvin; this is the mechanism behind the reachable range of Sec.~\ref{sec:authority}.

\emph{Permittivity under bias.} The field dependence follows the empirical relation of Johnson \cite{Johnson62}, consistent with Landau--Ginzburg--Devonshire theory \cite{Devonshire49,LinesGlass77} in the paraelectric phase but not derived from it,
\begin{equation}
\begin{aligned}
\varepsilon(T,E) &= \frac{\varepsilon(T)}{\left[ 1 + a_{J}\,\varepsilon(T)^{3}E^{2} \right]^{1/3}}, \\
a_{J} &= 1.033 \times 10^{-20}\ \text{m}^{2}/\text{V}^{2}.
\end{aligned}
\label{eqA:johnson}
\end{equation}

The Johnson coefficient $a_{J}$ is calibrated on the single bias point of the measurement report \cite{Euclid23}, at 50~\textdegree{}C, quoted as $\varepsilon$ falling from 130 to 96.4 at 8~MV/m. Equation~(\ref{eqA:cw}) gives $\varepsilon(50\,^{\circ}\text{C}) = 132.41$ rather than 130. The measured zero-bias value and Eq.~(\ref{eqA:cw}) thus differ by about two permittivity units at 50~\textdegree{}C. The consequence is an uncertainty of about 5\% in $a_{J}$ and of up to 1.5\% in $\varepsilon$ at the full bias field. The field 8~MV/m is the upper end of the calibration; the maximum bias field $E_{\mathrm{max}}$ of a design is an input (Sec.~\ref{sec:variables}). The wafers of a laminate are driven in parallel, so $E_{\mathrm{max}}$ is a per-wafer limit: 8~kV per wafer at the wafer thickness $t_{\mathrm{layer}} = 1$~mm. At 40~\textdegree{}C the reachable range is 144.39 down to 100.22; at 14~\textdegree{}C it is 188.79 down to 107.29.

\emph{Loss tangent.} Below 50~\textdegree{}C the measured quadratic applies \cite{Euclid23},
\begin{equation}
\tan\delta(T) = 5 \times 10^{-7}\,T^{2} - 5 \times 10^{-5}\,T + 2.2 \times 10^{-3},\quad\quad T \leq 50\,^{\circ}\text{C},
\label{eqA:tdquad}
\end{equation}
which has its vertex at exactly 50~\textdegree{}C, where $\tan\delta = 9.50 \times 10^{-4}$. Values: $1.60 \times 10^{-3}$ at 14~\textdegree{}C and $1.00 \times 10^{-3}$ at 40~\textdegree{}C. The measured data stop at 50~\textdegree{}C, and the quadratic is not extrapolated: it would turn upward beyond its vertex without support from data. The procedure therefore admits a limit temperature $T_{\mathrm{lim}} \leq$ 50~\textdegree{}C only, and every design and every grid of this paper lies in this range.

\emph{Temperature derivative.} Over the measured range $d\tan\delta/dT = 10^{-6}\,T - 5 \times 10^{-5}$ per kelvin, negative below 50~\textdegree{}C and zero at the vertex. The loop gains of Sec.~\ref{sec:chain} use this derivative; on this branch the loss path is stabilizing. The vertex of the quadratic lies at the edge of the data, so the slope near 45 to 50~\textdegree{}C rests on the form of the fit rather than on a measured slope.

\emph{Frequency rule.} The loss tangent of Eq.~(\ref{eqA:tdquad}) and its temperature dependence are measured at 400~MHz. The design at any other frequency needs a rule, and the rule is a material datum of this appendix, replaceable by a measured table when one exists. The rule used here is a power law with the exponent of Ref.~\cite{BenZviTuner25},
\begin{equation}
\begin{aligned}
\tan\delta(T,f) &= \tan\delta(T)\left( \frac{f}{f_{\mathrm{ref}}} \right)^{0.783}, \\
f_{\mathrm{ref}} &= 400\ \text{MHz}.
\end{aligned}
\label{eqA:freq}
\end{equation}

The exponent is a rule adopted for the design, not a fit to measurements of this material away from 400~MHz, and its use at any other frequency is an extrapolation. The design program accepts the user's own loss tangent at the operating frequency, with its temperature slope, in place of the rule, and the user's own Curie--Weiss and Johnson constants in place of those of this appendix. Few values are reported above 400~MHz for material of this class. They lie below the rule. Near 800~MHz, at 39.6~\textdegree{}C, the reported value is about $8 \times 10^{-4}$ \cite{Jing15}, and Eq.~(\ref{eqA:freq}) gives $1.7 \times 10^{-3}$. At 1.3~GHz the reported value is below $10^{-3}$ \cite{Kanareykin26}, and Eq.~(\ref{eqA:freq}) gives $2.5 \times 10^{-3}$. The loss figures above 400~MHz are therefore likely to be conservative. At the reported values the power ratings under rotation at 800~MHz and 1.3~GHz would be nearly twice those quoted (Sec.~\ref{sec:discussion}). The permittivity is taken frequency-independent over the same range.

\emph{Validity.} The loss model holds from 10 to 50~\textdegree{}C. This is the range of the measurement. It gives the loss at zero bias. The contribution of the bias to the loss tangent has not been measured. This measurement is the principal open experimental item (Sec.~\ref{sec:discussion}).

\emph{Thermal conductivity.} $\lambda_{\mathrm{FE}} = 7.02$~W/(m K), the value reported by Euclid Techlabs \cite{Kanareykin20}. It sets the temperature rise across the thickness of a wafer. The thermal model of Sec.~\ref{sec:chain} uses this value.

\subsection{Diamond}

\emph{Grade.} Polycrystalline chemical-vapor-deposited (CVD) diamond, microwave or optical grade, not thermal grade, which has a higher loss tangent. Table~\ref{tab:diamond} gives the three constants used. The diamond constants are typical values for this grade.

\begin{table}[htbp]
\caption{\label{tab:diamond}Diamond properties.}
\begin{ruledtabular}
\begin{tabular}{p{5.2cm} c p{6.6cm}}
\tleft{Property} & Design value & \tleft{Note} \\
\hline
\tleft{relative permittivity $\varepsilon_{\mathrm{dia}}$} & 5.7 & \tleft{polycrystalline CVD diamond at 22~GHz \cite{LeFloch11}} \\
\tleft{loss tangent $\tan\delta_{\mathrm{dia}}$, design value} & $1 \times 10^{-4}$ & \tleft{conservative bound, ten times the diamond supplier's design value of $1 \times 10^{-5}$; used in every rating and loss figure of this paper} \\
\tleft{thermal conductivity $\lambda_{\mathrm{dia}}$} & 1500~W/(m K) & \tleft{within the range 1000--2200~W/(m K) of polycrystalline CVD diamond \cite{Balmer09}} \\
\end{tabular}
\end{ruledtabular}
\end{table}

No temperature or frequency dependence is adopted for any of the three (the frequency exponent of the diamond loss tangent is 0). The bound $1 \times 10^{-4}$ is the design basis, so the ratings do not depend on the optimistic value being confirmed.

\emph{Dissipation in the diamond.} The FE ring and the two diamond rings of a wafer lie side by side between the same two copper faces. The axial electric field is therefore the same in the FE and in the diamond, $E_{z} = V/t_{\mathrm{layer}}$, where $V$ is the voltage across the wafer. Only the displacement field differs. The diamond dissipation relative to that of the FE is then $\varepsilon_{\mathrm{dia}}\tan\delta_{\mathrm{dia}}A_{\mathrm{dia}}/( \varepsilon_{\mathrm{FE}}\tan\delta_{\mathrm{FE}}A_{\mathrm{FE}} )$. Here $\varepsilon_{\mathrm{FE}}$ and $\tan\delta_{\mathrm{FE}}$ are the permittivity and loss tangent of the FE. The ratio is about 1\% at the bound at 400~MHz, and 1.1\% at the low rail at 40~\textdegree{}C. The role of the diamond is thermal. It is the path of high conductivity along the laminate, from the spacers to the slot faces.

\subsection{Copper}

Oxygen-free high-conductivity (OFHC) copper. The electrical values are those of the International Annealed Copper Standard \cite{IEC60028}. The resistivity is $\rho_{\mathrm{Cu}}(T) = \rho_{20}[ 1 + \alpha_{\mathrm{Cu}}( T - 20\,^{\circ}\text{C} ) ]$ with $\rho_{20} = 1.72 \times 10^{-8}\ \Omega$ m and $\alpha_{\mathrm{Cu}} = 0.00393$~K$^{-1}$. The line uses the fixed conductivity $\sigma_{\mathrm{Cu}} = 5.8 \times 10^{7}$ S/m, which is $1/\rho_{\mathrm{Cu}}$ at 20.6~\textdegree{}C. The thermal conductivity is $\lambda_{\mathrm{Cu}} = 390$~W/(m K), taken uniform \cite{AurubisC101}. The surface resistance and the skin depth at the frequency $f$ follow as $R_{s} = \sqrt{\pi f\mu_{0}\rho_{\mathrm{Cu}}}$ and $\delta_{s} = \sqrt{\rho_{\mathrm{Cu}}/\left( \pi f\mu_{0} \right)}$; at 400~MHz and 20.6~\textdegree{}C, $R_{s} = 5.218$~m$\Omega$ and $\delta_{s} = 3.30$~$\mu$m. Where the temperature enters (Secs.~\ref{sec:qcu} and \ref{sec:tin}) the resonators use $\rho_{\mathrm{Cu}}$ at $T_{\mathrm{lim}}$ and the line uses the fixed conductivity.

\subsection{Coolant water}

The water properties are functions of the temperature $T$ in \textdegree{}C. The density is that of the Kell equation \cite{Kell75}. It holds to $10^{-3}$\% from 0 to 100~\textdegree{}C. The dynamic viscosity has the Vogel form \cite{Vogel21}, $\mu_{w} = 2.414 \times 10^{-5} \times 10^{247.8/(T + 133.15)}$ Pa s. It holds within 2.5\% from 0 to 370~\textdegree{}C. The thermal conductivity is the quadratic $\lambda_{w} = 0.5706 + 1.756 \times 10^{-3}\,T - 6.46 \times 10^{-6}\,T^{2}$ W/(m K). The specific heat is the quadratic $c_{p} = 4191.56 - 0.65556\,T + 8.8889 \times 10^{-3}\,T^{2}$ J/(kg K). Between 14 and 50~\textdegree{}C the two quadratics are within 1.2\% and 0.13\% of the reference formulations \cite{Huber12,WagnerPruss02}. The film coefficient computed with these fits is within 0.8\% of its value with the reference properties. The Prandtl number and the kinematic viscosity follow from these. The film coefficient is the Dittus--Boelter form \cite{DittusBoelter30}, $\mathrm{Nu} = 0.023\,\mathrm{Re}^{0.8}\mathrm{Pr}^{0.4}$, with $\mathrm{Nu}$, $\mathrm{Re}$, and $\mathrm{Pr}$ the Nusselt, Reynolds, and Prandtl numbers, evaluated at the inlet temperature in the ratings of this paper (Sec.~\ref{sec:tin}). The adopted inlet temperature is 14~\textdegree{}C.

\subsection{Engineering data}

The engineering data are values set by fabrication practice (Sec.~\ref{sec:variables}). None of them is a measured property. Their values are:

\begin{itemize}\setlength{\itemsep}{0pt}
\item
  $g_{\mathrm{Cu}} = 2$~mm, the minimum copper wall;
\item
  $g_{\mathrm{cav}} = 2$~mm, the minimum radial gap of a cavity that is longer than its slot;
\item
  $w_{\mathrm{min}} = 0.5$~mm, the minimum width of the FE ring;
\item
  $g_{\mathrm{ww}} = 1$~mm, the minimum separation of two water channels;
\item
  $t_{\mathrm{spc},\mathrm{min}} = 0.125$~mm, the minimum spacer thickness;
\item
  $t_{\mathrm{layer}} = 1.00$~mm, the wafer thickness;
\item
  $R_{\mathrm{int}} = 3 \times 10^{-7}$ m$^{2}$ K/W, the contact resistance of each wafer--spacer interface;
\item
  $v_{\mathrm{cap}} = 3$~m/s, the maximum coolant velocity in the bore tori;
\item
  $v_{\mathrm{run}} = 6$~m/s, the coolant velocity in the straight supply and return bores.
\end{itemize}

The wall $g_{\mathrm{Cu}}$ applies between a coolant bore and any vacuum void or the coaxial line. The clearance between the slot of P and the short plate has the same value (Sec.~\ref{sec:steps}). The gap $g_{\mathrm{cav}}$ is not set by fabrication. It keeps the copper quality factor of a cavity from falling at a narrow gap (Sec.~\ref{sec:qcu}). The velocity $v_{\mathrm{cap}}$ lies below the lowest velocity of the bends of Ref.~\cite{Sharma02}. The velocity $v_{\mathrm{run}}$ rests on the operating experience of Ref.~\cite{Sharma02} (Sec.~\ref{sec:coolant}).

The contact resistance $R_{\mathrm{int}}$ enters the conduction solution as a resistance in series with the axial conduction across each interface. It is a requirement on the joint. The wafers are joined to the spacers by a metallurgical joint. The wafer faces are metallized and soldered or brazed to the copper. The value of $R_{\mathrm{int}}$ is the bulk resistance of an indium solder layer about 30~$\mu$m thick, from the measured increase of $3 \times 10^{-7}$ m$^{2}$ K/W (0.003~\textdegree{}C cm$^{2}$/W) per 30~$\mu$m of indium \cite{Deppisch06}. This value leaves no allowance for the two metallized interfaces.

The rating depends strongly on $R_{\mathrm{int}}$. The power rating under rotation $P_{\mathrm{rot}}$ was computed for other values of $R_{\mathrm{int}}$, with the designs of the three phase shifters held. At $R_{\mathrm{int}} = 1 \times 10^{-6}$ m$^{2}$ K/W, about three times the design value, $P_{\mathrm{rot}}$ is 11\% lower. At $5 \times 10^{-6}$ m$^{2}$ K/W it is 45\% lower. At $1 \times 10^{-7}$ m$^{2}$ K/W it is 3 to 4\% higher.

The minimum width $w_{\mathrm{min}} = 0.5$~mm is a ring width that a ceramic shop can produce, at a higher cost than wider rings. It is set low so that the ridge and the balanced family are searched over a wide range of ring widths; no final ring of the three phase shifters reaches it.

\section{Glossary of symbols}\label{app:B}

The symbols of the paper are listed by topic in the order of their first use, with the section in which each is defined. The subscript $i$ names a resonator, $i$ = G or P, and a quantity written once with $i$ stands for both. A prime marks a quantity transformed to another reference plane. The subscripts FE, dia, and Cu refer to the ferroelectric, the diamond, and the copper; lam to the laminate, cav to the cavity, in and oc to the inner and outer conductors of the cavity, slot to the slot, lim to the limit temperature, rot and dwell to the two power ratings.

\subsection{Coaxial line, structure, and specifications}

{\small
\glossrule\glossrule
\glossrow{Symbol}{Meaning}{Unit}{Section}\glossrule
\glossrow{$a$}{inner radius of the coaxial line (radius of its inner conductor)}{m}{II A}
\glossrow{$b$}{outer radius of the coaxial line}{m}{II A}
\glossrow{$Z_{0}$}{characteristic impedance of the coaxial line}{$\Omega$}{II A}
\glossrow{$d$}{separation of the two slot centers}{m}{II A}
\glossrow{$l_{\mathrm{short}}$}{length from the slot center of P to the short}{m}{II A}
\glossrow{$E_{\mathrm{max}}$}{maximum bias field}{V/m}{II B}
\glossrow{$f_{0}$}{operating frequency}{Hz}{II B}
\glossrow{$\lambda$}{free-space wavelength}{m}{II C}
\glossrow{$r_{\mathrm{in},i}$}{radius of the inner conductor of the cavity of resonator $i$}{m}{III A}
\glossrow{$r_{\mathrm{oc},i}$}{radius of the outer conductor of the cavity of resonator $i$}{m}{III A}
\glossrow{$l_{\mathrm{cav},i}$}{cavity length of resonator $i$}{m}{III A}
\glossrow{$w_{\mathrm{slot},i}$}{slot width of resonator $i$}{m}{III A}
\glossrow{$\beta$}{free-space wavenumber, $2\pi f_{0}/c$}{1/m}{III A}
\glossrow{$t_{\mathrm{septum}}$}{length of the copper septum between the two cavities}{m}{III A}
\glossrow{$D_{B}$}{diameter of a bore torus}{m}{III A}
\glossrow{$m_{11}$}{TE$_{11}$ margin of the line, $f_{c}/f_{0}$}{---}{III B}
\glossrow{$f_{c}$}{cutoff frequency of the TE$_{11}$ mode of the coaxial line}{Hz}{III B}
\glossrow{$T_{\mathrm{in}}$}{coolant inlet temperature}{\textdegree{}C}{III B}
\glossrow{$g_{\mathrm{cav}}$}{minimum radial gap between the inner and the outer conductor of a cavity}{m}{III B}
\glossrow{$g_{\mathrm{Cu}}$}{minimum copper wall between a coolant bore and any other surface}{m}{III B}
\glossrow{$w_{\mathrm{min}}$}{minimum radial width of the FE ring}{m}{III B}
\glossrow{$t_{\mathrm{spc},\mathrm{min}}$}{minimum spacer thickness}{m}{III B}
\glossrow{$g_{\mathrm{ww}}$}{minimum separation of two water channels}{m}{III B}
\glossrow{$t_{\mathrm{layer}}$}{wafer thickness}{m}{III B}
\glossrow{$R_{\mathrm{int}}$}{contact thermal resistance of a wafer--spacer interface}{m$^{2}$ K/W}{III B}
\glossrow{$v_{\mathrm{cap}}$}{maximum coolant velocity in the bore tori}{m/s}{III B}
\glossrow{$v_{\mathrm{run}}$}{coolant velocity in the supply and return bores}{m/s}{III B}
\glossrow{$n_{\mathrm{bores}}$}{number of supply bores}{---}{III B}
\glossrow{$T_{\mathrm{lim}}$}{limit temperature of the FE}{\textdegree{}C}{III B}
\glossrow{$N_{w}$}{number of FE wafers per laminate}{---}{III B}
\glossrow{$r_{c}$}{center radius of the ring set}{m}{III B}
\glossrow{$r_{\mathrm{oc}}$}{radius of the outer conductor of a cavity that is longer than its slot}{m}{III C}
\glossrow{$\omega$}{angular frequency, $2\pi f_{0}$}{rad/s}{IV C}
\glossrow{$l_{\mathrm{oc},i}$}{length of the outer conductor of the cavity beyond each slot edge, $(l_{\mathrm{cav},i} - w_{\mathrm{slot},i})/2$}{m}{V C}
\glossrow{$\delta C$}{capacitance offset added between the resonator terminals in the design, a fixed constant}{F}{V G}
\glossrow{$\gamma$}{propagation constant of the coaxial line, $\alpha + j\beta$}{1/m}{VI A}
\glossrow{$\alpha$}{attenuation constant of the coaxial line}{1/m}{VI A}
\glossrow{$R_{s,\mathrm{line}}$}{surface resistance of the copper of the line}{$\Omega$}{VI A}
\glossrow{$z_{\mathrm{line}}$}{normalized characteristic impedance of the line with its copper loss}{---}{VI A}
\glossrow{$\Delta T_{r}$}{rail margin: the low rail is the full-bias permittivity at this interval below $T_{\mathrm{lim}}$}{K}{VI D}
\glossrow{$r_{s}$}{radius of the supply-bore centers about the axis}{m}{VII A}
\glossrow{$D_{r}$}{diameter of the axial return bore}{m}{VII A}
\glossrow{$D_{s}$}{diameter of a supply bore}{m}{VII A}
\glossrow{$a_{\mathrm{min}}$}{smallest line radius at which the cavity exists with its cooling bores}{m}{VII A}
\glossrow{$t_{\mathrm{septum},\mathrm{min}}$}{minimum septum length}{m}{VIII A}
\glossrow{$z_{o,i}$}{axial distance of the center of the outermost bore torus of resonator $i$ from its slot center}{m}{VIII A}
\glossrule\glossrule}

\subsection{Laminate and radial lines}

{\small
\glossrule\glossrule
\glossrow{Symbol}{Meaning}{Unit}{Section}\glossrule
\glossrow{$C_{\mathrm{lam},i}$}{capacitance of the laminate of resonator $i$}{F}{III A}
\glossrow{$w_{\mathrm{FE},i}$}{radial width of the FE ring of resonator $i$}{m}{III A}
\glossrow{$C_{0,i}$}{geometric capacitance: FE capacitance of resonator $i$ per unit permittivity}{F}{III B}
\glossrow{$w_{\mathrm{dia},i}$}{radial width of each diamond ring of resonator $i$}{m}{III B}
\glossrow{$t_{\mathrm{spc},i}$}{spacer thickness of resonator $i$}{m}{III B}
\glossrow{$r_{I}$}{inner rim radius of the laminate}{m}{IV A}
\glossrow{$r_{O}$}{outer rim radius of the laminate}{m}{IV A}
\glossrow{$t_{\mathrm{opt},i}$}{spacer thickness that minimizes the peak FE temperature rise}{m}{IV A}
\glossrow{$A_{\mathrm{FE},i}$}{single-face area of the FE ring}{m$^{2}$}{IV B}
\glossrow{$A_{\mathrm{dia},i}$}{single-face area of the two diamond rings}{m$^{2}$}{IV B}
\glossrow{$C_{\mathrm{dia},i}$}{diamond part of $C_{\mathrm{lam},i}$}{F}{IV B}
\glossrow{$t_{g}$}{axial gap of a radial line}{m}{IV C}
\glossrow{$Z'$}{series impedance of a radial line per unit radius}{$\Omega$/m}{IV C}
\glossrow{$Y'$}{shunt admittance of a radial line per unit radius}{S/m}{IV C}
\glossrow{$z_{g}$}{series impedance coefficient of a gap}{$\Omega$}{IV C}
\glossrow{$C_{g}$}{shunt capacitance coefficient of a gap}{F/m$^{2}$}{IV C}
\glossrow{$\gamma_{r}$}{radial propagation constant}{1/m}{IV C}
\glossrow{$k_{r}$}{radial wavenumber}{1/m}{IV C}
\glossrow{$J_{0}, J_{1}$}{Bessel functions of the first kind, orders 0 and 1}{---}{IV C}
\glossrow{$Y_{0}, Y_{1}$}{Bessel functions of the second kind, orders 0 and 1}{---}{IV C}
\glossrow{$Z_{m}$}{2 $\times$ 2 open-circuit impedance matrix of one gap}{$\Omega$}{IV C}
\glossrow{$Z_{\mathrm{stack}}$}{2 $\times$ 2 impedance matrix of the $N_{w}$ gaps of the laminate in series}{$\Omega$}{IV C}
\glossrow{$\varepsilon_{n}$}{permittivity of wafer $n$ of the laminate; in Sec. VII C its effective value at the settled temperature field}{---}{IV C}
\glossrow{$r_{1}$}{inner radius of a radial current path}{m}{IV D}
\glossrow{$r_{2}$}{outer radius of a radial current path}{m}{IV D}
\glossrow{$r_{x}$}{mean radius at which the current crosses the gap}{m}{IV D}
\glossrow{$\kappa$}{meander coefficient of the T-network}{---}{IV D}
\glossrow{$u(r)$}{fraction of the inner-rim current still radial at $r$}{---}{IV D}
\glossrow{$I_{I}, I_{O}$}{currents entering a gap at its inner and outer rims}{A}{IV D}
\glossrow{$Z_{11}, Z_{22}, Z_{12}$}{open-circuit impedances of one gap}{$\Omega$}{IV D}
\glossrow{$Z_{\mathrm{cs},i}$}{cavity-side series arm of the T-network}{$\Omega$}{IV D}
\glossrow{$Z_{\mathrm{ls},i}$}{line-side series arm of the T-network}{$\Omega$}{IV D}
\glossrow{$Z_{\mathrm{sh},i}$}{shunt arm of the T-network}{$\Omega$}{IV D}
\glossrow{$z_{\mathrm{slot},i}$}{$z_{g}$ of the slot, gap $w_{\mathrm{slot},i}$}{$\Omega$}{IV D}
\glossrow{$L_{\mathrm{cs},i}$}{inductance of $Z_{\mathrm{cs},i}$}{H}{IV D}
\glossrow{$M_{i}$}{meander inductance in the shunt arm}{H}{IV D}
\glossrow{$C_{\mathrm{well},i}$}{vacuum capacitance of the recess well}{F}{IV D}
\glossrow{$C_{\mathrm{pk},i}$}{vacuum capacitance of the pocket}{F}{IV D}
\glossrow{$C_{\mathrm{FE},i}$}{FE part of $C_{\mathrm{lam},i}$, $C_{0,i}\varepsilon_{i}$}{F}{V B}
\glossrule\glossrule}

\subsection{Resonator}

{\small
\glossrule\glossrule
\glossrow{Symbol}{Meaning}{Unit}{Section}\glossrule
\glossrow{$R_{\mathrm{sh},i}$}{shunt resistance of resonator $i$ at resonance}{$\Omega$}{II C}
\glossrow{$Q_{0,i}$}{unloaded quality factor of resonator $i$}{---}{II C}
\glossrow{$Z_{\mathrm{cav},i}$}{impedance of the cavity at the operating frequency}{$\Omega$}{IV D}
\glossrow{$I_{s,i}$}{current in the series element of resonator $i$}{A}{IV D}
\glossrow{$I_{r}$}{current in the line-side arm}{A}{IV D}
\glossrow{$I_{\mathrm{sh}}$}{current in the shunt arm}{A}{IV D}
\glossrow{$I_{c}$}{current in the loop arm}{A}{IV D}
\glossrow{$I_{\mathrm{cav}}$}{current in the cavity}{A}{IV D}
\glossrow{$\varepsilon_{\mathrm{rail},i}$}{rail permittivity at which resonator $i$ resonates}{---}{IV E}
\glossrow{$R_{\mathrm{cav},i}$}{resistance of the cavity}{$\Omega$}{V A}
\glossrow{$X_{\mathrm{cav},i}$}{reactance of the cavity}{$\Omega$}{V A}
\glossrow{$Z_{c,i}$}{characteristic impedance of the cavity as a coaxial line}{$\Omega$}{V A}
\glossrow{$Q_{\mathrm{cu},i}$}{copper quality factor of the cavity}{---}{V A}
\glossrow{$Z'_{\mathrm{cav},i}$}{$Z_{\mathrm{cav},i}$ with $C_{\mathrm{pk},i}$ in parallel}{$\Omega$}{V B}
\glossrow{$X'_{\mathrm{cav},i}$}{reactance of $Z'_{\mathrm{cav},i}$}{$\Omega$}{V B}
\glossrow{$B_{\mathrm{sh},i}$}{susceptance of the shunt arm}{S}{V B}
\glossrow{$B_{\mathrm{loop},i}$}{susceptance of the loop arm}{S}{V B}
\glossrow{$\varepsilon_{\mathrm{res},i}$}{resonant permittivity of resonator $i$}{---}{V B}
\glossrow{$R'_{\mathrm{cav},i}$}{resistance of $Z'_{\mathrm{cav},i}$}{$\Omega$}{V B}
\glossrow{$R_{d,i}$}{dielectric series resistance of the laminate}{$\Omega$}{V B}
\glossrow{$R_{M,i}$}{copper resistance of the $M_{i}$ term}{$\Omega$}{V B}
\glossrow{$R_{\mathrm{lam},i}$}{resistance of $Z_{\mathrm{cs},i}$}{$\Omega$}{V B}
\glossrow{$R_{\mathrm{el},i}$}{electrode-copper resistance of the loop}{$\Omega$}{V B}
\glossrow{$X_{C,i}$}{reactance of the shunt arm at resonance}{$\Omega$}{V B}
\glossrow{$Y_{\mathrm{node},i}$}{admittance at the T-network node}{S}{V B}
\glossrow{$Z_{i}$}{impedance of resonator $i$ at its terminals}{$\Omega$}{V B}
\glossrow{$V_{i}$}{voltage at the resonator terminals}{V}{V B}
\glossrow{$V_{n}$}{voltage at the T-network node}{V}{V B}
\glossrow{$Q_{\mathrm{diel},i}$}{dielectric quality factor}{---}{V B}
\glossrow{$Q_{\mathrm{el},i}$}{electrode quality factor}{---}{V B}
\glossrow{$U_{m}$}{time-averaged magnetic energy of the cavity}{J}{V C}
\glossrow{$P_{\mathrm{cav}}$}{copper loss of the cavity}{W}{V C}
\glossrow{$I_{\mathrm{short}}$}{current at an end wall of the cavity}{A}{V C}
\glossrow{$\ell$}{distance from the end wall of the cavity}{m}{V C}
\glossrow{$Q_{\mathrm{in},i}$}{quality factor of the cavity for the loss on its inner conductor}{---}{V C}
\glossrow{$Q_{\mathrm{oc},i}$}{quality factor of the cavity for the loss on its copper outer conductor beyond the slot edges}{---}{V C}
\glossrow{$Q_{\mathrm{end},i}$}{quality factor of the cavity for the loss on the two end walls}{---}{V C}
\glossrow{$S_{i}$}{effective length of the copper outer conductor beyond one slot edge}{m}{V C}
\glossrow{$Y_{s}$}{series admittance of the slot two-port}{S}{V D}
\glossrow{$Y_{p}$}{shunt admittance of the slot two-port, each side}{S}{V D}
\glossrow{$V_{1}, V_{2}$}{voltages on the two sides of the slot}{V}{V D}
\glossrow{$I_{1}, I_{2}$}{currents entering the two sides of the slot}{A}{V D}
\glossrow{$Y_{T}$}{odd-drive admittance at the resonator terminals}{S}{V D}
\glossrow{$\Delta C_{e}$}{capacitance the slot opening adds to the uniform line, both shunts together}{F}{V D}
\glossrow{$E_{z}$}{axial electric field in the slot}{V/m}{V E}
\glossrow{$H_{\varphi}$}{azimuthal magnetic field}{A/m}{V E}
\glossrow{$e_{1,\ell}, e_{2,\ell}$}{amplitudes of $J_{0}$ and $Y_{0}$ in layer $\ell$}{V/m}{V E}
\glossrow{$k_{\ell}$}{wavenumber in layer $\ell$}{1/m}{V E}
\glossrow{$\varepsilon_{\ell}$}{relative permittivity of layer $\ell$}{---}{V E}
\glossrow{$\mu_{\ell}$}{relative permeability of layer $\ell$ with the copper faces included}{---}{V E}
\glossrow{$F_{h}$}{field-concentration factor of the laminate}{---}{V E}
\glossrow{$h$}{axial spacing of a radial-line layer}{m}{V E}
\glossrow{$\mu'_{\ell}$}{relative permeability of layer $\ell$ without copper loss}{---}{V E}
\glossrow{$Z_{\mathrm{oc},i}$}{series impedance of the outer conductor of the cavity}{$\Omega$}{V E}
\glossrow{$Z_{\mathrm{end},i}$}{series impedance of the spacer end faces at one rim of the laminate}{$\Omega$}{V E}
\glossrow{$Y_{\mathrm{cav},i}$}{admittance of the cavity at $r_{\mathrm{oc},i}$}{S}{V E}
\glossrow{$C_{\mathrm{fc}}$}{cavity-side fringe capacitance}{F}{V E}
\glossrow{$C_{\mathrm{ft}}$}{fringe capacitance of the slot exterior and recess well}{F}{V E}
\glossrow{$C_{E}$}{fringe capacitance of the laminate (omitted)}{F}{V E}
\glossrow{$k$}{axial wavenumber}{1/m}{V E}
\glossrow{$U(a,z), \tilde{U}$}{potential on a cylinder under the odd drive, and its axial Fourier transform}{V, V m}{V E}
\glossrow{$\nu$}{reduced wavenumber of the exterior integral, $k w_{\mathrm{slot},i}/2$}{---}{V E}
\glossrow{$I_{0}, K_{0}$}{modified Bessel functions of the first and second kind, order 0}{---}{V E}
\glossrow{$\Phi$}{radial function of the exterior kernel}{---}{V E}
\glossrow{$\mathcal{K}$}{static kernel of the exterior of the line}{1/m}{V E}
\glossrow{$\mathcal{K}_{0}$}{TEM limit of the exterior kernel}{1/m}{V E}
\glossrow{$k_{p}$}{axial wavenumbers of the cavity spectrum}{1/m}{V E}
\glossrow{$\nu_{p}$}{reduced wavenumber of the cavity sum}{---}{V E}
\glossrow{$\tilde{\Phi}$}{radial function of the cavity kernel}{---}{V E}
\glossrow{$\mathcal{K}_{\mathrm{in}}$}{static kernel of the cavity}{1/m}{V E}
\glossrow{$C_{\mathrm{nf}}$}{near-field capacitance of a wall near the slot}{F}{V G}
\glossrow{$g$}{clearance between the slot edge of P and the short plate}{m}{V G}
\glossrow{$z_{w}$}{distance from the slot center of P to the short plate}{m}{V G}
\glossrow{$P_{\mathrm{pocket}}$}{loss on the pocket walls}{W}{VI C}
\glossrow{$P_{\mathrm{well}}$}{loss on the recess-well walls}{W}{VI C}
\glossrow{$P_{\mathrm{el}}$}{loss on the spacer faces (electrodes)}{W}{VI C}
\glossrow{$P_{\mathrm{diel}}$}{dielectric loss of the laminate}{W}{VI C}
\glossrow{$R_{\mathrm{sh}}$}{common shunt resistance of two equivalent resonators}{$\Omega$}{VI D}
\glossrow{$Q_{0}$}{common unloaded quality factor of two equivalent resonators}{---}{VI D}
\glossrow{$Q_{\mathrm{cu}}$}{copper quality factor of the cavity (minimal model)}{---}{VI D}
\glossrule\glossrule}

\subsection{Phase shifter, lap, and loss}

{\small
\glossrule\glossrule
\glossrow{Symbol}{Meaning}{Unit}{Section}\glossrule
\glossrow{$\varepsilon_{i}$}{permittivity of the FE of resonator $i$}{---}{II A}
\glossrow{$\varepsilon(T,E)$}{permittivity of the FE at temperature $T$ and bias field $E$}{---}{II B}
\glossrow{$E$}{bias field in the FE}{V/m}{II B}
\glossrow{$z$}{total normalized impedance at the reference plane}{---}{II C}
\glossrow{$z_{i}$}{normalized impedance of resonator $i$}{---}{II C}
\glossrow{$\zeta_{i}$}{detuning of resonator $i$}{---}{II C}
\glossrow{$f_{i}$}{resonance frequency of resonator $i$}{Hz}{II C}
\glossrow{$\Gamma$}{reflection coefficient at the reference plane}{---}{II C}
\glossrow{$W$}{winding number of the phase per lap}{---}{II C}
\glossrow{$\varphi$}{phase of $\Gamma$}{rad}{II C}
\glossrow{$z_{s,i}$}{normalized impedance of the series element of resonator $i$}{---}{VI A}
\glossrow{$Y_{s,i}$}{series admittance of resonator $i$}{S}{VI A}
\glossrow{$y_{p,i}$}{normalized shunt admittance of resonator $i$}{---}{VI A}
\glossrow{$Y_{p,i}$}{shunt admittance of resonator $i$, each side}{S}{VI A}
\glossrow{$\Delta C_{e,i}$}{shunt capacitance of resonator $i$, both sides}{F}{VI A}
\glossrow{$\Pi_{i}$}{input impedance of the pi-network of resonator $i$}{---}{VI A}
\glossrow{$z_{\mathrm{st}}$}{normalized input impedance of the shorted line section}{---}{VI A}
\glossrow{$\mathrm{IL}$}{insertion loss}{dB}{VI B}
\glossrow{$\eta_{\mathrm{tot}}$}{absorbed fraction of the forward power, $1 - \lvert\Gamma\rvert^{2}$}{---}{VI B}
\glossrow{$\langle\eta\rangle$}{phase-weighted mean of $\eta$ over the lap}{---}{VI B}
\glossrow{$\mathrm{IL}_{\mathrm{a}}$}{phase-averaged insertion loss over the lap}{dB}{VI B}
\glossrow{$\mathrm{IL}_{\mathrm{max}}$}{maximum insertion loss over the lap}{dB}{VI B}
\glossrow{$P_{f}$}{forward power}{W}{VI C}
\glossrow{$V_{\mathrm{in}}, I_{\mathrm{in}}$}{voltage and current at the input plane}{V, A}{VI C}
\glossrow{$Z_{s,i}$}{impedance of the series element, $1/Y_{s,i}$}{$\Omega$}{VI C}
\glossrow{$P_{i}$}{power absorbed in resonator $i$}{W}{VI C}
\glossrow{$\eta_{i}$}{absorbed fraction of resonator $i$}{---}{VI C}
\glossrow{$\eta_{\mathrm{line}}$}{fraction of the forward power lost in the line sections}{---}{VI C}
\glossrow{$V_{s,i}$}{voltage across the series element of resonator $i$}{V}{VI C}
\glossrow{$P_{\mathrm{cav},\mathrm{in}}, P_{\mathrm{cav},\mathrm{oc}}, P_{\mathrm{cav},\mathrm{end}}$}{losses on the inner conductor, the outer conductor, and the end walls of the cavity}{W}{VI C}
\glossrow{$P_{\mathrm{FE},i}$}{power dissipated in the FE of resonator $i$}{W}{VI C}
\glossrow{$P_{\mathrm{dia},i}$}{power dissipated in the diamond of resonator $i$}{W}{VI C}
\glossrow{$P_{q,i}$}{loss of source group $q$ of resonator $i$}{W}{VI C}
\glossrow{$\eta_{q,i}$}{absorbed fraction of source group $q$ of resonator $i$}{---}{VI C}
\glossrow{$P_{\mathrm{lam},i}$}{power dissipated in the laminate of resonator $i$}{W}{VI C}
\glossrow{$\eta_{\mathrm{lam},i}$}{absorbed fraction of the laminate of resonator $i$}{---}{VI C}
\glossrow{$\varepsilon_{\mathrm{hi}}$}{permittivity on the high rail, $\varepsilon(T,0)$}{---}{VI D}
\glossrow{$\varepsilon_{\mathrm{lo}}$}{permittivity on the low rail, $\varepsilon(T_{\mathrm{lim}} - \Delta T_{r},E_{\mathrm{max}})$}{---}{VI D}
\glossrow{$n_{\varepsilon}$}{tuning ratio of the FE, $\varepsilon_{\mathrm{hi}}/\varepsilon_{\mathrm{lo}}$}{---}{VI D}
\glossrow{$\zeta_{e,i}$}{detuning of resonator $i$ at its far rail}{---}{VI D}
\glossrow{$x_{C,i}$}{normalized reactance of $C_{\mathrm{lam},i}$}{---}{VI D}
\glossrow{$x_{+}, x_{-}$}{real-axis crossings of $z$ on the lap}{---}{VI D}
\glossrow{$\zeta_{c}$}{common detuning magnitude at a real-axis crossing}{---}{VI D}
\glossrow{$\zeta_{e}$}{detuning of a resonator at its far rail}{---}{VI D}
\glossrow{$X_{i}$}{reactance of resonator $i$, normalized}{---}{VI D}
\glossrow{$X_{e,i}$}{normalized reactance of resonator $i$ at its far rail}{---}{VI D}
\glossrow{$\Delta$}{difference of the far-rail reactances, $X_{e,\mathrm{G}} - X_{e,\mathrm{P}}$}{---}{VI D}
\glossrow{$\psi$}{$\arctan\Delta$}{rad}{VI D}
\glossrow{$\Lambda$}{auxiliary sum of the closed-form loss}{---}{VI D}
\glossrow{$X_{e}$}{normalized reactance of a resonator at its far rail}{---}{VI D}
\glossrow{$x_{C}$}{normalized reactance of the resonator capacitance (special case)}{---}{VI D}
\glossrule\glossrule}

\subsection{Thermal model and coolant}

{\small
\glossrule\glossrule
\glossrow{Symbol}{Meaning}{Unit}{Section}\glossrule
\glossrow{$T$}{temperature of the FE; in the resonator and loss models the temperature at which the FE and copper properties are evaluated ($T_{\mathrm{lim}}$ in the ratings)}{\textdegree{}C}{II B}
\glossrow{$v$}{coolant velocity}{m/s}{VII A}
\glossrow{$c_{p}$}{specific heat of the coolant}{J/(kg K)}{VII A}
\glossrow{$T_{\mathrm{FE},i}$}{peak FE temperature of resonator $i$}{\textdegree{}C}{VII B}
\glossrow{$P_{\mathrm{tot}}$}{total absorbed power}{W}{VII B}
\glossrow{$\dot{m}$}{mass flow of the coolant}{kg/s}{VII B}
\glossrow{$R_{\mathrm{th},i}$}{thermal resistance from the FE to the coolant}{K/W}{VII B}
\glossrow{$E_{i}$}{bias field in the FE of resonator $i$}{V/m}{VII B}
\glossrow{$R_{\mathrm{cond},i}$}{conduction resistance from the FE to the channel wall}{K/W}{VII B}
\glossrow{$h_{\mathrm{film}}$}{film coefficient of the coolant}{W/(m$^{2}$ K)}{VII B}
\glossrow{$A_{w,i}$}{wetted area of the channels of resonator $i$}{m$^{2}$}{VII B}
\glossrow{$\rho_{w}$}{density of water}{kg/m$^{3}$}{VII B}
\glossrow{$A_{\mathrm{ch}}$}{channel cross section}{m$^{2}$}{VII B}
\glossrow{$G_{\mathrm{loop},i}$}{thermal loop gain of resonator $i$ at a held command}{---}{VII B}
\glossrow{$\theta_{\mathrm{FE},i}$}{$\theta$ of the FE group at the peak cell}{K/W}{VII B}
\glossrow{$G_{\mathrm{loop},\mathrm{FE},i}$}{FE contribution to the loop gain}{---}{VII B}
\glossrow{$\theta_{q,i}(r,z)$}{temperature rise at $(r,z)$ per watt dissipated in group $q$ of resonator $i$}{K/W}{VII B}
\glossrow{$V_{b}$}{bias voltage across a wafer}{V}{VII C}
\glossrow{$\varepsilon_{\mathrm{eff}}$}{effective permittivity of the laminate at the settled temperature field}{---}{VII C}
\glossrow{$\varepsilon_{\mathrm{col}}$}{effective permittivity of a radial column through a wafer}{---}{VII C}
\glossrow{$A_{r}$}{face area of the radial column at radius $r$}{m$^{2}$}{VII C}
\glossrow{$k_{\mathrm{rail}}$}{rail-margin fraction, $\Delta T_{r} = k_{\mathrm{rail}}(T_{\mathrm{lim}} - T_{\mathrm{in}})$}{---}{VII C}
\glossrow{$T_{b}$}{bulk coolant temperature}{\textdegree{}C}{VII D}
\glossrow{$\mathrm{Re}, \mathrm{Pr}, \mathrm{Nu}$}{Reynolds, Prandtl, and Nusselt numbers}{---}{App. A 5}
\glossrule\glossrule}

\subsection{Design procedure and ratings}

{\small
\glossrule\glossrule
\glossrow{Symbol}{Meaning}{Unit}{Section}\glossrule
\glossrow{$P_{\mathrm{rot}}$}{power rating under rotation}{W}{III D}
\glossrow{$P_{\mathrm{dwell}}$}{power rating in dwell}{W}{III D}
\glossrow{$P_{\mathrm{rot},i}$}{power rating under rotation of resonator $i$}{W}{VII B}
\glossrow{$P(\varphi)$}{power of the dwell command of phase $\varphi$}{W}{VII B}
\glossrow{$\chi$}{capacitance ratio $C_{0,\mathrm{P}}/C_{0,\mathrm{G}}$}{---}{VIII}
\glossrow{$C_{0,\mathrm{G},\mathrm{min}}$}{lower bound of $C_{0,\mathrm{G}}$ at the minimum ring width}{F}{VIII D}
\glossrow{$\sigma$}{equivalent conductivity of a lossy dielectric, $\omega\varepsilon_{0}\varepsilon\tan\delta$}{S/m}{X}
\glossrow{$\Delta_{m}$}{mesh pitch of the finite-difference runs}{m}{X}
\glossrow{$\eta_{\mathrm{FE}}, \eta_{\mathrm{dia}}, \eta_{\mathrm{cu}}$}{FE, diamond, and copper dissipation per watt of forward power (finite-difference)}{---}{X}
\glossrow{$V_{\mathrm{stack}}$}{RF voltage across the laminate}{V}{XI}
\glossrow{$L_{\mathrm{ind}}$}{inductance of an inductor of the bias network}{H}{XI}
\glossrow{$R_{\mathrm{ind}}$}{winding resistance of an inductor of the bias network}{$\Omega$}{XI}
\glossrow{$V_{\mathrm{ind}}$}{RF voltage across an inductor of the bias network}{V}{XI}
\glossrow{$C_{\mathrm{ind}}$}{stray capacitance of a mounted inductor of the bias network}{F}{XI}
\glossrow{$f_{\mathrm{sr}}$}{self-resonant frequency of an inductor of the bias network}{Hz}{XI}
\glossrow{$R_{\mathrm{sup}}$}{series resistance of the bias supply}{$\Omega$}{XI}
\glossrow{$\xi$}{factor on the loss tangent in the sensitivity study}{---}{XII}
\glossrow{$a_{J}$}{Johnson coefficient of the bias dependence of the permittivity}{m$^{2}$/V$^{2}$}{XII}
\glossrow{$E_{1}$}{peak RF field in the FE wafers}{V/m}{XII}
\glossrow{$E_{\mathrm{dc}}$}{bias field in the FE wafers}{V/m}{XII}
\glossrow{$\varepsilon'$}{derivative of the small-signal permittivity with respect to the bias field}{m/V}{XII}
\glossrow{$I_{h}$}{second-harmonic source current of a laminate}{A}{XII}
\glossrow{$Z_{h}$}{impedance at $2f_{0}$ seen by the harmonic source}{$\Omega$}{XII}
\glossrule\glossrule}

\subsection{Material data and constants}

{\small
\glossrule\glossrule
\glossrow{Symbol}{Meaning}{Unit}{Section}\glossrule
\glossrow{$\varepsilon_{0}$}{permittivity of vacuum}{F/m}{III A}
\glossrow{$\mu_{0}$}{permeability of vacuum}{H/m}{III A}
\glossrow{$\eta_{0}$}{impedance of free space}{$\Omega$}{III A}
\glossrow{$c$}{speed of light}{m/s}{III A}
\glossrow{$\lambda_{\mathrm{FE}}$}{thermal conductivity of the FE}{W/(m K)}{III B}
\glossrow{$\tan\delta$}{loss tangent of the FE}{---}{III B}
\glossrow{$\varepsilon_{\mathrm{dia}}$}{permittivity of diamond}{---}{IV B}
\glossrow{$R_{s}$}{surface resistance of the copper of the resonator at the temperature $T$}{$\Omega$}{IV C}
\glossrow{$\rho_{\mathrm{Cu}}$}{resistivity of copper}{$\Omega$ m}{IV C}
\glossrow{$\tan\delta_{\mathrm{eff},i}$}{loss tangent of the FE of resonator $i$ at the temperature $T$}{---}{V B}
\glossrow{$\tan\delta_{\mathrm{lam},i}$}{loss tangent of the laminate}{---}{V B}
\glossrow{$\tan\delta_{\mathrm{dia}}$}{loss tangent of diamond}{---}{V B}
\glossrow{$\delta_{s}$}{skin depth of copper}{m}{V C}
\glossrow{$\rho_{20}$}{resistivity of copper at 20~\textdegree{}C}{$\Omega$ m}{V C}
\glossrow{$\alpha_{\mathrm{Cu}}$}{temperature coefficient of the resistivity of copper}{1/K}{V C}
\glossrow{$\sigma_{\mathrm{Cu}}$}{conductivity of copper (line sections)}{S/m}{VI A}
\glossrow{$C_{\mathrm{CW}}$}{Curie--Weiss constant of BST-Mg}{K}{App. A 2}
\glossrow{$T_{\mathrm{CW}}$}{Curie--Weiss temperature of BST-Mg}{K}{App. A 2}
\glossrow{$T_{K}$}{absolute temperature}{K}{App. A 2}
\glossrow{$f_{\mathrm{ref}}$}{reference frequency of the loss-tangent data, 400~MHz}{Hz}{App. A 2}
\glossrow{$\lambda_{\mathrm{dia}}$}{thermal conductivity of diamond}{W/(m K)}{App. A 3}
\glossrow{$\lambda_{\mathrm{Cu}}$}{thermal conductivity of copper}{W/(m K)}{App. A 4}
\glossrow{$\mu_{w}$}{dynamic viscosity of water}{Pa s}{App. A 5}
\glossrow{$\lambda_{w}$}{thermal conductivity of water}{W/(m K)}{App. A 5}
\glossrule\glossrule}

\bigskip
\bibliography{ref}

@inproceedings{MadrakWildman08,
  author = {Madrak, R. L. and Wildman, D. W.},
  title = {High power 325~{MHz} vector modulators for the {Fermilab High Intensity Neutrino Source (HINS)}},
  booktitle = {Proceedings of the Linear Accelerator Conference, LINAC'08, Victoria, BC, Canada},
  publisher = {JACoW}, year = {2008}, pages = {996}
}

@misc{Kazakevich13,
  author = {Kazakevich, G. and Johnson, R. and Flanagan, G. and Marhauser, F. and Neubauer, M. and Yakovlev, V. and Chase, B. and Nagaitsev, S. and Pasquinelli, R. and Solyak, N. and Tupikov, V. and Wolff, D.},
  title = {A two-stage injection-locked magnetron for accelerators with superconducting cavities},
  year = {2013}, eprint = {1301.6100}, archivePrefix = {arXiv}
}

@misc{BenZviShipman25,
  author = {Ben-Zvi, I. and Shipman, N.},
  title = {High power fast frequency modulation},
  year = {2025}, eprint = {2502.13312}, archivePrefix = {arXiv}
}

@article{Fox47,
  author = {Fox, A. G.},
  title = {An adjustable wave-guide phase changer},
  journal = {Proc. IRE}, volume = {35}, pages = {1489}, year = {1947}
}

@inproceedings{Boyd95,
  author = {Boyd, C. R.},
  title = {A latching ferrite rotary-field phase shifter},
  booktitle = {IEEE MTT-S International Microwave Symposium Digest},
  year = {1995}, note = {\href{https://doi.org/10.1109/MWSYM.1995.406087}{doi:10.1109/MWSYM.1995.406087}}
}

@article{Hardin60,
  author = {Hardin, R. N. and Downey, E. J. and Munushian, J.},
  title = {Electronically-variable phase shifters utilizing variable capacitance diodes},
  journal = {Proc. IRE}, volume = {48}, pages = {944}, year = {1960}
}

@article{Kazakov10,
  author = {Kazakov, S. {\relax Yu}. and Shchelkunov, S. V. and Yakovlev, V. P. and Kanareykin, A. and Nenasheva, E. and Hirshfield, J. L.},
  title = {Fast ferroelectric phase shifters for energy recovery linacs},
  journal = {Phys. Rev. ST Accel. Beams}, volume = {13}, pages = {113501}, year = {2010}
}

@inproceedings{Wilson06,
  author = {Wilson, J. L. and Fathy, A. E. and Kang, Y. W.},
  title = {Investigation of ferroelectrics for high-power {RF} phase shifters in accelerator systems},
  booktitle = {Proceedings of the Linear Accelerator Conference, LINAC'06, Knoxville, TN},
  publisher = {JACoW}, year = {2006}, pages = {637}
}

@article{Vendik07,
  author = {Vendik, O. G.},
  title = {Insertion loss in reflection-type microwave phase shifter based on ferroelectric tunable capacitor},
  journal = {IEEE Trans. Microw. Theory Tech.}, volume = {55}, pages = {425}, year = {2007}
}

@misc{BenZviMacpherson25,
  author = {Ben-Zvi, I. and Macpherson, A. and Smith, S.},
  title = {Design of a high-average-power ferroelectric phase shifter},
  year = {2025}, eprint = {2509.05228}, archivePrefix = {arXiv}
}

@article{BenZvietal24,
  author = {Ben-Zvi, I. and Burt, G. and Castilla, A. and Macpherson, A. and Shipman, N.},
  title = {Conceptual design of a high reactive-power ferroelectric fast reactive tuner},
  journal = {Phys. Rev. Accel. Beams}, volume = {27}, pages = {052001}, year = {2024}
}

@article{Tagantsev03,
  author = {Tagantsev, A. K. and Sherman, V. O. and Astafiev, K. F. and Venkatesh, J. and Setter, N.},
  title = {Ferroelectric materials for microwave tunable applications},
  journal = {J. Electroceramics}, volume = {11}, pages = {5}, year = {2003}
}

@article{Nenasheva10,
  author = {Nenasheva, E. A. and Kartenko, N. F. and Gaidamaka, I. M. and Trubitsyna, O. N. and Redozubov, S. S. and Dedyk, A. I. and Kanareykin, A. D.},
  title = {Low loss microwave ferroelectric ceramics for high power tunable devices},
  journal = {J. Eur. Ceram. Soc.}, volume = {30}, pages = {395}, year = {2010}
}

@techreport{Euclid20,
  author = {Freemire, B.},
  title = {Measurements of the dielectric properties of a ferroelectric ceramic for use in a fast reactive tuner},
  type = {CERN Technical Note}, number = {CERN-ACC-NOTE-2020-0070}, institution = {CERN}, year = {2020},
  note = {\url{http://cds.cern.ch/record/2881905}}
}

@techreport{Euclid23,
  author = {Jing, C.},
  title = {Ferroelectric ceramic measurements at 400~{MHz}},
  type = {CERN Internal Technical Note}, number = {EDMS 2995632}, institution = {CERN}, year = {2023}, note = {(unpublished)}
}

@article{Noe88,
  author = {No{\'e}, R. and Heidrich, H. and Hoffmann, D.},
  title = {Endless polarization control systems for coherent optics},
  journal = {J. Lightwave Technol.}, volume = {6}, pages = {1199}, year = {1988}
}

@misc{BenZvi26,
  author = {Ben-Zvi, I.},
  title = {Design study of an endless {RF} phase shifter using ferroelectric capacitors},
  year = {2026}, eprint = {2607.19610}, archivePrefix = {arXiv}
}

@article{Whinnery44,
  author = {Whinnery, J. R. and Jamieson, H. W. and Robbins, T. E.},
  title = {Coaxial-line discontinuities},
  journal = {Proc. IRE}, volume = {32}, pages = {695}, year = {1944}
}

@book{Marcuvitz51,
  author = {Marcuvitz, N.},
  title = {Waveguide Handbook},
  publisher = {McGraw-Hill}, address = {New York}, year = {1951}
}

@inproceedings{Sharma02,
  author = {Sharma, S. and Doose, C. and Rotela, E. and Barcikowski, A.},
  title = {An evaluation of enhanced cooling techniques for high-heat-load absorbers},
  booktitle = {Proceedings of the Workshop on Mechanical Engineering Design of Synchrotron Radiation Equipment and Instrumentation, MEDSI 2002},
  publisher = {Argonne National Laboratory}, address = {Argonne, IL}, year = {2002}, pages = {398},
  note = {\url{https://www3.aps.anl.gov/News/Conferences/2002/medsi02/papers/MED027.pdf}}
}

@misc{WaterUK23,
  title = {{\emph{Applications for Stainless Steel in the Water Industry}}},
  howpublished = {Information and Guidance Note IGN 4-25-02, Issue 2.1 (Water UK, London, 2023), Sec.~5.3.1}
}

@misc{Alleima,
  author = {{Alleima AB}},
  title = {Erosion corrosion},
  howpublished = {\url{https://www.alleima.com/en/technical-center/corrosion/wet-corrosion/erosion-corrosion} (accessed October 2026)}
}

@incollection{Petukhov70,
  author = {Petukhov, B. S.},
  title = {Heat transfer and friction in turbulent pipe flow with variable physical properties},
  booktitle = {Advances in Heat Transfer}, volume = {6},
  publisher = {Academic Press}, address = {New York}, year = {1970}, pages = {503}
}

@article{Ito59,
  author = {Ito, H.},
  title = {Friction factors for turbulent flow in curved pipes},
  journal = {Trans. ASME, J. Basic Eng.}, volume = {81}, pages = {123}, year = {1959}
}

@book{Idelchik07,
  author = {Idelchik, I. E.},
  title = {Handbook of Hydraulic Resistance}, edition = {4th},
  publisher = {Begell House}, address = {Redding, CT}, year = {2007}
}

@article{DittusBoelter30,
  author = {Dittus, F. W. and Boelter, L. M. K.},
  title = {Heat transfer in automobile radiators of the tubular type},
  journal = {Univ. Calif. Publ. Eng.}, volume = {2}, pages = {443}, year = {1930},
  note = {reprinted in \emph{Int. Commun. Heat Mass Transfer} \textbf{12}, 3 (1985)}
}

@article{Yee66,
  author = {Yee, K. S.},
  title = {Numerical solution of initial boundary value problems involving {Maxwell's} equations in isotropic media},
  journal = {IEEE Trans. Antennas Propag.}, volume = {14}, pages = {302}, year = {1966}
}

@book{Taflove05,
  author = {Taflove, A. and Hagness, S. C.},
  title = {Computational Electrodynamics: The Finite-Difference Time-Domain Method}, edition = {3rd},
  publisher = {Artech House}, address = {Norwood, MA}, year = {2005}
}

@article{NelderMead65,
  author = {Nelder, J. A. and Mead, R.},
  title = {A simplex method for function minimization},
  journal = {Comput. J.}, volume = {7}, pages = {308}, year = {1965}
}

@article{BenZviTuner25,
  author = {Ben-Zvi, I. and Macpherson, A. and Smith, S.},
  title = {Detailed design and optimization of ferroelectric tuners},
  journal = {Phys. Rev. Accel. Beams}, volume = {28}, pages = {093502}, year = {2025}
}

@misc{Jing15,
  author = {{C. Jing (Euclid Techlabs)}},
  howpublished = {presentation at the DOE NP SBIR/STTR Exchange Meeting},
  year = {2015},
  note = {\url{https://science.osti.gov/-/media/np/pdf/sbir-sttr/SBIR_STTR_2015/Day-1/Jing_DOE_NP-SBIR_meeting_2015_Ferro_Jing.pdf}}
}

@misc{Kanareykin26,
  author = {{A. Kanareykin (Euclid Techlabs)}},
  howpublished = {presentation at the SRF GARD meeting, SLAC (5 February 2026)},
  note = {\url{https://indico.slac.stanford.edu/event/10358/contributions/14568/attachments/6290/15987/final_FRT\%202026\%20SRF\%20GARD\%20Kanareykin\%20Talk.pdf}}
}

@misc{EPSdesign,
  author = {Ben-Zvi, I.},
  title = {{EPS\_design}: design program for the endless ferroelectric phase shifter},
  howpublished = {Zenodo}, year = {2026},
  note = {\url{https://doi.org/10.5281/zenodo.23731820}}
}

@book{LinesGlass77,
  author = {Lines, M. E. and Glass, A. M.},
  title = {Principles and Applications of Ferroelectrics and Related Materials},
  publisher = {Clarendon Press}, address = {Oxford}, year = {1977}
}

@article{Johnson62,
  author = {Johnson, K. M.},
  title = {Variation of dielectric constant with voltage in ferroelectrics and its application to parametric devices},
  journal = {J. Appl. Phys.}, volume = {33}, pages = {2826}, year = {1962}
}

@article{Devonshire49,
  author = {Devonshire, A. F.},
  title = {Theory of barium titanate},
  journal = {Philos. Mag.}, volume = {40}, pages = {1040}, year = {1949},
  note = {{P}art II, \emph{Philos. Mag.} \textbf{42}, 1065 (1951)}
}

@misc{Kanareykin20,
  author = {{A. Kanareykin (Euclid Techlabs)}},
  howpublished = {presentation at the EIC 2020 Workshop},
  year = {2020},
  note = {\url{https://indico.global/event/5604/contributions/44625/attachments/21739/36684/EIC_2020_Workshop_Euclid_Kanareykin.pdf}}
}

@article{LeFloch11,
  author = {Le Floch, J.-M. and Bara, R. and Hartnett, J. G. and Tobar, M. E. and Mouneyrac, D. and Passerieux, D. and Cros, D. and Krupka, J. and Goy, P. and Caroopen, S.},
  title = {Electromagnetic properties of polycrystalline diamond from 35~{K} to room temperature and microwave to terahertz frequencies},
  journal = {J. Appl. Phys.}, volume = {109}, pages = {094103}, year = {2011}
}

@article{Balmer09,
  author = {Balmer, R. S. and others},
  title = {Chemical vapour deposition synthetic diamond: materials, technology and applications},
  journal = {J. Phys.: Condens. Matter}, volume = {21}, pages = {364221}, year = {2009}
}

@misc{IEC60028,
  title = {{IEC 60028:1925, \emph{International standard of resistance for copper}}},
  howpublished = {(International Electrotechnical Commission, Geneva, 1925)}
}

@misc{AurubisC101,
  author = {{Aurubis}},
  title = {{C10100 (Cu-OFE)}, technical data sheet},
  howpublished = {\url{https://www.aurubis.be/en/dam/jcr:6969eb67-ba93-4da2-b140-0a0019af908e/c10100-cu-ofe-us.pdf} (accessed November 2026)}
}

@article{Kell75,
  author = {Kell, G. S.},
  title = {Density, thermal expansivity, and compressibility of liquid water from 0 to 150~$^{\circ}${C}},
  journal = {J. Chem. Eng. Data}, volume = {20}, pages = {97}, year = {1975}
}

@article{Vogel21,
  author = {Vogel, H.},
  title = {{Das Temperaturabh{\"a}ngigkeitsgesetz der Viskosit{\"a}t von Fl{\"u}ssigkeiten}},
  journal = {Phys. Z.}, volume = {22}, pages = {645}, year = {1921},
  note = {constants for water from T. Al-Shemmeri, \emph{Engineering Fluid Mechanics} (Ventus Publishing, 2012), Sec.~1.1}
}

@article{Huber12,
  author = {Huber, M. L. and Perkins, R. A. and Friend, D. G. and Sengers, J. V. and Assael, M. J. and Metaxa, I. N. and Miyagawa, K. and Hellmann, R. and Vogel, E.},
  title = {New international formulation for the thermal conductivity of {H$_2$O}},
  journal = {J. Phys. Chem. Ref. Data}, volume = {41}, pages = {033102}, year = {2012}
}

@article{WagnerPruss02,
  author = {Wagner, W. and Pru{\ss}, A.},
  title = {The {IAPWS} formulation 1995 for the thermodynamic properties of ordinary water substance for general and scientific use},
  journal = {J. Phys. Chem. Ref. Data}, volume = {31}, pages = {387}, year = {2002}
}

@article{Deppisch06,
  author = {Deppisch, C. and Fitzgerald, T. and Raman, A. and Hua, F. and Zhang, C. and Liu, P. and Miller, M.},
  title = {The material optimization and reliability characterization of an indium-solder thermal interface material for {CPU} packaging},
  journal = {JOM}, volume = {58}, pages = {67}, year = {2006}
}

\end{document}